\documentclass[11pt]{article}
\usepackage[margin=1in]{geometry}
\usepackage{amsmath,amssymb,amsthm,mathtools,booktabs,array}
\usepackage{algorithm,framed}
\usepackage[table]{xcolor}
\usepackage{tikz}
\usepackage{tabularx}
\usepackage[noend]{algpseudocode}
\usepackage[numbers,sort&compress]{natbib}
\usepackage{hyperref}
\hypersetup{bookmarksnumbered=true,hypertexnames=false,
  colorlinks=true,citecolor=blue,linkcolor=black,urlcolor=black,
  pdftitle={Secretary with Predictions: Optimal Robustness under Perfect Consistency},
  pdfauthor={Zhengbin Chen and Zhihao Gavin Tang}}
\newtheorem{theorem}{Theorem}[section]
\newtheorem{lemma}[theorem]{Lemma}
\newtheorem{proposition}[theorem]{Proposition}

\theoremstyle{definition}
\newtheorem{definition}[theorem]{Definition}
\theoremstyle{remark}

\newcommand{\OPT}{\mathrm{OPT}}
\newcommand{\E}{\mathbb E}
\newcommand{\Prb}{\mathbb P}
\newcommand{\ind}{\mathbf 1}
\newcommand{\dd}{\,\mathrm d}
\newcommand{\eps}{\varepsilon}
\newcommand{\calA}{\mathcal A}

\algrenewcommand{\algorithmicrequire}{\textbf{Input:}}
\algrenewcommand{\algorithmicensure}{\textbf{Output:}}
\newenvironment{problemstatement}[1]
 {\def\FrameCommand##1{%
    \tikz\node[draw=black!20,fill=black!2,rounded corners=4pt,
               inner xsep=14pt,inner ysep=9pt,line width=1.2pt]{##1};}%
  \begin{framed}\noindent\begin{minipage}{\linewidth}
  {\centering\bfseries #1\par}\medskip\noindent}
 {\end{minipage}\end{framed}}
\title{Secretary with Predictions:\\ Optimal Robustness under Perfect Consistency}
\author{Zhengbin Chen\thanks{Key Laboratory of Interdisciplinary Research of Computation and Economics, Shanghai University of Finance
and Economics. Email: zbchen2005@gmail.com.}
\and Zhihao Gavin Tang\thanks{Key Laboratory of Interdisciplinary Research of Computation and Economics, Shanghai University of Finance
and Economics. Email: tang.zhihao@mail.shufe.edu.cn.}}
\date{}
\begin{document}
\maketitle
\begin{abstract}
We determine the optimal robustness under perfect consistency for the secretary problem with predictions, and show that two predictions suffice to attain it. Perfect consistency requires selecting the best candidate with probability one when the predictions are correct. We give an algorithm that uses only the two largest predicted values and their candidate identities and selects the best candidate with probability at least \(S^\star\approx0.306\) under arbitrary predictions. No perfectly consistent algorithm can guarantee a larger worst-case expected reward ratio, even with predictions for all candidates. With only the predicted-best candidate’s identity and predicted value, the optimal robustness is \(\frac{1+e^{-2}}{4}\approx0.284\). Thus, two predictions attain the optimum achievable with all predictions, whereas one does not. 

We further extend these results to smooth competitive guarantees.
With a single prediction, we achieve expected competitive ratio
\(\max\{\frac{1-\varepsilon_1}{1+\varepsilon_1},
\frac{1+e^{-2}}{4}\}\), improving the constant \(0.215\)
of Fujii and Yoshida~\cite{FujiiYoshida2024}.
With two or more predictions, we achieve expected competitive ratio
\(\max\{\frac{1-\varepsilon_2}{1+\varepsilon_2},S^\star\}\),
improving the constant \(0.221\) of
Karisani et al.~\cite{KarisaniEtAl2026}. Here \(\varepsilon_d \) measures error in the prediction of the top \(d\) candidates.

For deterministic algorithms, we show that knowing only the identity
and predicted value of the predicted-best candidate suffices to attain
the optimal robustness under perfect consistency.
Our algorithm selects the best candidate with probability at least
\(0.25\), matching the upper bound of Fujii and
Yoshida~\cite{FujiiYoshida2024} for algorithms given all predictions.
A deterministic variant achieves expected competitive ratio
\(\max\{0.25,\frac{1-\varepsilon_1}{1+\varepsilon_1}\}\)
using the same information.

\end{abstract}

\clearpage

\section{Introduction}
\label{sec:introduction}

The secretary problem is a basic model of online selection in the
random-order framework~\cite{GuptaSingla2021}, studied since the
work of Lindley~\cite{Lindley1961}, Dynkin~\cite{Dynkin1963}, and
Gilbert and Mosteller~\cite{GilbertMosteller1966}. The \(n\)
candidates have fixed positive values \(v_1,\ldots,v_n\) and
arrive in a uniformly random order. On each
arrival, the algorithm observes the candidate's value and must
immediately accept or reject it; at most one candidate may be
accepted. The classical rule rejects an initial sample and accepts
the next record, attaining competitive ratio \(1/e\).
Extensions allow multiple selections~\cite{Kleinberg2005,AlbersLadewig2021},
budget constraints~\cite{BabaioffEtAl2007Knapsack}, or matroid
constraints~\cite{BabaioffEtAl2007,BabaioffEtAl2018}.
Recent work gives the optimal \(1/e\) guarantee also for the
matroid secretary problem~\cite{AbdiEtAl2026RankOne}.

Predictions offer a way to improve online decisions while retaining
guarantees when the advice is inaccurate~\cite{LykourisVassilvitskii2018,PurohitEtAl2018,AntoniadisEtAl2023Metric,MitzenmacherVassilvitskii2021}.
For secretary selection, studied forms of advice include the maximum
value~\cite{AntoniadisEtAl2020}, signals about candidate
quality~\cite{DuttingEtAl2024}, and an additive gap between order
statistics~\cite{BraunSarkar2024}. We study the individual-value
prediction model introduced by Fujii and Yoshida~\cite{FujiiYoshida2024}:
each prediction \(\hat v_i\) is attached to a known candidate
identity and supplied before the arrivals, while \(v_i\) is revealed
when candidate~\(i\) arrives. They give an algorithm with expected
competitive ratio \(\max\{0.215,\frac{1-\eps}{1+\eps}\}\), where
\(\eps=\max_i|1-\hat v_i/v_i|\) is the maximum multiplicative
prediction error, using only the predicted-best candidate's identity and
predicted value.

Karisani et al.~\cite{KarisaniEtAl2026} improve the constant in this
expected competitive guarantee to \(0.221\), using predictions for
all candidates. Fujii and Yoshida~\cite{FujiiYoshida2024} prove upper
bounds of \(0.25\) in the deterministic case and \(0.348\) in the
randomized case on the worst-case expected competitive ratio for
perfectly consistent algorithms, namely algorithms that select the
best candidate with probability one when \(\eps=0\).
Choo and Ling~\cite{ChooLing2024} prove an upper bound of \(1/3\) on
the worst-case expected competitive ratio.
We follow this consistency requirement and study the optimal
robustness compatible with it, using the following terms. 

\smallskip
\noindent\textbf{Perfect Consistency.}
When all predictions are correct, the algorithm selects the best
candidate with probability one.

\smallskip
\noindent\textbf{Robustness \(r\).}
For arbitrary predictions, the algorithm selects the best candidate
with probability at least \(r\).

\subsection{Our results}
We determine the optimal robustness under perfect consistency:
it is \(S^\star\approx0.306\). An algorithm using only the two
largest predicted values and their candidate identities attains
this bound, even though the upper bound allows access to all
\(n\) predictions. To determine how much information is necessary,
we also resolve the case of a single prediction: given only the
predicted-best candidate and its predicted value, the optimal
robustness is \(W^\star=(1+e^{-2})/4\).

More generally, we consider predictions of the identities and
values of the top \(k\) candidates. Such predictions are correct when the predicted values are accurate
and the identified candidates are indeed the top \(k\) candidates. The optimal robustness is
\[
 R_k=
 \begin{cases}
 W^\star=(1+e^{-2})/4,&k=1,\\[2pt]
 S^\star\approx0.306,&k\ge2.
 \end{cases}
\]

Theorem~\ref{thm:main} gives these probability guarantees;
Theorem~\ref{thm:universal-upper} and Section~\ref{sec:one-prediction}
give matching upper bounds. The identity
of the second candidate matters: supplying its predicted value
without its identity leaves the optimal robustness at \(W^\star\)
(Appendix~\ref{app:unknown-second}).

We further extend these results to smooth competitive guarantees. Theorem~\ref{thm:smooth} gives algorithms with expected competitive ratio at least
\[
\begin{cases}
\max\{\frac{1-\eps_1}{1+\eps_1},W^\star\}, & k=1,\\[2pt]
\max\{\frac{1-\eps_2}{1+\eps_2},S^\star\}, & k\ge2.
\end{cases}
\]
The algorithms use only the largest one or two supplied
predictions, without knowing the corresponding prediction error.
Here \(\eps_d\) is the error after retaining the \(d\) largest
supplied predictions. Definition~\ref{def:prediction-error} gives the general
error measure, which is algebraically equivalent to the corresponding
measures of Fujii and Yoshida~\cite[Sections~6.1 and~6.2]{FujiiYoshida2024}. When \(k=n\), our guarantee improves the bound
\(\max\{\frac{1-\eps_n}{1+\eps_n},0.221\}\)
of Karisani et al.~\cite{KarisaniEtAl2026}, since
\(\eps_2\le\eps_n=\max_i|1-\hat v_i/v_i|\).

We develop the simpler perfectly consistent algorithms
in the main text and give the smooth algorithms and their proofs in Appendices~\ref{app:smooth-multiple} and~\ref{app:smooth-single}. If an error
bound below one is known in advance, it instead provides a certified
interval for the optimum, a model studied by Jiang et
al.~\cite{JiangEtAl2021}.

For deterministic algorithms, the optimal robustness under perfect
consistency is \(0.25\). We give a perfectly consistent
deterministic algorithm that selects the best candidate with probability
at least \(0.25\) for every input size in the random-order model.
This matches the upper bound of Fujii and Yoshida~\cite{FujiiYoshida2024}.
A deterministic variant achieves an expected competitive ratio of at least
\[
  \max\left\{0.25,\frac{1-\eps_1}{1+\eps_1}\right\}
\]
without knowing \(\eps_1\). Both algorithms use only the identity and
predicted value of the predicted-best candidate. Thus, a single prediction suffices for optimal
deterministic robustness: even predictions for all \(n\) candidates cannot
improve the worst-case guarantee beyond \(0.25\).

\subsection{Overview of the approach}

For deterministic algorithms, we use the standard
random-order model. For randomized algorithms, we use independent
uniform arrival times in \([0,1]\), an equivalent formulation of
random-order arrivals. Details of both formulations are given
in Section~\ref{sec:model}. Index the supplied predictions in decreasing order.
Write \(\OPT=\max_i v_i\), and let \(T_i\) be candidate~\(i\)'s
arrival time. 

\paragraph{Why a single prediction is weaker.}
Suppose only candidate~1 and its predicted value \(\hat v_1\)
are known. Before candidate~1 arrives, any observed values below
\(\hat v_1\) are compatible with correct predictions and a uniquely
optimal candidate~1. Perfect consistency forces their rejection. If
every value is below \(\hat v_1\), the algorithm must therefore wait
for candidate~1 even when it is the smallest candidate and its value
is negligible. The resulting forced-waiting problem has optimal
value \(W^\star=(1+e^{-2})/4\), attained by accepting the first record
after \(\max\{T_1,c\}\) when \(c=1/e\).

The matching prediction algorithm accepts candidate~1 immediately
if its prediction is correct. If its value is lower than predicted,
the algorithm accepts it only if it is a record arriving at or
after \(1/2\); after rejecting it, the algorithm uses the
forced-waiting rule. The separate cutoff protects instances in
which candidate~1 remains optimal despite its error. A value above
\(\hat v_1\) instead triggers a record rule with a fixed earlier
cutoff. Section~\ref{sec:one-prediction} proves the matching bounds.

The second-largest predicted value and its candidate identity
help overcome this difficulty in two ways. First, the second
prediction provides an additional error signal. If candidates~1
and~2 are both bad, either arrival reveals an error. With a fixed
cutoff \(c\), the algorithm can therefore accept records from
\(\max\{\min\{T_1,T_2\},c\}\) onward, instead of waiting until
\(\max\{T_1,c\}\). Second, after candidate~1 reveals an error, the algorithm need
not wait until \(c\) to accept a good candidate~2. For example,
suppose \(v_1<\hat v_2\), \(v_2=\hat v_2\), and every other
candidate has value at most \(\hat v_2\). Candidate~2 is then
optimal, so rejecting it when \(T_1<T_2<c\) wastes the information
supplied by the second prediction. This motivates an exception
to the cutoff: after an error has been detected, accept
candidate~2 early if it has its predicted value and is a record.

\paragraph{The sentinel obstruction.}
Perfect consistency forces the algorithm to wait while no error has
been observed. To see the restriction, fix correct, pairwise distinct
predictions with candidate~1 uniquely best. On any arrival prefix
compatible with these predictions, the algorithm must reject every
candidate before candidate~1 and accept candidate~1 on arrival.
Otherwise it could fail on the instance in which all predictions
are correct.

Now keep the predictions fixed and raise an unknown subset of the
other values far above \(\hat v_1\). Until the first such candidate
arrives, the observations remain compatible with the correct instance.
If candidate~1 arrives first, the algorithm is forced to accept it,
although its value can be negligible compared with the optimum.
After the first raised value arrives, this consistency restriction
disappears, but the number of raised values is still unknown.

Candidate~1 thus acts as a \emph{sentinel} for the raised values.
The resulting stopping problem has an unknown number of candidates
and an independent uniform sentinel: selection fails if the sentinel
precedes every candidate; otherwise, its arrival has no effect.
Its optimal worst-case success probability is \(S^\star\), attained
by time thresholds indexed by the number of candidates observed.
The thresholds follow from a standard Bayesian analysis: fix a prior
on the candidate count and compare the success probabilities of
accepting a record and continuing. The Bellman recursion yields
one threshold for each arrival index. Minimizing the Bayesian value
over priors and taking a limit as the count bound grows gives a
single threshold sequence attaining \(S^\star\).
This gives the upper bound even when all predictions are available.
The matching algorithm uses this policy on values above
\(\hat v_1\), which we call \emph{large}.

\paragraph{The algorithm without large values.}
First suppose \(\OPT\le\hat v_1\). A natural strategy waits for
candidate~1 and accepts it if its prediction is correct. Once an
arrival reveals an error, it instead accepts the first record
arriving at or after a fixed cutoff \(c\). With a single prediction,
perfect consistency forces this wait for candidate~1. The resulting
forced-waiting problem is solved by rejecting candidate~1 and
accepting the first record after \(\max\{T_1,1/e\}\), yielding
\(W^\star=(1+e^{-2})/4\), the optimal single-prediction robustness
(Section~\ref{sec:one-prediction}).

Now suppose \(v_1<\hat v_2\), \(v_2=\hat v_2\), and every other
candidate has value at most \(\hat v_2\). Every observation before
candidate~1 is compatible with the two retained predictions being
correct. The rule therefore waits for a record after
\(\max\{T_1,c\}\). Yet candidate~2 is optimal: rejecting it when
\(T_1<T_2<c\) wastes the information supplied by the second
prediction. This motivates one exception to the cutoff: after an
error has been detected, accept candidate~2 early if it has its
predicted value and is a record.

The rule uses only two predictions. Call candidates~1 and~2
\emph{good} when their values equal their predictions, and call
every other candidate good when its value is at most \(\hat v_2\).
A candidate failing its check is \emph{bad}; its arrival activates
the record rule. With correct predictions, no error is detected,
so the algorithm waits for and accepts candidate~1.

If candidates~1 and~2 are both bad, there are at least two independent
error signals. The algorithm can accept records from
\(\max\{\min\{T_1,T_2\},c\}\) onward, instead of waiting until
\(\max\{T_1,c\}\). The remaining cases are handled by comparisons
with the classical cutoff rule and the early acceptance of a good
candidate~2. We choose \(c=\sqrt2-1\); the resulting competitive
ratio is strictly greater than \(S^\star\) on every instance
without large values.

\paragraph{Stopping time and the sentinel policy.}
Now suppose \(\OPT>\hat v_1\). Upon the first large arrival,
the algorithm permanently switches to the optimal sentinel policy,
processing this arrival as its first candidate and retaining the
original clock. It remains to control the probability that an
ordinary candidate was already accepted.

If the first large arrival occurs at time \(t\), an independent
uniform sentinel has not yet arrived with probability \(1-t\).
We therefore need the ordinary rule to leave at least this much
probability of reaching the large arrival. Delete all large
candidates, leaving \(I_0=\{i:v_i\le\hat v_1\}\), and let \(D\)
be the acceptance time of the ordinary execution on \(I_0\), using
the original arrival times. We prove
\[
 \Prb(D\le t)\le t,\qquad 0\le t\le1.
\]
The full and ordinary executions agree until the first large
arrival, and \(D\) is independent of the large arrival times.
Consequently, conditional on the first large arrival occurring
at \(t\), the algorithm reaches it with probability
\(1-\Prb(D<t)\ge1-t\). This transfers the sentinel policy's
success probability \(S^\star\) to our algorithm.
Before \(c\), every ordinary acceptance requires candidate~1 to
have arrived. After \(c\), the record condition and the choice
\(c=\sqrt2-1\) yield the same survival bound. Thus the ordinary
cases have slack, while the sentinel problem determines the
optimal robustness.

\paragraph{From perfect consistency to a smooth guarantee.}
The smooth guarantee requires more than replacing equality tests
by interval checks: early selection must also account for the values
of candidates that satisfy those checks. For \(k\ge2\), set
\(r=S^\star\). Choose \(\theta=(1-r)/(1+r)\) and define
\[
 L_j=\frac{\hat v_j}{1+\theta},\qquad
 U_j=\frac{\hat v_j}{1-\theta},\qquad j=1,2,
 \quad\text{so that }L_j=rU_j.
\]
Candidates~1 and~2 are good when their values lie in their respective
intervals; every other candidate is good when its value is at most
\(U_2\). A value above \(U_1\) is now large. If
\(\eps_2\le\theta\), every check passes, so the algorithm waits
for candidate~1 and obtains
\(v_1/\OPT\ge(1-\eps_2)/(1+\eps_2)\). If \(\eps_2>\theta\),
the error-dependent term is below
\((1-\theta)/(1+\theta)=r\), so it suffices to prove
\(\E[\mathrm{ALG}]\ge r\OPT\).

The early exception changes from a named candidate to a value
threshold. With exact checks, a good candidate~2 is optimal whenever
the optimum is good and \(v_1<\hat v_1\). Under interval checks,
candidate~2 need not be optimal: another candidate may have a larger
value while all checks other than candidate~1's still pass.
What remains useful is the lower endpoint \(L_2\). Whenever
\(\OPT\le U_2\),
\[
 v_i\ge L_2=rU_2\quad\Longrightarrow\quad v_i\ge r\OPT.
\]
This guarantee applies to every candidate above the threshold,
not only to candidate~2. In particular, a larger candidate that
prevents candidate~2 from being a record meets the same value
guarantee. After an error has been detected, the algorithm therefore
accepts a record before \(c\) when \(T_1<t\) and \(v_i\ge L_2\).
From \(c\) onward it accepts every record. Requiring candidate~1
to arrive before an early selection preserves the arrival condition
used in the stopping-time proof.

The analysis now accounts for the value of early selections.
When there is no large value and \(v_1\ge L_1\), we have
\(v_1\ge L_1=rU_1\ge r\OPT\); the survival estimates control
selection before this valuable candidate arrives. When \(v_1<L_1\),
define the set of candidates eligible for early acceptance after it
arrives by
\[
 E=\{i:v_i>v_1,\ v_i\ge L_2\}.
\]
For a good optimum, every member of \(E\) is worth at least
\(r\OPT\). If \(E\) is empty, candidate~2 must violate its lower
bound, so candidates~1 and~2 provide two error signals as before.
If \(E\) is nonempty, compare the algorithm with the baseline that
disables early acceptance and accepts the first record at or after
\(c\) once a bad candidate has arrived. Early acceptance increases
the probability of selecting from \(E\) by exactly \(c^2/2\).
Its change in the probability of selecting the maximum is at least
\[
 \delta(c)=\frac{c^2}{4}-\frac{c^2}{2}\log\frac1c.
\]
Writing \(p_E\) and \(p_\star\) for the probabilities of selecting
from \(E\) and selecting the optimum, respectively, the reward
is bounded below by
\[
 \frac{\E[\mathrm{ALG}]}{\OPT}
 \ge r(p_E-p_\star)+p_\star
 =rp_E+(1-r)p_\star.
\]
The increase in \(p_E\) compensates for a possible decrease in
\(p_\star\). For a bad optimum, the baseline again preserves
classical success, and the bound \(\delta(c)\) controls the loss
from early acceptance. Together with the stopping-time guarantee,
these comparisons establish \(\E[\mathrm{ALG}]\ge S^\star\OPT\).
Appendix~\ref{app:smooth-multiple} proves this guarantee.
Appendix~\ref{app:smooth-single} obtains the single-prediction
guarantee by replacing its equality test by an interval check
while retaining its time cutoffs.

\paragraph{Optimal deterministic robustness.}
The algorithm follows a natural strategy: it trusts
the prediction until an error is detected, then switches to a
classical cutoff rule. We use two fixed cutoffs, one for each
of the two ways in which an error can be detected. The first large arrival, with value above \(\hat v_1\), activates
a record rule with cutoff \(s\).
If candidate~1 arrives with \(v_1<\hat v_1\) before any large value
has appeared, it activates a record rule with cutoff \(h\).
Each rule accepts the first record whose arrival position exceeds
its cutoff, including the arrival that reveals the error if it
satisfies this condition.
The large-value rule takes priority once a large value appears.
Before any error is detected, the algorithm waits for candidate~1
and accepts it if \(v_1=\hat v_1\), ensuring perfect consistency.
We choose
\[
 h=\left\lfloor\frac{n}{2}\right\rfloor,
 \qquad
 s=\max\left\{
 j\in\{0,\ldots,n-1\}:
 2(n-j)(n-j-1)\ge n(n-1)
 \right\}.
\]
These cutoffs guarantee that the algorithm selects the best candidate
with probability at least \(0.25\) for every \(n\). For the smooth variant, set
\(L_1=\frac{5\hat v_1}{8}\) and \(U_1=\frac{5\hat v_1}{2}\),
and call a value large when it exceeds \(U_1\).
Before the first large arrival, accept candidate~1 if
\(v_1\in[L_1,U_1]\), and activate the record rule with cutoff \(h\)
if \(v_1<L_1\).
Keeping the same cutoffs and the priority of the large-value rule
gives expected competitive ratio
\(\max\{0.25,\frac{1-\eps_1}{1+\eps_1}\}\)
without knowing \(\eps_1\).

\subsection{Related work}
\label{sec:related}

\paragraph{Classical secretary problems and their variants.}
The classical optimal-stopping analyses of
Lindley~\cite{Lindley1961}, Dynkin~\cite{Dynkin1963}, and Gilbert
and Mosteller~\cite{GilbertMosteller1966} provide the cutoff rules
used in our auxiliary problems. Extensions include multiple
selections~\cite{Kleinberg2005,AlbersLadewig2021}, knapsack
constraints~\cite{BabaioffEtAl2007Knapsack}, matching on graphs and
hypergraphs~\cite{KorulaPal2009}, and submodular
objectives~\cite{FeldmanEtAl2011,KesselheimTonnis2017}.
Babaioff et al.~\cite{BabaioffEtAl2007,BabaioffEtAl2018} introduced
the matroid secretary problem and asked whether a constant competitive
guarantee is possible for every matroid. Lachish~\cite{Lachish2014}
and Feldman et al.~\cite{FeldmanSvenssonZenklusen2015} obtained
\(O(\log\log\rho)\) competitive factors, where \(\rho\) is the
matroid rank. Recent work established constant guarantees for
general matroids~\cite{Singla2026,AbdiEtAl2026Strong}, the optimal
\(1/e\) guarantee for linear matroids~\cite{AbdiEtAl2026Strong,BercziEtAl2026},
and then the same guarantee for arbitrary matroids~\cite{Huang2026}.
Abdi et al.~\cite{AbdiEtAl2026RankOne} unify and extend this line of
work, obtaining optimal algorithms for matroid secretary and
single-sample matroid prophet selection.
Linear programming provides a complementary approach to
characterizing optimal secretary policies~\cite{BuchbinderEtAl2014}.
Other variants provide a sample before selection
begins~\cite{KaplanEtAl2020,CorreaEtAl2025Sampling} or allow
adversarial arrivals among the randomly arriving
candidates~\cite{BradacEtAl2020,ArgueEtAl2022}.
For lower bounds, Ramsey-type reductions limit the advantage of
numerical information over comparisons~\cite{MoranEtAl1985,CorreaEtAl2019,KaplanEtAl2020}.
Gravin, Sun, and Tang~\cite{GravinSunTang2023} prove the optimality
of comparison-based algorithms for general online ordinal problems;
we use their theorem in both of our upper bounds.

Unknown candidate counts are central to our sentinel problem.
Presman and Sonin~\cite{PresmanSonin1973} study best choice
under a prior on the candidate count. Abdel-Hamid et
al.~\cite{AbdelHamidEtAl1982} study admissibility and Bayesian
procedures when the population size is unknown.
Bruss~\cite{Bruss1984} develops the continuous-time approach, while
Gnedin~\cite{Gnedin2022} studies thresholds indexed by the number
of observed candidates. Zhang and Jaillet~\cite{ZhangJaillet2023}
examine how prior information about a random horizon affects selection.
In our model, selection additionally fails if an independent sentinel
precedes every candidate.

\paragraph{Secretary problems with predictions.}
Antoniadis et al.~\cite{AntoniadisEtAl2020} study secretary and matching
problems with machine-learned advice, including a prediction of the
maximum value. Fujii and Yoshida~\cite{FujiiYoshida2024} introduce
predictions of individual candidate values and give a perfectly consistent
algorithm with competitive ratio \(0.215\). Their algorithm switches
from trusting predictions to a secretary rule when an error is detected.
Karisani et al.~\cite{KarisaniEtAl2026} improve the guarantee to
\(0.221\) under perfect consistency through randomized decisions and
also study chosen arrival orders. Choo and Ling~\cite{ChooLing2024}
give an upper bound of \(1/3\) for perfectly consistent algorithms. Yiming~\cite{Yiming2026} studies control of the
predicted-best candidate's arrival time. Balkanski et
al.~\cite{BalkanskiEtAl2024} supplement value guarantees with a
constant probability of selecting the actual best candidate.

Other models vary the information supplied to the algorithm, providing
an additive gap between order statistics~\cite{BraunSarkar2024},
signals about candidate quality~\cite{DuttingEtAl2024}, or the
optimum's arrival position~\cite{NourmohammadiEtAl2026}.
Benomar and Perchet~\cite{BenomarPerchet2023} study when to query
advice under a budget, including for secretary selection.
Eberle and Lindermayr~\cite{EberleLindermayr2026} study a stochastic
signal guaranteed to arrive no later than the best candidate.

\paragraph{Prophet inequalities and distributional information.}
Prophet inequalities study online selection when the values are
independent draws from known distributions~\cite{SamuelCahn1984};
see the surveys by Lucier~\cite{Lucier2017} and Correa et
al.~\cite{CorreaEtAl2019Survey}. The prophet-secretary problem
combines this distributional information with a random arrival
order~\cite{EsfandiariEtAl2017,AzarEtAl2018,CorreaSaonaZiliotto2021}.
Esfandiari et al.~\cite{EsfandiariEtAl2020} study the objective of
maximizing the probability of selecting the best candidate under
distributional information. These models provide a different form
of advance information from the possibly inaccurate value
predictions considered here.

\paragraph{Learning-augmented algorithms.}
Prediction-based guarantees also appear in
caching~\cite{LykourisVassilvitskii2018,Rohatgi2020,Wei2020},
ski rental~\cite{PurohitEtAl2018,GollapudiPanigrahi2019},
scheduling and speed scaling~\cite{LattanziEtAl2020,BamasEtAl2020SpeedScaling},
metrical task systems~\cite{AntoniadisEtAl2023Metric}, online
covering~\cite{BamasEtAl2020,AnandEtAl2022}, and matching and
allocation~\cite{LavastidaEtAl2021}. Knapsack models use predictions
of item frequencies~\cite{ImEtAl2021}, the average size of items in
an optimal solution~\cite{BoyarEtAl2024}, or intervals bounding
item sizes~\cite{GehnenEtAl2024}. Related work addresses online
conversion with switching costs~\cite{LechowiczEtAl2024}, 
budget-feasible mechanism design~\cite{AmanatidisEtAl2026}, and consumer utility maximization with a prediction of the
highest-valued agent's identity~\cite{pmlr-v306-goldner26a}.
Other work combines advice from multiple
experts~\cite{GollapudiPanigrahi2019,AnandEtAl2022}, learns online
algorithms from distributional advice~\cite{DiakonikolasEtAl2021},
or learns predictors using algorithmic performance
bounds~\cite{KhodakEtAl2022}. Mitzenmacher and
Vassilvitskii~\cite{MitzenmacherVassilvitskii2021} survey this broader
framework. Optimal or near-optimal consistency--robustness tradeoffs
are known for ski rental and non-clairvoyant
scheduling~\cite{WeiZhang2020}, online conversion~\cite{SunEtAl2021}, paging~\cite{pmlr-v306-chen26gt}, 
and online knapsack~\cite{DaneshvaramoliEtAl2025}.

\subsection{Organization}

Section~\ref{sec:model} fixes the model and states the results.
Section~\ref{aux:sentinel} solves the sentinel problem and derives
the robustness upper bound. Section~\ref{sec:multiple-predictions}
gives the matching algorithm using two predictions and proves its
guarantee. Section~\ref{sec:one-prediction} gives the optimal
algorithm and matching upper bound for a single prediction.
Section~\ref{sec:deterministic} gives the optimal deterministic
algorithm and proves both its robustness and the smooth guarantee
of a deterministic variant.
Appendix~\ref{app:ordinal} supplies the numerical-to-ordinal
reductions and population coupling. Appendices~\ref{app:numerical}
and~\ref{app:sentinel-iteration} evaluate the sentinel value and
construct its thresholds. Appendix~\ref{app:unknown-second}
examines a second predicted value supplied without its identity.
Appendices~\ref{app:smooth-multiple} and~\ref{app:smooth-single}
give the smooth guarantees for the randomized algorithms.

\section{Preliminaries}
\label{sec:model}

There are \(n\) labeled candidates with fixed values \(v_i>0\).
The algorithm knows \(n\) and receives \(k\) predictions, each
consisting of a candidate's identity and a predicted value. These
candidates are predicted to be the top \(k\), where \(1\le k\le n\).
The identities are part of the input; Appendix~\ref{app:unknown-second}
shows that omitting the second identity changes the optimal robustness.
Relabel the supplied candidates as \(1,\ldots,k\) so that
\[
 \hat v_1\ge\hat v_2\ge\cdots\ge\hat v_k>0,
\]
breaking prediction ties arbitrarily, and label the remaining
candidates \(k+1,\ldots,n\). These labels reflect the predictions;
the true values remain arbitrary. Candidate~1 is the
\emph{predicted-best candidate}. All values and predictions are
fixed before the arrivals.

Candidates arrive in a uniformly random permutation.
When candidate~\(i\) arrives, the algorithm observes its identity,
value \(v_i\), and position in the arrival order, and must immediately
accept or reject it.
Decisions are irrevocable, and at most one candidate may be accepted.

For randomized algorithms, we use an equivalent continuous-time
representation~\cite{Kleinberg2005,Bruss1984,FeldmanEtAl2011,KarisaniEtAl2026}. Each candidate has an independent arrival time
\(T_i\sim\operatorname{Unif}[0,1]\), and candidates are processed
in increasing order of these times. On arrival, the algorithm
observes \((i,T_i,v_i)\). This representation can be simulated in the random-order model
using private randomness. Before the arrivals, sample \(n\)
independent uniform numbers and sort them. Assign the \(j\)th
order statistic to the \(j\)th arrival.
Since the arrival permutation is independent of the sampled order
statistics, the resulting labeled times have exactly the joint
distribution of independent uniform arrivals.
Conversely, an algorithm for the random-order model can be run
in the continuous-time representation using the arrival positions.
The sampled times in this simulation are part of the algorithm's
private randomness.

Write \(\OPT=\max_i v_i\), and let
\(X\in\{1,\ldots,n\}\cup\{\perp\}\) denote the selected candidate,
with \(X=\perp\) if none is selected. The reward is
\(\mathrm{ALG}=v_X\) when \(X\ne\perp\), and zero otherwise. All policies are measurable, and probabilities and expectations
are taken over the uniformly random arrival permutation and any
private randomness used by the algorithm, including the simulated
arrival times. Throughout,
comparisons break value ties by increasing candidate label.
Let \(i^\star\) be the largest candidate under this order, so
\(v_{i^\star}=\OPT\). An arriving candidate is a \emph{record} if it is larger than every
previously arrived candidate.
\begin{definition}
The predictions are \emph{correct} if
\(v_i=\hat v_i\) for every \(i\le k\) and
\(v_i\le\hat v_k\) for every \(i>k\).
An algorithm is \emph{perfectly consistent} if it selects candidate~1
with probability one, that is, \(\Prb(X=1)=1\), whenever the
predictions are correct.
\end{definition}

\begin{theorem}
\label{thm:main}
For each \(k\ge1\), there is a perfectly consistent algorithm that
satisfies \(\Prb(X=i^\star)\ge R_k\) for every \(n\ge k\) and
arbitrary predictions, where
\begin{equation}
 R_k=
 \begin{cases}
 W^\star=(1+e^{-2})/4,&k=1,\\
 S^\star\approx0.306,&k\ge2,
 \end{cases}
 \label{eq:optimal-robustness}
\end{equation}
and \(S^\star\) is the value of the sentinel problem in
Section~\ref{aux:sentinel}. The algorithm uses at most the two
largest supplied predictions.
\end{theorem}

\begin{theorem}
\label{thm:universal-upper}
No perfectly consistent algorithm given predictions for all \(n\)
candidates can guarantee an expected reward ratio
\(\E[\mathrm{ALG}]/\OPT\ge r\) for any constant \(r>S^\star\)
uniformly over all input sizes, even when the predictions are
pairwise distinct.
\end{theorem}

Section~\ref{sec:optimality} proves Theorem~\ref{thm:universal-upper},
and Section~\ref{sec:multiple-predictions} gives the matching
probability guarantee. Section~\ref{sec:one-prediction} proves both
bounds for a single prediction. Thus, for each fixed \(k\), no
perfectly consistent algorithm can guarantee robustness greater than
\(R_k\) for every \(n\ge k\).

We also give a smooth competitive guarantee for imperfect
predictions. The error accounts
for both the supplied values and the predicted top set.

\begin{definition}
\label{def:prediction-error}
The prediction error is
\begin{equation}
 \eps_k=
 \max\left\{
   \max_{i\le k}\left|1-\frac{\hat v_i}{v_i}\right|,
   \max_{i>k}\left(1-\frac{\hat v_k}{v_i}\right)_+
 \right\},
 \label{eq:top-k-error}
\end{equation}
where \(x_+=\max\{x,0\}\) and a maximum over an empty set is zero.
\end{definition}

The first term measures the accuracy of the supplied values; the
second measures how much an omitted candidate exceeds the smallest
supplied prediction. Thus \(\eps_k=0\) exactly when the predictions
are correct. In the two endpoint cases,
\begin{align}
 \eps_1
 &=\max\left\{
     \left|1-\frac{\hat v_1}{v_1}\right|,
     \left(1-\frac{\hat v_1}{\OPT}\right)_+
   \right\},
 \label{eq:one-error}\\
 \eps_n&=\max_{i\le n}\left|1-\frac{\hat v_i}{v_i}\right|.
 \label{eq:full-error}
\end{align}
The quantity \(\eps_1\) coincides with the single-choice error of
Fujii and Yoshida~\cite[Section~6.1]{FujiiYoshida2024}. More generally,
\(\eps_k\) is algebraically equivalent to their error for the
predicted top-\(k\) set~\cite[Section~6.2]{FujiiYoshida2024}, with the
empty-set convention above when \(k=n\). In their multiple-choice
problem, \(k\) counts selections; here it counts supplied predictions.

\begin{theorem}
\label{thm:smooth}
For each \(k\ge1\), there is an algorithm using
only the largest \(\min\{k,2\}\) supplied predictions that,
without knowing the prediction error, satisfies
\begin{equation}
 \frac{\E[\mathrm{ALG}]}{\OPT}
 \ge
 \begin{cases}
 \max\{\frac{1-\eps_1}{1+\eps_1},R_k\}, & k=1,\\[2pt]
 \max\{\frac{1-\eps_2}{1+\eps_2},R_k\}, & k\ge2.
 \end{cases}
 \label{eq:main-guarantee}
\end{equation}
\end{theorem}

The algorithms and proofs appear in
Appendices~\ref{app:smooth-multiple} and~\ref{app:smooth-single}.
The following elementary observation explains why retaining only
one or two predictions suffices for the error-dependent term.

\begin{proposition}
\label{prop:prediction-truncation}
For \(1\le d\le k\), retain only the predictions for candidates
\(1,\ldots,d\), and let \(\eps_d\) be their error as defined in
\eqref{eq:top-k-error}. Then \(\eps_d\le\eps_k\). Moreover,
\[
 \frac{v_1}{\OPT}\ge\frac{1-\eps_k}{1+\eps_k}.
\]
\end{proposition}
\begin{proof}
The errors of candidates retained in \([d]\) are unchanged. For
\(d<i\le k\),
\[
 \left(1-\frac{\hat v_d}{v_i}\right)_+
 \le\left(1-\frac{\hat v_i}{v_i}\right)_+
 \le\eps_k.
\]
For \(i>k\), the one-sided error cannot increase because
\(\hat v_d\ge\hat v_k\). This proves truncation.

If \(\eps_k<1\), then \(v_1\ge\hat v_1/(1+\eps_k)\). For
\(i\le k\), we have \(v_i\le\hat v_i/(1-\eps_k)\); for
\(i>k\), we have \(v_i\le\hat v_k/(1-\eps_k)\).
Since every supplied prediction is at most \(\hat v_1\), it follows
that \(\OPT\le\hat v_1/(1-\eps_k)\), proving the reward bound.
For \(\eps_k\ge1\), the claimed lower bound is nonpositive.
\end{proof}

Since \((1-x)/(1+x)\) decreases for \(x\ge0\), a guarantee in terms
of \(\eps_d\) implies the corresponding guarantee in terms of
\(\eps_k\). Consequently, Theorem~\ref{thm:smooth} also gives the guarantee
\(\max\{\frac{1-\eps_k}{1+\eps_k},R_k\}\)
for every \(k\).

For deterministic algorithms, one prediction suffices to attain
the optimal robustness under perfect consistency.

\begin{theorem}
\label{thm:deterministic}
There is a perfectly consistent deterministic algorithm using only
the identity and predicted value of candidate~1 that satisfies
\[
 \Prb(X=i^\star)\ge 0.25
\]
for every \(n\) and arbitrary predictions.
\end{theorem}

\begin{theorem}
\label{thm:deterministic-smooth}
There is a perfectly consistent deterministic algorithm using only
the identity and predicted value of candidate~1 that, without knowing
\(\eps_1\), satisfies
\begin{equation}
 \frac{\E[\mathrm{ALG}]}{\OPT}
 \ge\max\left\{0.25,\frac{1-\eps_1}{1+\eps_1}\right\}
 \label{eq:deterministic-smooth}
\end{equation}
for every \(n\) and arbitrary predictions.
\end{theorem}

Section~\ref{sec:deterministic} gives the algorithms and proves
Theorems~\ref{thm:deterministic} and~\ref{thm:deterministic-smooth}.

We will use the following classical cutoff bound
\cite[Section~2.2]{Gnedin2022}.

\begin{lemma}
\label{lem:classical-cutoff}
Let \(m\ge1\) candidates have independent uniform arrival times
in \([0,1]\), and fix \(s\in(0,1)\). The cutoff-\(s\) rule rejects
every arrival before time \(s\) and then accepts the first record.
Its probability of selecting the maximum is
\begin{equation}
 Q_m(s)=\frac{(1-s)^m}{m}
       +s\sum_{j=1}^{m-1}\frac{(1-s)^j}{j}
       \ge s\log\frac1s.
 \label{aux:cutoff-probability}
\end{equation}
\end{lemma}

\section{The sentinel problem}
\label{aux:sentinel}
\label{sec:auxiliary}

The stopping restriction below comes from perfect consistency.
While an arrival prefix is compatible with all predictions being
correct and the predicted-best candidate being uniquely optimal,
the algorithm must reject every earlier arrival and accept the
predicted-best candidate on arrival.
If some other values are raised above all predictions, their first
arrival reveals the error and releases this restriction. The predicted-best candidate therefore acts as a sentinel. If it arrives
before the first raised candidate, the algorithm must accept it and
therefore misses the maximum. The algorithm does not know in advance how
many candidates have been raised. Section~\ref{sec:optimality} makes this reduction precise.

\subsection{Problem and algorithm}
\begin{problemstatement}{Secretary problem with a sentinel}

\noindent\textbf{Input.}
There are $m\ge1$ candidates with distinct ranks, and one sentinel.
The number $m$ and the candidates' ranks are unknown to the algorithm.

\smallskip
\noindent\textbf{Arrivals and information.}
All candidates and the sentinel have independent uniform arrival
times in $[0,1]$. The algorithm recognizes the sentinel. At a candidate
arrival it observes the time and the candidate's rank relative to
previously observed candidates, but no numerical value.

\smallskip
\noindent\textbf{Acceptance restriction.}
If the sentinel arrives before the first candidate, the algorithm
immediately fails. Otherwise it may accept at most one candidate,
irrevocably and only at its arrival. The sentinel cannot be accepted, and its arrival after the first candidate has no effect.

\smallskip
\noindent\textbf{Objective.}
Maximize the worst-case probability of accepting the largest
candidate, over all possible candidate counts. Making no acceptance
is a failure.
\end{problemstatement}
\par\medskip

We first solve this relative-rank stopping problem.
Section~\ref{sec:optimality} then shows that its value also bounds
the robustness of algorithms observing numerical values, via a
numerical-to-ordinal reduction.

Let $S^\star$ be the optimal worst-case success probability in the
sentinel problem, and let $p_m(\boldsymbol{\tau})$ be the success probability of
the threshold policy in Algorithm~\ref{alg:sentinel-threshold} with
$m$ candidates.

\begin{theorem}
\label{thm:spike-value}
There is a deterministic threshold sequence
$\boldsymbol{\tau}^\star\in[0,1]^{\mathbb N}$ such that
\[
 p_m(\boldsymbol{\tau}^\star)\ge S^\star
 \qquad\text{for every }m\ge1.
\]
Thus one threshold policy attains the optimal worst-case success
probability without knowing the number of candidates. Equivalently,
\[
 S^\star=\max_{\boldsymbol{\tau}\in[0,1]^{\mathbb N}}\inf_{m\ge1}p_m(\boldsymbol{\tau}).
\]
\end{theorem}

The value is $S^\star\approx0.306$; Appendix~\ref{app:numerical}
gives its numerical evaluation.

\paragraph{Algorithm.}
Algorithm~\ref{alg:sentinel-threshold} uses a threshold sequence
$\boldsymbol{\tau}=(\tau_1,\tau_2,\ldots)$. It accepts the $j$th candidate if that
candidate is a record and arrives at or after $\tau_j$, provided the
sentinel has not already caused failure. The index counts all
candidates, including nonrecords. The optimal policy uses the fixed
sequence $\boldsymbol{\tau}^\star$ for every possible candidate count.
Appendix~\ref{app:sentinel-iteration} gives an iterative construction
of the optimal sequence and proves its uniqueness.

\begin{algorithm}[H]
\small
\caption{Sentinel selection with time thresholds}
\label{alg:sentinel-threshold}
\begin{algorithmic}[1]
\Require A time threshold $\tau_j\in[0,1]$ for each arrival index $j$.
\Ensure The selected candidate, or $\perp$ on failure.
\State $j\gets0$.
\For{each arrival $x$ at time $t\in[0,1]$}
    \If{$x$ is the sentinel}
        \If{$j=0$}
            \State \Return $\perp$. \Comment{The sentinel precedes every candidate.}
        \EndIf
        \State Ignore the sentinel.
    \Else
        \State $j\gets j+1$.
        \If{$x$ is a record and $t\ge\tau_j$}
            \State Accept $x$; \Return $x$.
        \EndIf
        \State Reject $x$.
    \EndIf
\EndFor
\State \Return $\perp$. \Comment{Time $1$ is reached without an acceptance.}
\end{algorithmic}
\end{algorithm}

\subsection{Optimality of threshold policies}
\label{aux:minimax}

We first compute the success probabilities of a fixed threshold
policy. We then solve the stopping problem for a given prior on the
candidate count and show why an optimal policy has one threshold
per arrival index. A minimax argument turns these Bayesian optima
into one deterministic policy that guarantees the minimax value
for every candidate count up to \(N\).
Finally, a limit of these policies gives a single threshold sequence
for all counts.

\paragraph{Success probabilities.}
Fix a threshold sequence $\boldsymbol{\tau}$, and write
$q_j(t)=\ind\{t\ge\tau_j\}$. We first compute the probability that
all observed candidates have been rejected and the sentinel has not
caused failure. In an experiment with exactly $j$ candidates, define
\[
 s_j(t)=\frac1{j!}\Prb\bigl(\text{all $j$ candidates arrive by $t$
 and the policy is still running at $t$}\bigr).
\]
Dividing by $j!$ removes the density of the ordered arrival times.
For $j=0$, only the sentinel is present, so $s_0(t)=1-t$.

Successive relative ranks are independent, and the $j$th candidate is
a record with probability $1/j$. If it arrives at time $u$, it is
therefore rejected with probability $1-q_j(u)/j$. Integrating over
its arrival time gives the recursion
\[
 s_j(t)=\int_0^t\left(1-\frac{q_j(u)}j\right)s_{j-1}(u)\dd u
 \qquad(j\ge1).
\]
In an experiment with $m\ge j$ candidates, we can choose the $j$
arrivals in $\binom mj$ ways, while the remaining candidates all arrive
after $t$ with probability $(1-t)^{m-j}$. Thus
\[
 \Prb\bigl(\text{exactly $j$ candidates arrive by $t$ and the policy
 is still running}\bigr)
 =\frac{m!}{(m-j)!}(1-t)^{m-j}s_j(t).
\]
To succeed at the $j$th arrival at time $t$, the policy must still be
running just before $t$, the current candidate must be the maximum,
and $q_j(t)$ must equal one. The joint density of the first $j$
ordered times is $m!\,(1-t)^{m-j}/(m-j)!$. Independently of the
previous relative ranks, the $j$th candidate is the maximum with
probability $1/m$. Integrating the preceding $j-1$ arrival times gives
$s_{j-1}(t)$, including the sentinel-survival factor. Consequently,
\begin{equation}
 p_m(\boldsymbol{\tau})=\sum_{j=1}^m\frac{(m-1)!}{(m-j)!}
      \int_0^1q_j(t)s_{j-1}(t)(1-t)^{m-j}\dd t.
 \label{eq:spike-Pk}
\end{equation}

\paragraph{Finite-count approximation.}
First consider the sentinel problem when the algorithm is told that
the number of candidates belongs to $\{1,\ldots,N\}$, but is not told
its actual value. Let $S_N$ be the supremum, over all online policies
including randomized ones, of their worst-case success probability
in this problem. For a prior $\pi$ on $\{1,\ldots,N\}$, let $F_N(\pi)$
be the best average success probability over the same class of
policies when the prior is known. Neither definition restricts the
policy to time thresholds.

Writing $\Delta_N$ for the set of such priors, we will prove
\begin{equation}
 S_N=\max_{\boldsymbol{\tau}\in[0,1]^N}\min_{1\le m\le N}p_m(\boldsymbol{\tau})
    =\min_{\pi\in\Delta_N}F_N(\pi),
 \label{eq:spike-finite-minimax}
\end{equation}
and then pass to a single threshold sequence that works for every
candidate count. In particular, the first equality establishes that
a deterministic threshold policy is optimal among all policies.

\paragraph{Bayesian optimization.}
Fix a prior $\pi\in\Delta_N$. At a record arrival, accepting succeeds
exactly when the current candidate is the maximum; rejecting gives
the optimal probability of selecting the maximum later. These two
conditional probabilities depend only on the arrival index $j$ and
time $t$. The observed relative ranks provide no information about
the total count, and the sentinel provides none after the first
candidate has arrived without failure.

After removing a common likelihood factor, write $A_j(x)$ for the
acceptance value and $C_j(x)$ for the continuation value, where
$x=1-t$:

\[
 A_j(x)=\sum_{m=j}^N\pi_m\binom{m-1}{j-1}x^{m-j}
 \quad(1\le j\le N),\qquad C_N(x)=0,
\]
\begin{equation}
 C_j(x)=\int_0^x\left[
    \max\{A_{j+1}(y),C_{j+1}(y)\}+jC_{j+1}(y)
                       \right]\dd y\quad(j<N).
 \label{eq:spike-bayes}
\end{equation}
The next lemma derives the conditional values and their normalization,
and shows that the optimal decisions have the threshold form.
Its final statement, for priors assigning positive mass to every
count, will let us obtain a single deterministic policy that attains
the minimax guarantee for each count separately.

\begin{lemma}
\label{aux:bayes}
The Bayesian value is
\begin{equation}
 F_N(\pi)=\int_0^1x\max\{A_1(x),C_1(x)\}\dd x.
 \label{eq:spike-F}
\end{equation}
At the $j$th arrival, if the candidate is a record, acceptance is
optimal when $A_j(1-t)\ge C_j(1-t)$. There is a Bayesian optimal
policy with one time threshold for each arrival index. If
$\pi_m>0$ for every $1\le m\le N$, all Bayesian optimal policies
have the same success probability for each candidate count.
\end{lemma}

\begin{proof}
\emph{Conditional acceptance and continuation values.}
Let $M$ be the random total number of candidates. Condition on the
complete observed history at the $j$th candidate arrival at time $t$:
the candidate arrival times and relative ranks, the sentinel's
observed history, and the fact that no candidate has been accepted
and the sentinel has not caused failure. For a fixed $M=m$, the
likelihood of the candidate arrival times is
$m!\,(1-t)^{m-j}/(m-j)!$. The relative ranks, sentinel observations,
and past decisions contribute factors independent of $m$.
Consequently, with
\[
 Z_j(x)=\sum_{m=j}^N\pi_m\frac{m!}{(m-j)!}x^{m-j},
\]
the posterior probabilities are
\begin{equation*}
 p_{j,m}(t):=\Prb(M=m\mid\text{observed history})
 =\frac{\pi_m\,m!\,(1-t)^{m-j}/(m-j)!}{Z_j(1-t)}.
\end{equation*}
All denominators below are positive at reachable states, almost
surely. Conditional on $M=m$ and the current candidate being a
record, it is the maximum with probability $j/m$. Hence its
conditional acceptance value is
\[
 \mathsf{Acc}_j(t)=\sum_{m=j}^Np_{j,m}(t)\frac jm.
\]
Let $\mathsf{Cont}_j(t)$ be the optimal conditional success probability
after rejecting the current candidate. The conditional law of the
future depends only on $j$ and $t$, so this continuation value is the
same whether or not the current candidate is a record.

For $m>j$, the next candidate arrival has conditional density
\[
 \frac{(m-j)(1-s)^{m-j-1}}{(1-t)^{m-j}}
 \qquad(t<s<1).
\]
Averaging over the posterior gives the density
\[
 f_j(s\mid t)=\frac{Z_{j+1}(1-s)}{Z_j(1-t)}.
\]
Its integral is $1-p_{j,j}(t)$; the remaining probability corresponds
to having no candidate left. At that next arrival, the candidate is
a record with probability $1/(j+1)$, independently of its time and
all previous relative ranks. A nonrecord cannot be the maximum and
may be rejected. Thus $\mathsf{Cont}_N=0$, and the Bellman
equation is
\[
 \mathsf{Cont}_j(t)=\int_t^1 f_j(s\mid t)
 \left[
 \frac{\max\{\mathsf{Acc}_{j+1}(s),\mathsf{Cont}_{j+1}(s)\}}{j+1}
 +\frac{j\,\mathsf{Cont}_{j+1}(s)}{j+1}
 \right]\dd s.
\]
Now multiply both conditional values by $Z_j(x)/j!$, with $x=1-t$.
The acceptance value becomes
\[
 \frac{Z_j(x)}{j!}\mathsf{Acc}_j(1-x)
 =\sum_{m=j}^N\pi_m\binom{m-1}{j-1}x^{m-j}=A_j(x).
\]
Writing $C_j(x)=Z_j(x)\mathsf{Cont}_j(1-x)/j!$, substitution into
the Bellman equation cancels the likelihood factors and yields
\eqref{eq:spike-bayes}. The common positive factor shows that a
record should be accepted precisely when $A_j(1-t)\ge C_j(1-t)$,
with either action allowed in case of equality.

Finally, the first candidate arrives at time $t$ with density
$Z_1(1-t)$, and the independent sentinel arrives later with
probability $1-t$. Therefore
\[
 F_N(\pi)=\int_0^1(1-t)Z_1(1-t)
       \max\{\mathsf{Acc}_1(t),\mathsf{Cont}_1(t)\}\dd t,
\]
which gives~\eqref{eq:spike-F} after the same normalization.

\emph{Threshold structure.}
Set $\mathcal Q_j=C_j/A_j$ on reachable arrival indices. Since
$A_j'=jA_{j+1}$,
\[
 C_j'=A_j'\Phi_j(\mathcal Q_{j+1}),\qquad
 \Phi_j(q)=q+\frac{\max\{1,q\}}j.
\]
Starting from the largest count in the support of $\pi$, where
$\mathcal Q_j=0$, suppose that $\mathcal Q_{j+1}$ is nondecreasing
in $x$. The identities
\[
 A_j(x)=\pi_j+\int_0^xA_j'(y)\dd y,\qquad
 C_j(x)=\int_0^xA_j'(y)\Phi_j(\mathcal Q_{j+1}(y))\dd y
\]
express $\mathcal Q_j(x)$ as a weighted running average of the
nondecreasing function $\Phi_j(\mathcal Q_{j+1})$, with an additional
mass $\pi_j$ at value zero. This average is nondecreasing. Thus the
acceptance set $\mathcal Q_j(x)\le1$ is an initial interval in $x$,
equivalently a final interval in time $t$.

\emph{Uniqueness of the success vector.}
If every $\pi_j>0$, then for $j<N$ the positive mass at zero makes
the running average strictly smaller than its current integrand.
Since $A_j'(x)>0$ for $x>0$, $\mathcal Q_j$ is strictly increasing.
The optimal record action is therefore unique except at one possible
threshold time; at the $N$th arrival a record is accepted. Nonrecords
have positive continuation value before the $N$th arrival and cannot
be optimally accepted. Backward induction now shows that all optimal
policies have the same success vector. Full support ensures that a
null event under the prior is null for every count separately.
\end{proof}

\begin{proof}[Proof of Theorem~\ref{thm:spike-value}]
\emph{Bayesian minimax identity.}
Let $\mathcal C_N\subseteq[0,1]^N$ be the closure of the success vectors
attainable by randomized policies. It is compact and convex. Minimax
for the bilinear payoff $\pi\cdot \mathbf p$ gives
\[
 S_N=\max_{\mathbf p\in\mathcal C_N}\min_{\pi\in\Delta_N}\pi\cdot \mathbf p
    =\min_{\pi\in\Delta_N}\max_{\mathbf p\in\mathcal C_N}\pi\cdot \mathbf p
    =\min_{\pi\in\Delta_N}F_N(\pi).
\]

\emph{Deterministic attainment.}
We next show that one threshold vector attains $S_N$. For each fixed
$m$, $p_m$ is continuous in its first $m$ thresholds: under a common
set of arrival times, the decisions converge whenever no arrival
occurs exactly at a limiting threshold, an event of probability one.
Choose $0<\delta<1/N$ and minimize $F_N$ over priors satisfying
$\pi_j\ge\delta$. Write $\mathbf p(\boldsymbol{\tau})=(p_1(\boldsymbol{\tau}),\ldots,p_N(\boldsymbol{\tau}))$.
The formula
\[
 F_N(\pi)=\max_{\boldsymbol{\tau}\in[0,1]^N}\pi\cdot\mathbf p(\boldsymbol{\tau})
\]
implies continuity and existence of a minimizer. At a full-support
prior the maximizing success vector $\mathbf p$ is unique by
Lemma~\ref{aux:bayes}. The directional derivative of $F_N$ along
any feasible direction $u$ is therefore $u\cdot \mathbf p$. Indeed, comparing
optimizers at $\pi$ and $\pi+hu$, compactness gives limiting optimal
thresholds at $\pi$, and uniqueness of their success vector makes
the directional difference quotient converge to $u\cdot \mathbf p$.

Write a minimizing prior as
$\pi=\delta\mathbf1+(1-N\delta)w$, with $w\in\Delta_N$, and denote
its success vector by $\mathbf p$. The derivative in every feasible direction
$e_j-w$ is nonnegative. Hence $p_j\ge\lambda:=w\cdot \mathbf p$ for every
$j$, and
\[
 F_N(\pi)-\lambda
   =\delta\sum_{j=1}^N(p_j-\lambda)\le N\delta.
\]
Every coordinate of this threshold policy is therefore at least
$S_N-N\delta$. Letting $\delta$ decrease to zero and taking a
convergent subsequence of threshold vectors proves attainment of
\eqref{eq:spike-finite-minimax}.

\emph{Passing to a single threshold sequence.}
The sequence $S_N$ is nonincreasing. Every policy for the original
sentinel problem is feasible when a count bound is supplied, so
$S^\star\le\inf_{N\ge1}S_N$.
For each $N$, extend an optimal finite threshold vector $\boldsymbol{\tau}^{(N)}$
arbitrarily to an infinite sequence. Compactness of $[0,1]$ and a
diagonal subsequence give $N_\ell\to\infty$ and one sequence
$\boldsymbol{\tau}^\star$ such that
$\tau_j^{(N_\ell)}\to\tau_j^\star$ for every fixed $j$.
For any fixed candidate count $m$, continuity of $p_m$ gives
\[
 p_m(\boldsymbol{\tau}^\star)
 =\lim_{\ell\to\infty}p_m(\boldsymbol{\tau}^{(N_\ell)})
 \ge\lim_{\ell\to\infty}S_{N_\ell}
 =\inf_{N\ge1}S_N.
\]
The same sequence therefore guarantees $\inf_N S_N$ for every count.
By the definition of $S^\star$, this proves attainment and
\begin{equation}
 S^\star=\lim_{N\to\infty}S_N
     =\inf_{N\ge1}\min_{\pi\in\Delta_N}F_N(\pi).
 \label{eq:spike-infinite-value}
\end{equation}
\end{proof}

\subsection{The robustness upper bound}
\label{sec:optimality}
\label{upper:sentinel-obstruction}
\label{upper:population}
We now prove Theorem~\ref{thm:universal-upper} in the random-order
model of Section~\ref{sec:model}. The theorem bounds the worst-case
expected reward ratio by \(S^\star\) for every perfectly consistent
algorithm, allowing private randomization and access to all predictions.
We first reduce the original problem to a finite ordinal experiment
with known input size, and then compare its value with that of the
continuous-time sentinel problem through Lemma~\ref{upper:coupling}.

\paragraph{The baseline--spike construction.}
Fix \(N\ge1\), a prior \(\pi\in\Delta_N\), an input size
\(n\ge N+1\), and numbers \(1>d_2>\cdots>d_n>0\). Set
\[
 \hat v_1=v_1=1,
 \qquad
 \hat v_i=d_i\quad(i\ne 1).
\]
All \(n\) predictions are distinct. For \(i\ne 1\), let
\(v_i\) be either its \emph{baseline} value \(d_i\) or a
\emph{spike} greater than one.

On the instance with no spikes, all predictions are correct and
candidate~1 is uniquely optimal. Until the first spike appears, the
observations remain compatible with this instance. Perfect consistency
therefore forces rejection of every baseline before the first
spike and acceptance of candidate~1 if it arrives before every spike. Each such labeled prefix has positive probability under the zero-error
instance. Conditional on each such prefix, these actions are therefore
forced almost surely over the algorithm's internal randomness. Thus candidate~1 imposes the sentinel's stopping restriction on the
spikes. The algorithm still sees numerical values, candidate labels,
and baseline arrivals, and knows \(n\).

\paragraph{From numerical values to ranks.}
Consider the following ordinal experiment. Draw a spike count
\(m\) from \(\pi\), choose \(m\) of the \(n-1\) labels other
than candidate~1 uniformly as spikes, and assign their ranks uniformly,
independently of the fixed numbers \(d_i\). Each remaining label
\(i\) is a baseline of value \(d_i\), and the \(n\) labels arrive
in a uniformly random order.

The policy knows \(n\), \(\pi\), and the fixed prediction vector,
but not \(m\). At each arrival it observes the label, arrival
position, candidate type, and relative spike rank. A baseline's
value is already determined by its label. It must reject baselines before the
first spike and fails if candidate~1 precedes every spike. Otherwise,
it may accept at most one candidate on arrival and succeeds
only by selecting the largest spike. Let \(V_n(\pi)\) be the
optimal average success probability in this experiment. Its value does
not depend on the particular \(d_i\): these are fixed data attached
to labels, and the policies may already depend arbitrarily on labels.

\begin{lemma}
\label{upper:ordinal-reduction}
For every \(\xi>0\), every perfectly consistent algorithm given
all \(n\) predictions has an instance from the
baseline--spike family above with expected reward ratio at most
\(V_n(\pi)+\xi\).
\end{lemma}

We apply Gravin, Sun, and Tang~\cite[Theorem~3.1]{GravinSunTang2023},
which transfers upper bounds for ordinal online algorithms to algorithms
observing numerical values, up to an arbitrarily small loss.
To represent the baseline--spike experiment,
we add an initial reference item whose comparisons identify which
candidates are spikes. A transformation of the resulting integer values
separates successive spikes by an arbitrarily large factor, making
the expected reward ratio arbitrarily close to the probability of
selecting the largest spike. Appendix~\ref{ord:spike-proof} gives
the construction and verifies that its ordinal value is \(V_n(\pi)\).

\paragraph{Comparison with the sentinel problem.}
The ordinal experiment still reveals the total size \(n\) and
the baseline arrivals. The next lemma bounds the advantage of
this information when the spike count is bounded by \(N\).

\begin{lemma}
\label{upper:coupling}
For every \(\pi\in\Delta_N\) and \(n\ge N+1\),
\begin{equation}
 0\le V_n(\pi)-F_N(\pi)\le\frac{N(N+1)}{2n}.
 \label{upper:coupling-bound}
\end{equation}
\end{lemma}

For the lower bound, privately sample \(n\) independent uniform
times and assign their order statistics to successive arrivals
of the ordinal experiment. Ignoring baselines and running a
Bayesian optimal sentinel policy then gives success probability
\(F_N(\pi)\).

For the reverse bound, partition \([0,1]\) into \(n\) equal
slots. Use the arrival slots of the spikes and sentinel to
simulate a finite ordinal policy, inserting virtual baselines
with value \(d_i\) at their assigned labels \(i\) in earlier empty
slots. For a fixed spike count \(m\),
conditional on the \(m+1\) special arrivals occupying distinct
slots, their slots are uniform without replacement. Together
with the random labels and spike ranks, this is exactly the
count-\(m\) ordinal experiment.

A collision has probability at most \(\binom{m+1}{2}/n\),
which bounds the loss for that count. Applying this comparison
separately for each \(m\), then averaging with the original
weights \(\pi_m\), proves the upper bound.
The complete online construction is given in
Appendix~\ref{ord:coupling-proof}.

\begin{proof}[Proof of Theorem~\ref{thm:universal-upper}]
Let \(R\) be a uniform guarantee on the expected reward ratio
\(\E[\mathrm{ALG}]/\OPT\), and fix \(N\ge1\) and \(\pi\in\Delta_N\).
For every \(\xi>0\) and all sufficiently large
\(n\ge N+1\), Lemmas~\ref{upper:ordinal-reduction}
and~\ref{upper:coupling} give
\[
 R
 \le V_n(\pi)+\xi
 \le F_N(\pi)+\frac{N(N+1)}{2n}+\xi.
\]
Letting \(\xi\) decrease to zero and \(n\) tend to infinity
gives \(R\le F_N(\pi)\). Taking the infimum over \(N\)
and \(\pi\in\Delta_N\), \eqref{eq:spike-infinite-value} yields
\[
 R
 \le\inf_{N\ge1}\min_{\pi\in\Delta_N}F_N(\pi)
 =S^\star.
\]
\end{proof}

The bound also applies when fewer predictions are supplied, since an
algorithm given all predictions can retain any prescribed number
of the largest ones and ignore the rest.

The next section gives a perfectly consistent algorithm attaining this
bound. The smooth guarantee is proved in
Appendix~\ref{app:smooth-multiple}.

\section{An optimal algorithm using two predictions}
\label{sec:multiple-predictions}

We attain the bound \(S^\star\) from Section~\ref{aux:sentinel}
using only \(\hat v_1\ge\hat v_2\) and their candidate identities.
The algorithm waits for candidate~1 while the prediction checks
pass. An error activates a record rule with one early exception
for candidate~2; a value above \(\hat v_1\) activates the sentinel
policy. The analysis controls early stopping to transfer the
sentinel guarantee, then treats inputs without large values.

\subsection{Algorithm}
\label{sec:algorithm}

A candidate is \emph{good} if it satisfies
\[
 \begin{cases}
 v_i=\hat v_i,&i\in\{1,2\},\\
 v_i\le\hat v_2,&i\ge3,
 \end{cases}
\]
and \emph{bad} otherwise.
Candidate~1 is \emph{normal} if \(v_1=\hat v_1\), and \emph{low}
if \(v_1<\hat v_1\). A candidate is \emph{large} if its value
exceeds \(\hat v_1\). Set \(c=\sqrt2-1\).

The algorithm starts in \textsc{Wait}. A large arrival takes priority
in every state and permanently switches to \textsc{Large}.
In \textsc{Wait}, reject good candidates other than candidate~1,
and accept candidate~1 if it is normal. A bad nonlarge arrival
enters \textsc{Recovery} and is processed there immediately.
In \textsc{Recovery}, accept the current candidate precisely when
\begin{equation}
 i\text{ is a record},\qquad
 t\ge c\quad\text{or}\quad(i=2\text{ and }v_2=\hat v_2).
 \label{eq:exact-recovery}
\end{equation}
In \textsc{Large}, reject nonlarge candidates and apply the fixed
sentinel thresholds to the large arrivals. The arrival that enters
this state is included in the count; all times remain in \([0,1]\).

\begin{algorithm}[htbp]
\caption{An optimal perfectly consistent algorithm using two predictions}
\label{alg:unified}
\small
\begin{algorithmic}[1]
\Require \(n\), predictions \(\hat v_1\ge\cdots\ge\hat v_k\) with \(k\ge2\), and sentinel thresholds \(\boldsymbol\tau^\star\).
\Ensure The selected candidate, or \(\perp\).
\State \(c\gets\sqrt2-1\), \(q\gets0\), \(\mathrm{state}\gets\text{\textsc{Wait}}\).
\For{each arrival \((i,v_i,t)\)}
  \State \(\mathit{record}\gets\) whether \(i\) is larger than every previous arrival.
  \If{\(v_i>\hat v_1\)}
    \State \(\mathrm{state}\gets\text{\textsc{Large}}\).
  \ElsIf{\(\mathrm{state}=\text{\textsc{Wait}}\) and \(i\) is bad}
    \State \(\mathrm{state}\gets\text{\textsc{Recovery}}\).
  \EndIf
  \If{\(\mathrm{state}=\text{\textsc{Wait}}\)}
    \If{\(i=1\)}
      \State Accept \(i\); \Return \(i\).
    \EndIf
  \ElsIf{\(\mathrm{state}=\text{\textsc{Recovery}}\)}
    \If{\(\mathit{record}\) and \((t\ge c\text{ or }(i=2\text{ and }v_2=\hat v_2))\)}
      \State Accept \(i\); \Return \(i\).
    \EndIf
  \ElsIf{\(\mathrm{state}=\text{\textsc{Large}}\)}
    \If{\(v_i>\hat v_1\)}
      \State \(q\gets q+1\).
      \If{\(\mathit{record}\) and \(t\ge\tau_q^\star\)}
        \State Accept \(i\); \Return \(i\).
      \EndIf
    \EndIf
  \EndIf
  \State Reject \(i\).
\EndFor
\State \Return \(\perp\).
\end{algorithmic}
\end{algorithm}

\paragraph{Early acceptance of candidate~2.}
A good candidate~2 is accepted before \(c\) exactly when
\(T_1<T_2<c\) and it is a record. Indeed, such an acceptance
requires an earlier bad arrival. Any bad candidate other than
candidate~1 would exceed \(\hat v_2=v_2\), preventing candidate~2
from being a record. Conversely, if candidate~1 precedes a record
candidate~2, then \(v_1<v_2\le\hat v_1\), so candidate~1 is low
and has activated recovery. Before \(c\), no earlier acceptance
is possible. In particular, a normal candidate~1 prevents
early acceptance of candidate~2.

\begin{theorem}
\label{thm:competitive}
Algorithm~\ref{alg:unified} is perfectly consistent and achieves
the optimal robustness \(S^\star\).
\end{theorem}

For any instance, let \(I_0=\{i:v_i\le\hat v_1\}\). Run the
ordinary rules in \textsc{Wait} and \textsc{Recovery} on \(I_0\)
at the original arrival times, retaining the original predictions,
parameters, input size, and initial state. Let \(D\) be this
execution's acceptance time, or \(\infty\) if it accepts nothing.

\begin{lemma}
\label{lem:stopping-time}
The ordinary execution satisfies
\begin{equation}
 \Prb(D\le t)\le t,\qquad 0\le t\le1.
 \label{eq:availability}
\end{equation}
\end{lemma}

\begin{lemma}
\label{lem:ordinary-reward}
If \(\OPT\le\hat v_1\), then Algorithm~\ref{alg:unified} satisfies
\(\Prb(X=i^\star)>S^\star\).
\end{lemma}

We prove these lemmas in Sections~\ref{sec:availability}
and~\ref{sec:ordinary-reward}, respectively.

\begin{proof}[Proof of Theorem~\ref{thm:competitive}]
When the predictions are correct, candidates~1 and~2 have their
predicted values and every other value is at most \(\hat v_2\).
All candidates are good, so the algorithm remains in \textsc{Wait}
and selects candidate~1. This proves perfect consistency.

If \(\OPT\le\hat v_1\), Lemma~\ref{lem:ordinary-reward} gives the
required guarantee. Otherwise, let
\(\mathcal L=\{i:v_i>\hat v_1\}\), let
\(\mathcal H=(T_i)_{i\in\mathcal L}\), and write
\(T_{\mathrm L}=\min_{i\in\mathcal L}T_i\).
Let \(D_{\mathrm{full}}\) be the algorithm's acceptance time,
with value \(\infty\) if it accepts nothing. Couple the full
algorithm and the ordinary execution using the same arrival
times on \(I_0\). Their decisions agree before \(T_{\mathrm L}\),
so
\begin{equation}
 \{D_{\mathrm{full}}<T_{\mathrm L}\}=\{D<T_{\mathrm L}\}.
 \label{eq:ordinary-full-coupling}
\end{equation}
The variable \(D\) depends only on the ordinary arrival times,
so it is independent of \(\mathcal H\). Lemma~\ref{lem:stopping-time}
therefore gives
\begin{equation}
 \Prb(D_{\mathrm{full}}<T_{\mathrm L}\mid T_{\mathrm L}=t)
 =\Prb(D<t)\le t.
 \label{eq:conditional-early-stop}
\end{equation}

On reaching \(T_{\mathrm L}\), the algorithm applies the sentinel
thresholds to \(\mathcal L\), including its first arrival and using
the original times. Every large candidate exceeds every ordinary
candidate, so the record tests agree with those on \(\mathcal L\)
alone. Let \(w(\mathcal H)\) indicate whether this threshold rule
selects the largest member of \(\mathcal L\). Conditional on
\(\mathcal H\), the full algorithm succeeds exactly when
\(D\ge T_{\mathrm L}\) and \(w(\mathcal H)=1\). Hence
\[
 \Prb(X=i^\star\mid\mathcal H)
 =\Prb(D\ge T_{\mathrm L}\mid\mathcal H)w(\mathcal H)
 \ge(1-T_{\mathrm L})w(\mathcal H).
\]
An independent uniform sentinel arrives after \(T_{\mathrm L}\)
with conditional probability \(1-T_{\mathrm L}\). Averaging over
\(\mathcal H\) and applying Theorem~\ref{thm:spike-value} gives
\begin{equation}
 \Prb(X=i^\star)
 \ge\E[(1-T_{\mathrm L})w(\mathcal H)]
 =p_{|\mathcal L|}(\boldsymbol\tau^\star)
 \ge S^\star.
 \label{eq:sentinel-transfer}
\end{equation}
This proves robustness \(S^\star\); optimality follows from
Theorem~\ref{thm:universal-upper}.
\end{proof}

This proves Theorem~\ref{thm:main} for every \(k\ge2\).

\subsection{Stopping time}
\label{sec:availability}

\begin{proof}[Proof of Lemma~\ref{lem:stopping-time}]
The endpoints \(t=0,1\) are immediate. For \(t<c\), every acceptance
requires candidate~1 to have arrived, by the early acceptance
observation. Thus \(\{D\le t\}\subseteq\{T_1\le t\}\).

For \(c\le t<1\), we use a simple record event. Conditional on any
nonempty set of candidates arriving before \(t\), its maximum
arrives before \(c\) with probability \(c/t\). On this event there
is no record in \([c,t]\). Hence any rule that rejects before \(c\)
and accepts only records afterward survives to \(t\) with
probability at least \(c/t\). An empty prefix survives automatically.

If \(1\notin I_0\), early acceptance is impossible, so
\(\Prb(D>t)\ge c/t\ge1-t\).
If candidate~1 is low, first disable early acceptance of candidate~2.
The resulting rule has survival probability at least \(c/t\).
Restoring the exception can change survival only on
\(T_1<T_2<c\), an event of probability \(c^2/2\). Thus
\[
 \Prb(D>t)\ge\frac ct-\frac{c^2}{2}\ge1-t.
\]
Both inequalities follow from
\(c-c^2/2>1/4\ge t(1-t)\).

It remains to consider a normal candidate~1, which is the maximum
of \(I_0\). If no other candidate in \(I_0\) is bad, then
\(D=T_1\). Otherwise let \(E_t\) be the event that at least one
other bad candidate arrives before \(t\). It is independent of
\(T_1\). Conditional on \(E_t^c\), the algorithm remains in
\textsc{Wait} until candidate~1, so its survival probability is
exactly \(1-t\).

Conditional on \(E_t\) and \(T_1>t\), the record event above gives
survival probability at least \(c/t\). Conditional on \(E_t\) and
\(T_1<t\), condition further on the set of arrivals before \(t\)
and fix a bad candidate \(b\) in this set. Their arrival times
are independent and uniform on \([0,t]\). The event
\(T_b<T_1<c\), of conditional probability \(c^2/(2t^2)\),
guarantees survival: candidate~1 is rejected in \textsc{Recovery}
before \(c\), and no later candidate can be a record.
Averaging over these sets and over whether candidate~1 has arrived
gives
\[
 \Prb(D>t\mid E_t)
 \ge(1-t)\frac ct+t\frac{c^2}{2t^2}
 =\frac{c(1-t)+c^2/2}{t}\ge1-t,
\]
where the last inequality uses
\[
 (t-c)(1-t)\le\frac{(1-c)^2}{4}=\frac{c^2}{2}
 \qquad(c=\sqrt2-1).
\]
Averaging over \(E_t\) and \(E_t^c\) proves the claim.
\end{proof}

Table~\ref{tab:stopping-summary} summarizes these survival bounds.

\begin{table}[H]
\centering
\begingroup
\fontsize{10.5}{14}\selectfont
\setlength{\tabcolsep}{7pt}
\setlength{\extrarowheight}{2pt}
\renewcommand{\arraystretch}{1.15}
\arrayrulecolor{gray!35}
\begin{tabular}{@{}>{\raggedright\arraybackslash}m{0.25\linewidth} >{\raggedright\arraybackslash}m{0.37\linewidth} >{\raggedright\arraybackslash}m{\dimexpr0.38\linewidth-4\tabcolsep\relax}@{}}
\arrayrulecolor{black}\toprule[0.8pt]
\textbf{Case} & \textbf{Survival probability} & \textbf{Main argument} \\
\arrayrulecolor{gray!35}\midrule
\rowcolor{gray!9}[0pt][0pt]
\multicolumn{3}{@{}l@{}}{\rule[-5pt]{0pt}{20pt}\hspace{8pt}\textbf{Before the cutoff: \(0\le t<c\)}}\\
\addlinespace[6pt]
All cases
 & \(\Prb(D>t)\ge1-t\)
 & Every acceptance requires candidate~1 to have arrived:
 \(\{D\le t\}\subseteq\{T_1\le t\}\).\\
\addlinespace[6pt]
\rowcolor{gray!9}[0pt][0pt]
\multicolumn{3}{@{}l@{}}{\rule[-5pt]{0pt}{20pt}\hspace{8pt}\textbf{At or after the cutoff: \(c\le t<1\)}}\\
\addlinespace[6pt]
Candidate~1 is large\newline
\(1\notin I_0\)
 & \(\Prb(D>t)\ge\dfrac ct\)
 & No early acceptance is possible.\\
\addlinespace[4pt]
\cmidrule(lr){1-3}
\addlinespace[2pt]
Candidate~1 is \textbf{low}\newline
\(v_1<\hat v_1\)
 & \(\Prb(D>t)\ge\dfrac ct-\dfrac{c^2}{2}\)
 & Disabling early acceptance gives \(c/t\). Restoring it can
 cause a loss only on \(T_1<T_2<c\).\\
\addlinespace[4pt]
\cmidrule(lr){1-3}
\addlinespace[2pt]
Candidate~1 is \textbf{normal}\newline
No other bad arrival before \(t\): \(E_t^c\)
 & \(\Prb(D>t\mid E_t^c)=1-t\)
 & No error has been detected before \(t\).\\
\addlinespace[4pt]
\cmidrule(lr){1-3}
\addlinespace[2pt]
Candidate~1 is \textbf{normal}\newline
Another bad candidate arrived before \(t\): \(E_t\)
 & \(\Prb(D>t\mid E_t)\ge\dfrac{c(1-t)+c^2/2}{t}\)
 & The cases \(T_1>t\) and \(T_1<t\) contribute
 \((1-t)c/t\) and \(c^2/(2t)\), respectively. For the latter,
 use \(T_b<T_1<c\) for a bad candidate \(b\) in the observed set.\\
\addlinespace[4pt]
\arrayrulecolor{black}\bottomrule[0.8pt]
\end{tabular}
\endgroup
\caption{Stopping-time bounds for the ordinary execution on
 \(I_0\), with \(c=\sqrt2-1\). Here \(E_t\) means that another
 bad candidate in \(I_0\) arrived before \(t\). Every case satisfies \(\Prb(D> t)\ge 1-t\).}
\label{tab:stopping-summary}
\end{table}

\subsection{Success probability without large values}
\label{sec:ordinary-reward}

Throughout this subsection, assume \(\OPT\le\hat v_1\).
A normal candidate~1 is optimal. When candidate~1 is low, a good
optimum is handled by candidate~2's value or its error signal;
a bad optimum activates recovery itself, so only the early exception
needs to be compared with the classical cutoff rule.

\begin{proof}[Proof of Lemma~\ref{lem:ordinary-reward}]
We compare the algorithm with the classical cutoff-\(c\) rule,
which rejects before \(c\) and then accepts the first record.
By Lemma~\ref{lem:classical-cutoff}, this rule selects the maximum
with probability at least \(c\log(1/c)\).

\paragraph{Candidate~1 is normal.}
Then \(i^\star=1\). Every history on which the classical rule
selects candidate~1 also succeeds under our algorithm. Before
candidate~1 arrives, no early acceptance is possible. Any earlier
acceptance at or after \(c\) would have to be a record, contradicting
classical success. Candidate~1 is then accepted either in
\textsc{Wait} or, since its arrival is at or after \(c\), in
\textsc{Recovery}. Thus the success probability is at least
\(c\log(1/c)>S^\star\). If all candidates are good, it is exactly one.

For the remaining cases, candidate~1 is low. It is bad, and every
acceptance occurs in \textsc{Recovery} and is a record.

\paragraph{A good optimum.}
Here \(\OPT\le\hat v_2\). If candidate~2 is bad, it must have
value below \(\hat v_2\); candidates~1 and~2 are two bad candidates
distinct from \(i^\star\). No early acceptance is possible.
Conditional on \(T_{i^\star}=t\ge c\), at least one of them has
arrived with probability \(1-(1-t)^2\). Condition further on the
set of earlier arrivals. Its maximum arrives before \(c\) with
probability \(c/t\), guaranteeing that there has been no acceptance:
all acceptances require records at or after \(c\). Recovery is
active, so the algorithm accepts \(i^\star\) at time \(t\).
Integrating these sufficient events gives
\[
 \Prb(X=i^\star)
 \ge\int_c^1[1-(1-t)^2]\frac ct\dd t
 =8\sqrt2-11>S^\star.
\]

If candidate~2 is good, then \(v_2=\hat v_2=\OPT\) and
\(i^\star=2\). Conditional on \(T_2=t<c\), the event \(T_1<t\)
is sufficient for success: recovery is active and no earlier
acceptance was possible. It has probability \(t\).
For \(t\ge c\), require \(T_1<t\) and the maximum of the earlier
arrivals to have arrived before \(c\). Conditional on \(T_1<t\)
and the earlier set, the latter event has probability \(c/t\).
Together these events have probability \(t(c/t)=c\) and guarantee
acceptance of candidate~2. Therefore
\[
 \Prb(X=i^\star)\ge\int_0^c t\dd t+\int_c^1 c\dd t
 =c-\frac{c^2}{2}=2\sqrt2-\frac52>S^\star.
\]

\paragraph{A bad optimum.}
First disable early acceptance of candidate~2. On a successful
classical history, this baseline cannot accept before \(c\), and
there is no record between \(c\) and \(T_{i^\star}\). It therefore
reaches \(i^\star\), whose arrival activates recovery if needed,
and accepts it. The baseline preserves every classical success.

Restoring the early exception can destroy such a success only by
accepting a good candidate~2 with
\(T_1<T_2<c\le T_{i^\star}\). A loss is possible only when these
are three distinct candidates: candidate~1 cannot be optimal because
candidate~2 is a later record, and selecting candidate~2 would
otherwise be a success. In that case, dropping the record condition
and using independence bounds the loss probability by
\[
 \Prb(T_1<T_2<c\le T_{i^\star})
 =\int_0^c s(1-c)\dd s=\frac{c^2(1-c)}2.
\]
Consequently, substituting \(c=\sqrt2-1\) gives
\[
 \Prb(X=i^\star)
 \ge c\log(1/c)-\frac{c^2(1-c)}2>S^\star.
\]

This proves the lemma.
\end{proof}

These bounds and the large-case guarantee are summarized in
Table~\ref{tab:proof-route}.

\begin{table}[H]
\centering
\begingroup
\fontsize{10.5}{14}\selectfont
\setlength{\tabcolsep}{7pt}
\setlength{\extrarowheight}{2pt}
\renewcommand{\arraystretch}{1.15}
\arrayrulecolor{gray!35}
\begin{tabular}{@{}>{\raggedright\arraybackslash}m{0.25\linewidth} >{\centering\arraybackslash}m{0.33\linewidth} >{\raggedright\arraybackslash}m{\dimexpr0.42\linewidth-4\tabcolsep\relax}@{}}
\arrayrulecolor{black}\toprule[0.8pt]
\textbf{Case} & \textbf{Success probability}\newline \textbf{lower bound} & \textbf{Main argument} \\
\arrayrulecolor{gray!35}\midrule
\rowcolor{gray!9}[0pt][0pt]
\multicolumn{3}{@{}l@{}}{\rule[-5pt]{0pt}{20pt}\hspace{8pt}\textbf{A large candidate exists}}\\
\addlinespace[6pt]
\(\OPT>\hat v_1\)
 & \(S^\star\)
 & Couple the stopping-time bound with the optimal sentinel policy.\\
\addlinespace[6pt]
\rowcolor{gray!9}[0pt][0pt]
\multicolumn{3}{@{}l@{}}{\rule[-5pt]{0pt}{20pt}\hspace{8pt}\textbf{No large candidate: candidate~1 is normal}}\\
\addlinespace[6pt]
All candidates are good
 & \(1\) (exact)
 & Wait for and select the optimal candidate~1.\\
\addlinespace[4pt]
\cmidrule(lr){1-3}
\addlinespace[2pt]
Some candidate is bad
 & \(c\log(1/c)\)
 & \(i^\star=1\); every successful history of the classical
 cutoff-\(c\) rule is preserved.\\
\addlinespace[6pt]
\rowcolor{gray!9}[0pt][0pt]
\multicolumn{3}{@{}l@{}}{\rule[-5pt]{0pt}{20pt}\hspace{8pt}\textbf{No large candidate: candidate~1 is low}}\\
\addlinespace[6pt]
\(i^\star\) is \textbf{good}\newline
Candidate~2 is bad
 & \(\displaystyle\int_c^1[1-(1-t)^2]\frac ct\dd t\)
 & Independent bad arrivals of 1 and 2, together with the
 prefix maximum arriving before \(c\).\\
\addlinespace[4pt]
\cmidrule(lr){1-3}
\addlinespace[2pt]
\(i^\star\) is \textbf{good}\newline
Candidate~2 is good
 & \(\displaystyle\int_0^c t\dd t+\int_c^1 c\dd t\)
 & \(i^\star=2\); the contributions before and after the cutoff
 sum to \(c^2/2+c(1-c)\).\\
\addlinespace[4pt]
\cmidrule(lr){1-3}
\addlinespace[2pt]
\(i^\star\) is \textbf{bad}
 & \(c\log(1/c)-\dfrac{c^2(1-c)}2\)
 & A lost classical success requires
 \(T_1<T_2<c\le T_{i^\star}\). Its probability is at most
 \(c^2(1-c)/2\).\\
\addlinespace[4pt]
\arrayrulecolor{black}\bottomrule[0.8pt]
\end{tabular}
\endgroup
\caption{Success-probability lower bounds for Algorithm~\ref{alg:unified},
 with \(c=\sqrt2-1\). Except for the first row, all bounds are
 strictly greater than \(S^\star\).}
\label{tab:proof-route}
\end{table}

\section{Algorithm with a single prediction}
\label{sec:one-prediction}

Suppose the only supplied prediction is \((1,\hat v_1)\). We first
give an algorithm attaining \(W^\star\) and prove its competitive
guarantee. We then show that no perfectly consistent algorithm can do
better: an error may remain undetectable until candidate~1 arrives,
forcing the algorithm to wait.

\begin{theorem}
\label{thm:one-prediction}
Algorithm~\ref{alg:one-prediction} is perfectly consistent and has
robustness \(W^\star=(1+e^{-2})/4\).
No perfectly consistent algorithm given a single prediction
can guarantee an expected reward ratio
\(\E[\mathrm{ALG}]/\OPT\ge r\) for any constant \(r>W^\star\),
uniformly over all input sizes.
\end{theorem}

\subsection{Algorithm}
\label{sec:one-prediction-algorithm}

Write \(M=\hat v_1\), and set
\[
 a=1/e,\qquad b=1/2,\qquad d=6/25.
\]
Here \(a\) comes from the forced-waiting problem, \(b\) protects
instances in which candidate~1 remains optimal despite its error,
and \(d\) makes the guarantee for large values strictly exceed
\(W^\star\).
The algorithm starts in \textsc{Wait}. An arrival of value greater
than \(M\) takes priority and switches permanently to \textsc{Large}.
Otherwise, it follows these rules.

\paragraph{\normalfont\scshape Wait.}
Reject every candidate other than candidate~1. If candidate~1 has
value \(M\), accept it. If its value is below \(M\), enter
\textsc{Recovery} and process it there.

\paragraph{\normalfont\scshape Recovery.}
Accept candidate~1 if it is a record arriving at or after \(b\).
After rejecting it, accept the first record arriving at or after \(a\).
Thus a later candidate must arrive after \(\max\{T_1,a\}\).

\paragraph{\normalfont\scshape Large.}
Accept the first record arriving at or after \(d\), including the
candidate that enters this state. All times and record comparisons
refer to the original arrival process. Once a value above \(M\)
has appeared, every subsequent record also exceeds \(M\).

The algorithm takes \(O(n)\) time and \(O(1)\) additional space.

\begin{algorithm}[t]
\caption{A perfectly consistent algorithm with a single prediction}
\label{alg:one-prediction}
\small
\begin{algorithmic}[1]
\Require \(n\) and the prediction \(M=\hat v_1\) for candidate~1.
\Ensure The selected candidate, or \(\perp\).
\If{\(n=1\)}
  \State Accept the unique arrival; \Return it.
\EndIf
\State \(a\gets1/e\), \(b\gets1/2\), \(d\gets6/25\), \(\mathrm{state}\gets\text{\textsc{Wait}}\).
\For{each arrival \((i,v_i,t)\)}
  \State \(\mathit{record}\gets\) whether \(i\) is larger than every previous arrival.
  \If{\(v_i>M\)}
    \State \(\mathrm{state}\gets\text{\textsc{Large}}\).
  \ElsIf{\(\mathrm{state}=\text{\textsc{Wait}}\), \(i=1\), and \(v_1<M\)}
    \State \(\mathrm{state}\gets\text{\textsc{Recovery}}\).
  \EndIf
  \If{\(\mathrm{state}=\text{\textsc{Wait}}\)}
    \If{\(i=1\)}
      \State Accept \(i\); \Return \(i\).
    \EndIf
  \ElsIf{\(\mathrm{state}=\text{\textsc{Recovery}}\)}
    \If{\(\mathit{record}\) and \(((i=1\text{ and }t\ge b)\text{ or }(i\ne1\text{ and }t\ge a))\)}
      \State Accept \(i\); \Return \(i\).
    \EndIf
  \ElsIf{\(\mathrm{state}=\text{\textsc{Large}}\)}
    \If{\(\mathit{record}\) and \(t\ge d\)}
      \State Accept \(i\); \Return \(i\).
    \EndIf
  \EndIf
  \State Reject \(i\).
\EndFor
\State \Return \(\perp\).
\end{algorithmic}
\end{algorithm}

\subsection{Competitive guarantee}

\begin{proof}[Achievability in Theorem~\ref{thm:one-prediction}]
The singleton case is immediate. Assume \(n\ge2\). When the
prediction is correct, candidate~1 has value \(M\) and every other
value is at most \(M\). The algorithm remains in \textsc{Wait}
and selects candidate~1, proving perfect consistency. We next bound
the success probability on an arbitrary input.

\paragraph{\(\OPT\le M\).}
If \(v_1=M\), the algorithm selects the maximum with probability one.
Otherwise \(v_1<M\), and the algorithm uses the two time cutoffs
\(a,b\) after candidate~1 arrives. If candidate~1 is the maximum,
it is selected with probability \(1-b=1/2>W^\star\).

Now suppose exactly \(m\ge1\) candidates exceed candidate~1.
Smaller candidates cannot be records after it arrives. Temporarily
forbid accepting candidate~1. Conditional on \(T_1=s\), the rule
on the \(m\) larger candidates is the cutoff-\(\max\{a,s\}\) rule.
Restoring acceptance of candidate~1 removes a successful outcome
exactly when \(s\ge b\), all \(m\) larger candidates arrive after
\(s\), and the first of them is the maximum. Hence
\begin{align}
 \Prb(X=i^\star)
 &=aQ_m(a)+\int_a^1Q_m(s)\dd s
             -\int_b^1\frac{(1-s)^m}{m}\dd s\notag\\
 &=W^\star+
       \frac12\int_a^1\left(t-\frac{a^2}{t}\right)(1-t)^{m-1}\dd t
       -\frac{(1-b)^{m+1}}{m(m+1)}
       \ge W^\star.
 \label{eq:one-low-success}
\end{align}
The second equality follows from \eqref{aux:cutoff-probability}
and \(a=1/e\). For the inequality, the integral term is at least
\[
 \frac{(1+a)(1-a)^{m+1}}{2m(m+1)}
 \ge\frac{(1-b)^{m+1}}{m(m+1)},
\]
using \(t-a^2/t\ge(1+a)(t-a)\), \(1-a>1-b\), and
\((1+a)(1-a)^2>2(1-b)^2\).

\paragraph{\(\OPT>M\).}
Let \(H=\{i:v_i>M\}\) and \(m=|H|\ge1\). After the first
member of \(H\) arrives, no candidate outside \(H\) can be a
record. If \(1\in H\), the algorithm accepts nothing before
this arrival and then follows the cutoff-\(d\) rule on \(H\).
Its success probability is at least \(d\log(1/d)>W^\star\).

Suppose \(1\notin H\), and condition on \(T_{i^\star}=t\ge d\).
If no other member of \(H\) arrives before \(t\), requiring
\(T_1>t\) guarantees that the algorithm reaches and accepts
\(i^\star\). These events contribute \((1-t)^m\) to the
conditional success probability.

Otherwise, condition further on the nonempty set of members of
\(H\) arriving before \(t\), and let \(Z\) be its maximum.
Its arrival time is uniform on \([0,t]\) and independent of
\(T_1\). On \(T_Z<d\) and \(T_1>T_Z\), a large candidate
arrives before candidate~1, so the algorithm reaches \textsc{Large}
without accepting. Moreover, the maximum preceding \(i^\star\)
arrived before \(d\), so there is no record in \([d,t)\).
The algorithm therefore accepts \(i^\star\). The conditional
probability of these sufficient events is
\[
 \int_0^d\frac{1-s}{t}\dd s=\frac{\alpha}{t},
 \qquad \alpha=d-\frac{d^2}{2}.
\]
Averaging over the earlier set and then over \(t\) gives
\begin{equation}
 \Prb(X=i^\star)\ge
 \int_d^1\left[(1-t)^m+
 \frac{\alpha}{t}\bigl(1-(1-t)^{m-1}\bigr)\right]\dd t.
 \label{eq:one-large-success}
\end{equation}
For \(m=1\), this is \((1-d)^2/2>W^\star\).
For every \(m\ge2\), put \(z=1-t\). The integrand equals
\[
 z^{m-2}(\alpha+z^2)+(1-z^{m-2})\frac{\alpha}{t}.
\]
Since \(4\alpha\le1\) and \(4t(1-t)\le1\), both functions in
this convex combination are at least
\(\alpha\bigl(1+4(1-t)^2\bigr)\). Consequently,
\begin{equation}
 \Prb(X=i^\star)\ge
 \alpha(1-d)\left(1+\frac43(1-d)^2\right)>W^\star.
 \label{eq:one-large-uniform}
\end{equation}
The strict inequalities follow by substituting \(d=6/25\).
Together with the case \(\OPT\le M\), this gives
\(\Prb(X=i^\star)\ge W^\star\) on every input, which proves
the competitive guarantee.
\end{proof}

\subsection{The robustness upper bound}
\label{upper:one-prediction}
\begin{problemstatement}{Secretary problem with forced waiting}
\noindent\textbf{Input.}
There are \(m\ge1\) ordinary candidates with distinct ranks and a
distinguished candidate~1, known to be smaller than all of them.
The algorithm knows \(m\).

\smallskip
\noindent\textbf{Arrivals and information.}
All candidates have independent uniform arrival times in \([0,1]\).
The algorithm recognizes candidate~1 and observes each arrival's
time and relative rank, including arrivals before candidate~1.
Ordinary ranks are assigned uniformly to the ordinary labels.

\smallskip
\noindent\textbf{Acceptance restriction.}
Reject candidate~1 and every candidate arriving before it.
Thereafter, accept at most one candidate, irrevocably and only
at its arrival.

\smallskip
\noindent\textbf{Objective.}
Maximize the probability of selecting the largest ordinary candidate.
\end{problemstatement}
\par\medskip

Fix \(\hat v_1>0\). Consider a labeled arrival prefix not containing
candidate~1, with all observed values below \(\hat v_1\). This prefix is
compatible with a zero-error instance: set \(v_1=\hat v_1\) and give
every other unobserved candidate a value below \(\hat v_1\). In this
instance, candidate~1 is uniquely optimal, so perfect consistency forces rejection
throughout the prefix. The specified labeled order has positive
probability, and its conditional arrival-time distribution is unchanged
by the completion. These rejections are therefore forced almost surely
over arrival times and internal randomness.

Consequently, on every instance with all values in \((0,\hat v_1)\),
the algorithm must wait for candidate~1. The hard instances make
candidate~1 the smallest candidate and separate all values sufficiently
that selecting anything but the maximum gives negligible reward.
In the resulting rank-selection problem, candidate~1 can be rejected
without reducing the probability of selecting the maximum.
Lemma~\ref{ord:waiting-reduction} formalizes the reduction to the
forced-waiting problem above, with an arbitrarily small additive error.

Let \(j\) be the number of ordinary candidates arriving before
candidate~1. Each \(j\in\{0,\ldots,m\}\) has probability \(1/(m+1)\).
Conditional on \(j\), at least \(j\) candidates must be rejected before
selection is allowed. The classical secretary recursion gives the
optimal success probability
\[
 V_{m,j}=\max_{j\le q\le m}p_m(q),\qquad
 p_m(0)=\frac1m,\qquad
 p_m(q)=\frac qm\sum_{\ell=q}^{m-1}\frac1\ell\quad(q\ge1);
\]
see~\cite{Gnedin2022}. Thus the robustness is at most the limit of
\(\overline V_m=(m+1)^{-1}\sum_{j=0}^mV_{m,j}\). The harmonic-sum
formula yields
\[
 V_{m,j}\longrightarrow
 \begin{cases}
 e^{-1},&x\le e^{-1},\\
 x\log(1/x),&x>e^{-1},
 \end{cases}
 \qquad\text{when }j/m\longrightarrow x.
\]
Taking the corresponding Riemann sum gives
\[
 \lim_{m\to\infty}\overline V_m
 =\int_0^{e^{-1}}e^{-1}\dd x
  +\int_{e^{-1}}^1x\log(1/x)\dd x
 =W^\star.
\]
This limit proves the upper bound in Theorem~\ref{thm:one-prediction}.
The matching forced-waiting rule accepts the first record after
\(\max\{T_1,1/e\}\). By~\eqref{aux:cutoff-probability}, its
success probability is at least \(W^\star\) for every \(m\).

Together with the two-prediction algorithm and the sentinel
upper bound, this completes the proof of Theorem~\ref{thm:main}.

\section{Optimal deterministic robustness}
\label{sec:deterministic}

We now work directly in the random-order model. The algorithm uses
only the identity of candidate~1 and its predicted value
\(M=\hat v_1\). Its decisions depend on the observed arrival
prefix and use no private randomness.

\subsection{Algorithm}
\label{sec:deterministic-algorithm}

Accept the unique arrival if \(n=1\). For \(n\ge2\), choose
\begin{equation}
 h=\left\lfloor\frac n2\right\rfloor,
 \qquad
 s=\max\left\{
 j\in\{0,\ldots,n-1\}:
 2(n-j)(n-j-1)\ge n(n-1)
 \right\}.
 \label{eq:deterministic-cutoffs}
\end{equation}
Call a value above \(M\) large. As in
Section~\ref{sec:one-prediction-algorithm}, the algorithm starts in
\textsc{Wait}, and the first large arrival switches it permanently
to \textsc{Large}. This switch takes priority over every other rule.

\paragraph{\normalfont\scshape Wait.}
Reject every candidate other than candidate~1. If candidate~1 has
value \(M\), accept it. If its value is below \(M\), enter
\textsc{Recovery} and process it there.

\paragraph{\normalfont\scshape Recovery.}
Accept the first record whose arrival position exceeds \(h\),
including candidate~1 if it satisfies this condition.

\paragraph{\normalfont\scshape Large.}
Accept the first record whose arrival position exceeds \(s\),
including the arrival that enters this state. Positions and record
comparisons refer to the full arrival sequence.

The cutoff \(h\) maximizes \(h(n-h)\), the quantity appearing
in the success bound for inputs without large values. To see the choice of \(s\), suppose that there
is exactly one large candidate and \(v_1=M\). Success requires
the large candidate to arrive after position \(s\) and before
candidate~1, an event of probability
\[
 \frac{(n-s)(n-s-1)}{2n(n-1)}.
\]
Thus \(s\) is the longest sampling prefix for which this probability
is at least \(1/4\). The analysis below shows that the same cutoff
works for every number of large candidates.

\begin{algorithm}[t]
\caption{An optimal deterministic algorithm with a single prediction}
\label{alg:deterministic}
\small
\begin{algorithmic}[1]
\Require \(n\) and the prediction \(M=\hat v_1\) for candidate~1.
\Ensure The selected candidate, or \(\perp\).
\If{\(n=1\)}
  \State Accept the unique arrival; \Return it.
\EndIf
\State Choose \(h,s\) as in \eqref{eq:deterministic-cutoffs}.
\State \(\mathrm{state}\gets\text{\textsc{Wait}}\).
\For{each arrival \((i,v_i)\) at position \(j\)}
  \State \(\mathit{record}\gets\) whether \(i\) is larger than every previous arrival.
  \If{\(v_i>M\)}
    \State \(\mathrm{state}\gets\text{\textsc{Large}}\).
  \ElsIf{\(\mathrm{state}=\text{\textsc{Wait}}\), \(i=1\), and \(v_1<M\)}
    \State \(\mathrm{state}\gets\text{\textsc{Recovery}}\).
  \EndIf
  \If{\(\mathrm{state}=\text{\textsc{Wait}}\)}
    \If{\(i=1\)}
      \State Accept \(i\); \Return \(i\).
    \EndIf
  \ElsIf{\(\mathrm{state}=\text{\textsc{Recovery}}\)}
    \If{\(\mathit{record}\) and \(j>h\)}
      \State Accept \(i\); \Return \(i\).
    \EndIf
  \ElsIf{\(\mathrm{state}=\text{\textsc{Large}}\)}
    \If{\(\mathit{record}\) and \(j>s\)}
      \State Accept \(i\); \Return \(i\).
    \EndIf
  \EndIf
  \State Reject \(i\).
\EndFor
\State \Return \(\perp\).
\end{algorithmic}
\end{algorithm}

\subsection{Competitive guarantee}
\label{sec:deterministic-guarantee}

We prove Theorem~\ref{thm:deterministic}. The case \(n=1\) is
immediate, so assume \(n\ge2\). Every decision is determined by
the observed prefix. When the prediction is correct, \(v_1=M\)
and every other value is at most \(M\). The algorithm remains in
\textsc{Wait} and selects candidate~1 on every permutation, proving
perfect consistency. We next bound the success probability on
arbitrary inputs.

\paragraph{\(\OPT\le M\).}
If \(v_1=M\), candidate~1 is optimal under the fixed tie-breaking
rule and is selected with probability one. Otherwise \(v_1<M\).
If \(i^\star=1\), the algorithm selects it whenever its position
exceeds \(h\), with probability \((n-h)/n\ge1/2\).

Suppose \(i^\star\ne1\). Fix a position \(j>h\) for the optimum.
Candidate~1 precedes it with probability \((j-1)/(n-1)\).
Condition on this event and on the set of candidates preceding
the optimum, and let \(Z\) be the largest of these candidates.
Their relative order is uniform.
If \(Z=1\), the algorithm succeeds exactly when candidate~1
appears in the first \(h\) positions, with conditional probability
\(h/(j-1)\).

If \(Z\ne1\), write \(r\) and \(\ell\) for the positions of
candidate~1 and \(Z\), respectively. The algorithm succeeds
exactly when \(\ell\le h\) or \(\ell<r\).
If \(\ell\le h\), the cutoff has not been passed when \(Z\)
arrives. If \(\ell<r\), candidate~1 has not yet arrived, so the
algorithm is still in \textsc{Wait}. In either case, no candidate
has been accepted up to and including the arrival of \(Z\).
Since \(Z\) is the largest predecessor of the optimum, no candidate
between \(Z\) and the optimum can be a record. Candidate~1
precedes the optimum and \(j>h\), so the optimum is accepted.
Conversely, if \(\ell>h\) and \(\ell>r\), the algorithm accepts
\(Z\) in \textsc{Recovery} unless it has already stopped, and
therefore misses the optimum.
The pair \((r,\ell)\) is uniform over distinct positions
in \(\{1,\ldots,j-1\}\). Here \(j\ge3\), and the conditional
success probability is
\begin{align*}
 \frac12+\frac{h(h-1)}{2(j-1)(j-2)}
 &=\frac{h}{j-1}
   +\frac{(j-h-1)(j-h-2)}{2(j-1)(j-2)}\\
 &\ge\frac{h}{j-1}.
\end{align*}
The first term counts \(\ell<r\); the additional term counts
\(r<\ell\le h\). The final inequality follows because
\(j-h-1\) is a nonnegative integer.
Both cases therefore give the same lower bound. Averaging over
the position of the optimum yields
\begin{equation}
 \Prb(X=i^\star)
 \ge\frac1n\sum_{j=h+1}^n
       \frac{j-1}{n-1}\frac{h}{j-1}
 =\frac{h(n-h)}{n(n-1)}
 \ge\frac14,
 \label{eq:deterministic-ordinary}
\end{equation}
where the last inequality uses \(h=\lfloor n/2\rfloor\).

\paragraph{\(\OPT>M\).}
For \(n=2,3\), the cutoff is \(s=0\). The algorithm accepts
the optimum whenever it arrives first, giving probability
\(1/n\ge1/3\). Assume henceforth that \(n\ge4\), so \(s\ge1\).

If \(v_1\le M\), let \(g=1\). If \(v_1>M\), let \(g\)
be the smallest candidate under the fixed comparison order.
In both cases \(g\ne i^\star\). Whenever a large candidate
arrives before \(g\), the algorithm reaches \textsc{Large}
without an earlier acceptance. Indeed, if \(v_1\le M\), every
earlier acceptance requires candidate~1 to have arrived. If
\(v_1>M\), candidate~1 itself is large, so no acceptance can
precede the first large arrival. Moreover, after a large candidate
has arrived, \(g\) can never be a record: either \(v_g\le M\)
or \(g\) is the smallest candidate.

Delete \(g\) from the permutation. The remaining order is uniform,
and \(g\) is independently inserted into one of its \(n\) gaps
with equal probability. The position \(j\) of the optimum in
the reduced permutation is uniform on \(\{1,\ldots,n-1\}\).
Fix \(j>s\) and the set of candidates preceding the optimum
in this reduced permutation.

If this set contains no large candidate, inserting \(g\) after
the optimum guarantees success. The optimum is then the first
large arrival and retains position \(j>s\) in the original
permutation. This event has probability \(1-j/n\).

Otherwise, let \(Z\) be the largest preceding candidate. It is
large, and its position \(\ell\) in the reduced permutation is
uniform on \(\{1,\ldots,j-1\}\).
If \(\ell\le s\) and \(g\) is inserted after \(Z\), the position
of \(Z\) in the original permutation remains \(\ell\le s\).
The algorithm therefore enters \textsc{Large} by position \(s\)
of the original permutation. The optimum's position in that
permutation is either \(j\) or \(j+1\), both greater than \(s\).
No candidate between \(Z\) and the optimum can be a record,
including \(g\) if it is inserted there, so the algorithm selects
the optimum. For each fixed \(\ell\), exactly \(n-\ell\) of the
\(n\) insertion gaps lie after \(Z\), giving probability
\(1-\ell/n\). These sufficient events therefore have conditional
probability
\[
 \frac1{j-1}\sum_{\ell=1}^s\left(1-\frac\ell n\right)
 =\frac{A}{j-1},
 \qquad A=s-\frac{s(s+1)}{2n}.
\]
Taking the smaller bound for the two possible predecessor sets
and averaging over \(j\) gives
\begin{equation}
 \Prb(X=i^\star)\ge B_n(s)
 :=\frac1{n-1}\sum_{j=s+1}^{n-1}
 \min\left\{1-\frac jn,\frac{A}{j-1}\right\}.
 \label{eq:deterministic-large}
\end{equation}
The following estimate completes the proof of
Theorem~\ref{thm:deterministic}.

\begin{lemma}
\label{lem:deterministic-cutoff}
For every \(n\ge4\), the cutoff in
\eqref{eq:deterministic-cutoffs} satisfies \(B_n(s)\ge1/4\).
\end{lemma}
\begin{proof}
Write \(q=(n-s)(n-s-1)\). Then
\(2nA=n(n-1)-q\). For each index in
\eqref{eq:deterministic-large}, the inequality
\((j-1)(n-j)\le(n-1)^2/4\) gives
\[
 \min\left\{1-\frac jn,\frac A{j-1}\right\}
 \ge\left(1-\frac jn\right)
      \min\left\{1,\frac{4nA}{(n-1)^2}\right\}.
\]
Using \(\sum_{j=s+1}^{n-1}(1-j/n)=q/(2n)\), we obtain
\begin{equation}
 B_n(s)\ge
 \min\left\{
 \frac{q}{2n(n-1)},
 \frac{q\bigl(n(n-1)-q\bigr)}{n(n-1)^3}
 \right\}.
 \label{eq:deterministic-cutoff-bound}
\end{equation}
The first term is at least \(1/4\) by the definition of \(s\).
The second term is at least \(1/4\) if and only if
\[
 \left(q-\frac{n(n-1)}2\right)^2
 \le\frac{n(n-1)^2}{4}.
\]
By maximality of \(s\) and integrality of \(n(n-1)/2\),
\[
 (n-s-1)(n-s-2)\le\frac{n(n-1)}2-1.
\]
Consequently,
\begin{align*}
 0&\le q-\frac{n(n-1)}2\le2(n-s)-3,\\
 \left(q-\frac{n(n-1)}2\right)^2
 &\le\bigl(2(n-s)-3\bigr)^2\\
 &=4(n-s-1)(n-s-2)+1\\
 &\le2n(n-1)-3.
\end{align*}
For \(n\ge9\), this is at most \(n(n-1)^2/4\), proving
the desired bound. For the remaining sizes, direct substitution
into \eqref{eq:deterministic-large} gives
\[
\begin{array}{c|ccccc}
 n&4&5&6&7&8\\ \hline
 s&1&1&1&1&2\\
 B_n(s)&\frac14&\frac3{10}&\frac{11}{36}&\frac{25}{84}&\frac{15}{56}
\end{array}
\]
and each value is at least \(1/4\).
\end{proof}

\subsection{A smooth competitive guarantee}
\label{sec:deterministic-smooth}

The interval construction from Appendix~\ref{app:smooth-single}
also applies to the deterministic algorithm. Set
\begin{equation}
 \theta=\frac35,
 \qquad L_1=\frac{M}{1+\theta}=\frac{5M}{8},
 \qquad U_1=\frac{M}{1-\theta}=\frac{5M}{2},
 \qquad L_1=\frac{U_1}{4}.
 \label{eq:deterministic-interval}
\end{equation}
Keep the cutoffs \(h,s\) from \eqref{eq:deterministic-cutoffs}.
A value above \(U_1\) now activates \textsc{Large}, with the
same priority as before. In \textsc{Wait}, accept candidate~1
if \(v_1\in[L_1,U_1]\); if \(v_1<L_1\), enter
\textsc{Recovery} and process it there. The record rules in
\textsc{Recovery} and \textsc{Large} are unchanged.

\begin{proof}[Proof of Theorem~\ref{thm:deterministic-smooth}]
The case \(n=1\) is immediate. For \(n\ge2\), consider running
Algorithm~\ref{alg:deterministic} with prediction \(U_1\) on
the modified values
\[
 \widetilde v_1=
 \begin{cases}
 U_1,&v_1\in[L_1,U_1],\\
 v_1,&v_1\notin[L_1,U_1],
 \end{cases}
 \qquad \widetilde v_i=v_i\quad(i\ne1).
\]
On each permutation, this execution selects the same candidate as
the smooth variant. Before the first large arrival, a candidate~1
inside the interval is accepted immediately in both executions.
After a large arrival, neither its true value nor its modified
value can be a record. Outside the interval, all values are
unchanged. Rewards are always evaluated using the true values.

\paragraph{The constant guarantee.}
If \(\OPT>U_1\), modifying \(v_1\) in this way leaves the true
maximum unchanged. Theorem~\ref{thm:deterministic} therefore gives
probability at least \(1/4\) of selecting it, and hence expected
reward at least \(\OPT/4\).
If \(\OPT\le U_1\) and \(v_1<L_1\), every value is unchanged,
so the same theorem applies directly.
In the remaining case, \(\OPT\le U_1\) and
\(v_1\in[L_1,U_1]\). No large value appears, and the algorithm
selects candidate~1 on every permutation. Its reward satisfies
\(v_1\ge L_1=U_1/4\ge\OPT/4\).

\paragraph{The error-dependent term.}
If \(\eps_1\le\theta\), the definition in
\eqref{eq:one-error} implies
\[
 L_1\le\frac{M}{1+\eps_1}
 \le v_1\le\OPT
 \le\frac{M}{1-\eps_1}\le U_1.
\]
The algorithm therefore selects candidate~1 on every permutation,
with reward ratio at least \((1-\eps_1)/(1+\eps_1)\).
If \(\eps_1>\theta\), this ratio is less than
\((1-\theta)/(1+\theta)=1/4\), so the constant guarantee suffices.
When \(\eps_1=0\), the algorithm selects candidate~1 with
probability one, which also proves perfect consistency.
\end{proof}

If predictions for \(k\) candidates are supplied,
Proposition~\ref{prop:prediction-truncation} gives \(\eps_1\le\eps_k\).
Thus the same algorithm also guarantees
\(\max\{\frac14,\frac{1-\eps_k}{1+\eps_k}\}\) while using only
the first prediction.

\section{Concluding Remarks}

Two predictions suffice to attain the optimal robustness under
perfect consistency. The second candidate supplies information that
can be checked before the predicted-best candidate arrives: when
the optimum respects the second upper bound, candidate~2 either
has optimal value or reveals another error. This supports a
recovery rule with one early exception and improves on the
single-prediction bound. The sentinel obstruction explains why
additional predictions cannot improve robustness further.

The smooth algorithms retain the same constants in their
error-dependent competitive ratios. Interval checks replace exact
tests, and the second prediction provides a value threshold for
early selection. Thus two predictions also suffice for the smooth
guarantee.

For deterministic algorithms, we attain robustness \(0.25\) under
perfect consistency using only the identity and predicted value of
the predicted-best candidate. This guarantee is optimal uniformly
over all input sizes, even when all predictions are supplied.
A deterministic variant using the same information achieves expected
competitive ratio
\(\max\{0.25,\frac{1-\eps_1}{1+\eps_1}\}\)
without knowing \(\eps_1\).

Our characterization concerns perfect consistency. More generally, let \(R(C)\) denote the optimal robustness
achievable with predictions for all \(n\) candidates,
subject to selecting the best candidate with probability
at least \(C\) when the predictions are correct.  We determine \(R(1)\) and show that
two predictions attain it. Whether a number of predictions bounded
independently of \(n\) suffices for the general tradeoff \(R(C)\)
remains open.
\section*{AI Disclosure}

ChatGPT 6 Astra assisted with the development and exposition of many of the
mathematical arguments in this work. In particular, it provided the algorithm and analysis
in Appendices~\ref{app:smooth-multiple} and~\ref{app:smooth-single}. The authors carefully verified the
proofs and revised the manuscript's organization and presentation for
clarity. The authors take full responsibility for the final text and results.

\begingroup
\raggedright
\providecommand{\showeprint}[2][]{\href{https://arxiv.org/abs/#2}{arXiv:#2}}
\bibliographystyle{ACM-Reference-Format}
\bibliography{optimal_robustness_secretary}


\begin{thebibliography}{76}


\ifx \showCODEN    \undefined \def \showCODEN     #1{\unskip}     \fi
\ifx \showISBNx    \undefined \def \showISBNx     #1{\unskip}     \fi
\ifx \showISBNxiii \undefined \def \showISBNxiii  #1{\unskip}     \fi
\ifx \showISSN     \undefined \def \showISSN      #1{\unskip}     \fi
\ifx \showLCCN     \undefined \def \showLCCN      #1{\unskip}     \fi
\ifx \shownote     \undefined \def \shownote      #1{#1}          \fi
\ifx \showarticletitle \undefined \def \showarticletitle #1{#1}   \fi
\ifx \showURL      \undefined \def \showURL       {\relax}        \fi
\providecommand\bibfield[2]{#2}
\providecommand\bibinfo[2]{#2}
\providecommand\natexlab[1]{#1}
\providecommand\showeprint[2][]{arXiv:#2}
\makeatletter
\@ifundefined{NAT@parse@date}{}{\let\NAT@parse@date@orig\NAT@parse@date}
\@ifundefined{NAT@parse@date}{}{\def\NAT@parse@date#1#2#3#4#5#6@@{\NAT@parse@date@orig#1#2#3#4#5#6@@\def\NAT@tempyear{0000}\def\NAT@tempexlab{{?}}\ifx\NAT@year\NAT@tempyear\ifx\NAT@exlab\NAT@tempexlab\def\NAT@date{[n.\,d.]}\else\edef\NAT@date{[n.\,d.]\NAT@exlab}\fi\fi}}
\makeatother

\bibitem[Abdel-Hamid et~al\mbox{.}(1982)]%
        {AbdelHamidEtAl1982}
\bibfield{author}{\bibinfo{person}{A.~R. Abdel-Hamid}, \bibinfo{person}{J.~A. Bather}, {and} \bibinfo{person}{G.~B. Trustrum}.} \bibinfo{year}{1982}\natexlab{}.
\newblock \showarticletitle{The secretary problem with an unknown number of candidates}.
\newblock \bibinfo{journal}{\emph{Journal of Applied Probability}} \bibinfo{volume}{19}, \bibinfo{number}{3} (\bibinfo{year}{1982}), \bibinfo{pages}{619--630}.
\newblock
\href{https://doi.org/10.2307/3213519}{doi:\nolinkurl{10.2307/3213519}}


\bibitem[Abdi et~al\mbox{.}(2026b)]%
        {AbdiEtAl2026RankOne}
\bibfield{author}{\bibinfo{person}{Hamed Abdi}, \bibinfo{person}{Kiarash Banihashem}, \bibinfo{person}{MohammadTaghi Hajiaghayi}, \bibinfo{person}{Zhiyi Huang}, \bibinfo{person}{Danny Mittal}, {and} \bibinfo{person}{Sahil Singla}.} \bibinfo{year}{2026}\natexlab{b}.
\newblock \bibinfo{title}{As Easy as Rank One: Optimal Algorithms for Matroid Secretary and Single-Sample Matroid Prophet}.
\newblock
\showeprint[arxiv]{2611.08869}~[cs.DS]


\bibitem[Abdi et~al\mbox{.}(2026a)]%
        {AbdiEtAl2026Strong}
\bibfield{author}{\bibinfo{person}{Hamed Abdi}, \bibinfo{person}{Kiarash Banihashem}, \bibinfo{person}{MohammadTaghi Hajiaghayi}, {and} \bibinfo{person}{Danny Mittal}.} \bibinfo{year}{2026}\natexlab{a}.
\newblock \bibinfo{title}{On the Strong Matroid Secretary Conjecture and Beyond}.
\newblock
\showeprint[arxiv]{2609.19118}~[cs.DS]


\bibitem[Albers and Ladewig(2021)]%
        {AlbersLadewig2021}
\bibfield{author}{\bibinfo{person}{Susanne Albers} {and} \bibinfo{person}{Leon Ladewig}.} \bibinfo{year}{2021}\natexlab{}.
\newblock \showarticletitle{New results for the {$k$}-secretary problem}.
\newblock \bibinfo{journal}{\emph{Theoretical Computer Science}}  \bibinfo{volume}{863} (\bibinfo{year}{2021}), \bibinfo{pages}{102--119}.
\newblock
\href{https://doi.org/10.1016/j.tcs.2021.02.022}{doi:\nolinkurl{10.1016/j.tcs.2021.02.022}}


\bibitem[Amanatidis et~al\mbox{.}(2026)]%
        {AmanatidisEtAl2026}
\bibfield{author}{\bibinfo{person}{Georgios Amanatidis}, \bibinfo{person}{Evangelos Markakis}, \bibinfo{person}{Christodoulos Santorinaios}, \bibinfo{person}{Guido Sch{\"{a}}fer}, \bibinfo{person}{Panagiotis Tsamopoulos}, {and} \bibinfo{person}{Artem Tsikiridis}.} \bibinfo{year}{2026}\natexlab{}.
\newblock \showarticletitle{Online budget-feasible mechanism design with predictions}.
\newblock \bibinfo{journal}{\emph{Theoretical Computer Science}}  \bibinfo{volume}{1087} (\bibinfo{year}{2026}), \bibinfo{pages}{116260}.
\newblock
\href{https://doi.org/10.1016/j.tcs.2026.116260}{doi:\nolinkurl{10.1016/j.tcs.2026.116260}}


\bibitem[Anand et~al\mbox{.}(2022)]%
        {AnandEtAl2022}
\bibfield{author}{\bibinfo{person}{Keerti Anand}, \bibinfo{person}{Rong Ge}, \bibinfo{person}{Amit Kumar}, {and} \bibinfo{person}{Debmalya Panigrahi}.} \bibinfo{year}{2022}\natexlab{}.
\newblock \showarticletitle{Online Algorithms with Multiple Predictions}. In \bibinfo{booktitle}{\emph{Proceedings of the 39th International Conference on Machine Learning}} \emph{(\bibinfo{series}{Proceedings of Machine Learning Research}, Vol.~\bibinfo{volume}{162})}, \bibfield{editor}{\bibinfo{person}{Kamalika Chaudhuri}, \bibinfo{person}{Stefanie Jegelka}, \bibinfo{person}{Le~Song}, \bibinfo{person}{Csaba Szepesvari}, \bibinfo{person}{Gang Niu}, {and} \bibinfo{person}{Sivan Sabato}} (Eds.). \bibinfo{publisher}{PMLR}, \bibinfo{pages}{582--598}.
\newblock
\urldef\tempurl%
\url{https://proceedings.mlr.press/v162/anand22a.html}
\showURL{%
\tempurl}


\bibitem[Antoniadis et~al\mbox{.}(2020a)]%
        {AntoniadisEtAl2023Metric}
\bibfield{author}{\bibinfo{person}{Antonios Antoniadis}, \bibinfo{person}{Christian Coester}, \bibinfo{person}{Marek Eli{\'{a}}{\v{s}}}, \bibinfo{person}{Adam Polak}, {and} \bibinfo{person}{Bertrand Simon}.} \bibinfo{year}{2020}\natexlab{a}.
\newblock \showarticletitle{Online metric algorithms with untrusted predictions}. In \bibinfo{booktitle}{\emph{Proceedings of the 37th International Conference on Machine Learning}} \emph{(\bibinfo{series}{Proceedings of Machine Learning Research}, Vol.~\bibinfo{volume}{119})}, \bibfield{editor}{\bibinfo{person}{Hal Daum{\'e}, III} {and} \bibinfo{person}{Aarti Singh}} (Eds.). \bibinfo{publisher}{PMLR}, \bibinfo{pages}{345--355}.
\newblock
\urldef\tempurl%
\url{https://proceedings.mlr.press/v119/antoniadis20a.html}
\showURL{%
\tempurl}


\bibitem[Antoniadis et~al\mbox{.}(2020b)]%
        {AntoniadisEtAl2020}
\bibfield{author}{\bibinfo{person}{Antonios Antoniadis}, \bibinfo{person}{Themis Gouleakis}, \bibinfo{person}{Pieter Kleer}, {and} \bibinfo{person}{Pavel Kolev}.} \bibinfo{year}{2020}\natexlab{b}.
\newblock \showarticletitle{Secretary and Online Matching Problems with Machine Learned Advice}. In \bibinfo{booktitle}{\emph{Advances in Neural Information Processing Systems}}, \bibfield{editor}{\bibinfo{person}{H.~Larochelle}, \bibinfo{person}{M.~Ranzato}, \bibinfo{person}{R.~Hadsell}, \bibinfo{person}{M.F. Balcan}, {and} \bibinfo{person}{H.~Lin}} (Eds.), Vol.~\bibinfo{volume}{33}. \bibinfo{publisher}{Curran Associates, Inc.}, \bibinfo{pages}{7933--7944}.
\newblock
\urldef\tempurl%
\url{https://proceedings.neurips.cc/paper_files/paper/2020/file/5a378f8490c8d6af8647a753812f6e31-Paper.pdf}
\showURL{%
\tempurl}


\bibitem[Argue et~al\mbox{.}(2022)]%
        {ArgueEtAl2022}
\bibfield{author}{\bibinfo{person}{C.~J. Argue}, \bibinfo{person}{Anupam Gupta}, \bibinfo{person}{Marco Molinaro}, {and} \bibinfo{person}{Sahil Singla}.} \bibinfo{year}{2022}\natexlab{}.
\newblock \showarticletitle{Robust Secretary and Prophet Algorithms for Packing Integer Programs}. In \bibinfo{booktitle}{\emph{Proceedings of the 2022 Annual ACM-SIAM Symposium on Discrete Algorithms (SODA)}}. \bibinfo{publisher}{Society for Industrial and Applied Mathematics}, \bibinfo{pages}{1273--1297}.
\newblock
\href{https://doi.org/10.1137/1.9781611977073.53}{doi:\nolinkurl{10.1137/1.9781611977073.53}}


\bibitem[Azar et~al\mbox{.}(2018)]%
        {AzarEtAl2018}
\bibfield{author}{\bibinfo{person}{Yossi Azar}, \bibinfo{person}{Ashish Chiplunkar}, {and} \bibinfo{person}{Haim Kaplan}.} \bibinfo{year}{2018}\natexlab{}.
\newblock \showarticletitle{Prophet Secretary: Surpassing the {$1-1/e$} Barrier}. In \bibinfo{booktitle}{\emph{Proceedings of the 2018 ACM Conference on Economics and Computation}} \emph{(\bibinfo{series}{EC '18})}. \bibinfo{publisher}{ACM}, \bibinfo{pages}{303--318}.
\newblock
\href{https://doi.org/10.1145/3219166.3219182}{doi:\nolinkurl{10.1145/3219166.3219182}}


\bibitem[Babaioff et~al\mbox{.}(2007b)]%
        {BabaioffEtAl2007Knapsack}
\bibfield{author}{\bibinfo{person}{Moshe Babaioff}, \bibinfo{person}{Nicole Immorlica}, \bibinfo{person}{David Kempe}, {and} \bibinfo{person}{Robert Kleinberg}.} \bibinfo{year}{2007}\natexlab{b}.
\newblock \showarticletitle{A Knapsack Secretary Problem with Applications}. In \bibinfo{booktitle}{\emph{Approximation, Randomization, and Combinatorial Optimization. Algorithms and Techniques}}, \bibfield{editor}{\bibinfo{person}{Moses Charikar}, \bibinfo{person}{Klaus Jansen}, \bibinfo{person}{Omer Reingold}, {and} \bibinfo{person}{Jos{\'e} D.~P. Rolim}} (Eds.). \bibinfo{publisher}{Springer Berlin Heidelberg}, \bibinfo{address}{Berlin, Heidelberg}, \bibinfo{pages}{16--28}.
\newblock
\href{https://doi.org/10.1007/978-3-540-74208-1_2}{doi:\nolinkurl{10.1007/978-3-540-74208-1_2}}


\bibitem[Babaioff et~al\mbox{.}(2018)]%
        {BabaioffEtAl2018}
\bibfield{author}{\bibinfo{person}{Moshe Babaioff}, \bibinfo{person}{Nicole Immorlica}, \bibinfo{person}{David Kempe}, {and} \bibinfo{person}{Robert Kleinberg}.} \bibinfo{year}{2018}\natexlab{}.
\newblock \showarticletitle{Matroid Secretary Problems}.
\newblock \bibinfo{journal}{\emph{J. ACM}} \bibinfo{volume}{65}, \bibinfo{number}{6}, Article \bibinfo{articleno}{35} (\bibinfo{year}{2018}), \bibinfo{numpages}{26}~pages.
\newblock
\href{https://doi.org/10.1145/3212512}{doi:\nolinkurl{10.1145/3212512}}


\bibitem[Babaioff et~al\mbox{.}(2007a)]%
        {BabaioffEtAl2007}
\bibfield{author}{\bibinfo{person}{Moshe Babaioff}, \bibinfo{person}{Nicole Immorlica}, {and} \bibinfo{person}{Robert Kleinberg}.} \bibinfo{year}{2007}\natexlab{a}.
\newblock \showarticletitle{Matroids, secretary problems, and online mechanisms}. In \bibinfo{booktitle}{\emph{Proceedings of the Eighteenth Annual ACM-SIAM Symposium on Discrete Algorithms}}. \bibinfo{publisher}{Society for Industrial and Applied Mathematics}, \bibinfo{pages}{434--443}.
\newblock
\urldef\tempurl%
\url{https://www.microsoft.com/en-us/research/publication/matroids-secretary-problems-and-online-mechanisms/}
\showURL{%
\tempurl}


\bibitem[Balkanski et~al\mbox{.}(2024)]%
        {BalkanskiEtAl2024}
\bibfield{author}{\bibinfo{person}{Eric Balkanski}, \bibinfo{person}{Will Ma}, {and} \bibinfo{person}{Andreas Maggiori}.} \bibinfo{year}{2024}\natexlab{}.
\newblock \showarticletitle{Fair Secretaries with Unfair Predictions}. In \bibinfo{booktitle}{\emph{Advances in Neural Information Processing Systems}}, \bibfield{editor}{\bibinfo{person}{A.~Globerson}, \bibinfo{person}{L.~Mackey}, \bibinfo{person}{D.~Belgrave}, \bibinfo{person}{A.~Fan}, \bibinfo{person}{U.~Paquet}, \bibinfo{person}{J.~Tomczak}, {and} \bibinfo{person}{C.~Zhang}} (Eds.), Vol.~\bibinfo{volume}{37}. \bibinfo{publisher}{Curran Associates, Inc.}, \bibinfo{pages}{3682--3716}.
\newblock
\href{https://doi.org/10.52202/079017-0122}{doi:\nolinkurl{10.52202/079017-0122}}


\bibitem[Bamas et~al\mbox{.}(2020b)]%
        {BamasEtAl2020SpeedScaling}
\bibfield{author}{\bibinfo{person}{Etienne Bamas}, \bibinfo{person}{Andreas Maggiori}, \bibinfo{person}{Lars Rohwedder}, {and} \bibinfo{person}{Ola Svensson}.} \bibinfo{year}{2020}\natexlab{b}.
\newblock \showarticletitle{Learning Augmented Energy Minimization via Speed Scaling}. In \bibinfo{booktitle}{\emph{Advances in Neural Information Processing Systems}}, \bibfield{editor}{\bibinfo{person}{H.~Larochelle}, \bibinfo{person}{M.~Ranzato}, \bibinfo{person}{R.~Hadsell}, \bibinfo{person}{M.F. Balcan}, {and} \bibinfo{person}{H.~Lin}} (Eds.), Vol.~\bibinfo{volume}{33}. \bibinfo{publisher}{Curran Associates, Inc.}, \bibinfo{pages}{15350--15359}.
\newblock
\urldef\tempurl%
\url{https://proceedings.neurips.cc/paper_files/paper/2020/file/af94ed0d6f5acc95f97170e3685f16c0-Paper.pdf}
\showURL{%
\tempurl}


\bibitem[Bamas et~al\mbox{.}(2020a)]%
        {BamasEtAl2020}
\bibfield{author}{\bibinfo{person}{{\'E}tienne Bamas}, \bibinfo{person}{Andreas Maggiori}, {and} \bibinfo{person}{Ola Svensson}.} \bibinfo{year}{2020}\natexlab{a}.
\newblock \showarticletitle{The Primal-Dual method for Learning Augmented Algorithms}. In \bibinfo{booktitle}{\emph{Advances in Neural Information Processing Systems}}, \bibfield{editor}{\bibinfo{person}{H.~Larochelle}, \bibinfo{person}{M.~Ranzato}, \bibinfo{person}{R.~Hadsell}, \bibinfo{person}{M.F. Balcan}, {and} \bibinfo{person}{H.~Lin}} (Eds.), Vol.~\bibinfo{volume}{33}. \bibinfo{publisher}{Curran Associates, Inc.}, \bibinfo{pages}{20083--20094}.
\newblock
\urldef\tempurl%
\url{https://proceedings.neurips.cc/paper_files/paper/2020/file/e834cb114d33f729dbc9c7fb0c6bb607-Paper.pdf}
\showURL{%
\tempurl}


\bibitem[Benomar and Perchet(2023)]%
        {BenomarPerchet2023}
\bibfield{author}{\bibinfo{person}{Ziyad Benomar} {and} \bibinfo{person}{Vianney Perchet}.} \bibinfo{year}{2023}\natexlab{}.
\newblock \showarticletitle{Advice Querying under Budget Constraint for Online Algorithms}. In \bibinfo{booktitle}{\emph{Advances in Neural Information Processing Systems}}, \bibfield{editor}{\bibinfo{person}{A.~Oh}, \bibinfo{person}{T.~Naumann}, \bibinfo{person}{A.~Globerson}, \bibinfo{person}{K.~Saenko}, \bibinfo{person}{M.~Hardt}, {and} \bibinfo{person}{S.~Levine}} (Eds.), Vol.~\bibinfo{volume}{36}. \bibinfo{publisher}{Curran Associates, Inc.}, \bibinfo{pages}{75026--75047}.
\newblock
\href{https://doi.org/10.52202/075280-3280}{doi:\nolinkurl{10.52202/075280-3280}}


\bibitem[B{\'e}rczi et~al\mbox{.}(2026)]%
        {BercziEtAl2026}
\bibfield{author}{\bibinfo{person}{Krist{\'o}f B{\'e}rczi}, \bibinfo{person}{Shaddin Dughmi}, \bibinfo{person}{Vasilis Livanos}, \bibinfo{person}{Jos{\'e}~A. Soto}, {and} \bibinfo{person}{Victor Verdugo}.} \bibinfo{year}{2026}\natexlab{}.
\newblock \bibinfo{title}{The Strong Secretary Conjecture is True for Linear Matroids}.
\newblock
\showeprint[arxiv]{2609.20797}~[cs.DS]


\bibitem[Boyar et~al\mbox{.}(2024)]%
        {BoyarEtAl2024}
\bibfield{author}{\bibinfo{person}{Joan Boyar}, \bibinfo{person}{Lene~M. Favrholdt}, {and} \bibinfo{person}{Kim~S. Larsen}.} \bibinfo{year}{2024}\natexlab{}.
\newblock \showarticletitle{Online Unit Profit Knapsack with Predictions}.
\newblock \bibinfo{journal}{\emph{Algorithmica}} \bibinfo{volume}{86}, \bibinfo{number}{9} (\bibinfo{year}{2024}), \bibinfo{pages}{2786--2821}.
\newblock
\href{https://doi.org/10.1007/s00453-024-01239-y}{doi:\nolinkurl{10.1007/s00453-024-01239-y}}


\bibitem[Bradac et~al\mbox{.}(2020)]%
        {BradacEtAl2020}
\bibfield{author}{\bibinfo{person}{Domagoj Bradac}, \bibinfo{person}{Anupam Gupta}, \bibinfo{person}{Sahil Singla}, {and} \bibinfo{person}{Goran Zuzic}.} \bibinfo{year}{2020}\natexlab{}.
\newblock \showarticletitle{{Robust Algorithms for the Secretary Problem}}. In \bibinfo{booktitle}{\emph{11th Innovations in Theoretical Computer Science Conference (ITCS 2020)}} \emph{(\bibinfo{series}{Leibniz International Proceedings in Informatics (LIPIcs)}, Vol.~\bibinfo{volume}{151})}, \bibfield{editor}{\bibinfo{person}{Thomas Vidick}} (Ed.). \bibinfo{publisher}{Schloss Dagstuhl -- Leibniz-Zentrum f{\"u}r Informatik}, \bibinfo{address}{Dagstuhl, Germany}, \bibinfo{pages}{32:1--32:26}.
\newblock
\href{https://doi.org/10.4230/LIPIcs.ITCS.2020.32}{doi:\nolinkurl{10.4230/LIPIcs.ITCS.2020.32}}


\bibitem[Braun and Sarkar(2024)]%
        {BraunSarkar2024}
\bibfield{author}{\bibinfo{person}{Alexander Braun} {and} \bibinfo{person}{Sherry Sarkar}.} \bibinfo{year}{2024}\natexlab{}.
\newblock \showarticletitle{The Secretary Problem with Predicted Additive Gap}. In \bibinfo{booktitle}{\emph{Advances in Neural Information Processing Systems}}, \bibfield{editor}{\bibinfo{person}{A.~Globerson}, \bibinfo{person}{L.~Mackey}, \bibinfo{person}{D.~Belgrave}, \bibinfo{person}{A.~Fan}, \bibinfo{person}{U.~Paquet}, \bibinfo{person}{J.~Tomczak}, {and} \bibinfo{person}{C.~Zhang}} (Eds.), Vol.~\bibinfo{volume}{37}. \bibinfo{publisher}{Curran Associates, Inc.}, \bibinfo{pages}{16321--16341}.
\newblock
\href{https://doi.org/10.52202/079017-0521}{doi:\nolinkurl{10.52202/079017-0521}}


\bibitem[Bruss(1984)]%
        {Bruss1984}
\bibfield{author}{\bibinfo{person}{F.~Thomas Bruss}.} \bibinfo{year}{1984}\natexlab{}.
\newblock \showarticletitle{A Unified Approach to a Class of Best Choice Problems with an Unknown Number of Options}.
\newblock \bibinfo{journal}{\emph{The Annals of Probability}} \bibinfo{volume}{12}, \bibinfo{number}{3} (\bibinfo{year}{1984}), \bibinfo{pages}{882--889}.
\newblock
\href{https://doi.org/10.1214/aop/1176993237}{doi:\nolinkurl{10.1214/aop/1176993237}}


\bibitem[Buchbinder et~al\mbox{.}(2014)]%
        {BuchbinderEtAl2014}
\bibfield{author}{\bibinfo{person}{Niv Buchbinder}, \bibinfo{person}{Kamal Jain}, {and} \bibinfo{person}{Mohit Singh}.} \bibinfo{year}{2014}\natexlab{}.
\newblock \showarticletitle{Secretary Problems via Linear Programming}.
\newblock \bibinfo{journal}{\emph{Mathematics of Operations Research}} \bibinfo{volume}{39}, \bibinfo{number}{1} (\bibinfo{year}{2014}), \bibinfo{pages}{190--206}.
\newblock
\href{https://doi.org/10.1287/moor.2013.0604}{doi:\nolinkurl{10.1287/moor.2013.0604}}


\bibitem[Chen et~al\mbox{.}(2026)]%
        {pmlr-v306-chen26gt}
\bibfield{author}{\bibinfo{person}{Peng Chen}, \bibinfo{person}{Hailiang Zhao}, \bibinfo{person}{Xueyan Tang}, \bibinfo{person}{Yixuan Wang}, {and} \bibinfo{person}{Shuiguang Deng}.} \bibinfo{year}{2026}\natexlab{}.
\newblock \showarticletitle{Towards Optimal Robustness in Learning-Augmented Paging}. In \bibinfo{booktitle}{\emph{Proceedings of the 43rd International Conference on Machine Learning}} \emph{(\bibinfo{series}{Proceedings of Machine Learning Research}, Vol.~\bibinfo{volume}{306})}. \bibinfo{publisher}{PMLR}, \bibinfo{pages}{18492--18516}.
\newblock
\urldef\tempurl%
\url{https://proceedings.mlr.press/v306/chen26gt.html}
\showURL{%
\tempurl}


\bibitem[Choo and Ling(2024)]%
        {ChooLing2024}
\bibfield{author}{\bibinfo{person}{Davin Choo} {and} \bibinfo{person}{Chun~Kai Ling}.} \bibinfo{year}{2024}\natexlab{}.
\newblock \bibinfo{title}{A short note about the learning-augmented secretary problem}.
\newblock
\showeprint[arxiv]{2410.06583}~[cs.DS]


\bibitem[Correa et~al\mbox{.}(2021a)]%
        {CorreaEtAl2025Sampling}
\bibfield{author}{\bibinfo{person}{Jos{\'{e}} Correa}, \bibinfo{person}{Andr{\'{e}}s Cristi}, \bibinfo{person}{Laurent Feuilloley}, \bibinfo{person}{Tim Oosterwijk}, {and} \bibinfo{person}{Alexandros Tsigonias-Dimitriadis}.} \bibinfo{year}{2021}\natexlab{a}.
\newblock \showarticletitle{The Secretary Problem with Independent Sampling}. In \bibinfo{booktitle}{\emph{Proceedings of the 2021 ACM-SIAM Symposium on Discrete Algorithms (SODA)}}. \bibinfo{publisher}{Society for Industrial and Applied Mathematics}, \bibinfo{pages}{2047--2058}.
\newblock
\href{https://doi.org/10.1137/1.9781611976465.122}{doi:\nolinkurl{10.1137/1.9781611976465.122}}


\bibitem[Correa et~al\mbox{.}(2019a)]%
        {CorreaEtAl2019}
\bibfield{author}{\bibinfo{person}{Jos\'e Correa}, \bibinfo{person}{Paul D{\"u}tting}, \bibinfo{person}{Felix Fischer}, {and} \bibinfo{person}{Kevin Schewior}.} \bibinfo{year}{2019}\natexlab{a}.
\newblock \showarticletitle{Prophet Inequalities for {I.I.D.} Random Variables from an Unknown Distribution}. In \bibinfo{booktitle}{\emph{Proceedings of the 2019 ACM Conference on Economics and Computation}} \emph{(\bibinfo{series}{EC '19})}. \bibinfo{publisher}{Association for Computing Machinery}, \bibinfo{pages}{3--17}.
\newblock
\href{https://doi.org/10.1145/3328526.3329627}{doi:\nolinkurl{10.1145/3328526.3329627}}


\bibitem[Correa et~al\mbox{.}(2019b)]%
        {CorreaEtAl2019Survey}
\bibfield{author}{\bibinfo{person}{Jose Correa}, \bibinfo{person}{Patricio Foncea}, \bibinfo{person}{Ruben Hoeksma}, \bibinfo{person}{Tim Oosterwijk}, {and} \bibinfo{person}{Tjark Vredeveld}.} \bibinfo{year}{2019}\natexlab{b}.
\newblock \showarticletitle{Recent developments in prophet inequalities}.
\newblock \bibinfo{journal}{\emph{ACM SIGecom Exchanges}} \bibinfo{volume}{17}, \bibinfo{number}{1} (\bibinfo{year}{2019}), \bibinfo{pages}{61--70}.
\newblock
\href{https://doi.org/10.1145/3331033.3331039}{doi:\nolinkurl{10.1145/3331033.3331039}}


\bibitem[Correa et~al\mbox{.}(2021b)]%
        {CorreaSaonaZiliotto2021}
\bibfield{author}{\bibinfo{person}{Jose Correa}, \bibinfo{person}{Raimundo Saona}, {and} \bibinfo{person}{Bruno Ziliotto}.} \bibinfo{year}{2021}\natexlab{b}.
\newblock \showarticletitle{Prophet secretary through blind strategies}.
\newblock \bibinfo{journal}{\emph{Mathematical Programming}} \bibinfo{volume}{190}, \bibinfo{number}{1--2} (\bibinfo{year}{2021}), \bibinfo{pages}{483--521}.
\newblock
\href{https://doi.org/10.1007/s10107-020-01544-8}{doi:\nolinkurl{10.1007/s10107-020-01544-8}}


\bibitem[Daneshvaramoli et~al\mbox{.}(2025)]%
        {DaneshvaramoliEtAl2025}
\bibfield{author}{\bibinfo{person}{Mohammadreza Daneshvaramoli}, \bibinfo{person}{Helia Karisani}, \bibinfo{person}{Adam Lechowicz}, \bibinfo{person}{Bo Sun}, \bibinfo{person}{Cameron~N Musco}, {and} \bibinfo{person}{Mohammad Hajiesmaili}.} \bibinfo{year}{2025}\natexlab{}.
\newblock \showarticletitle{Near-Optimal Consistency-Robustness Trade-Offs for Learning-Augmented Online Knapsack Problems}. In \bibinfo{booktitle}{\emph{Proceedings of the 42nd International Conference on Machine Learning}} \emph{(\bibinfo{series}{Proceedings of Machine Learning Research}, Vol.~\bibinfo{volume}{267})}, \bibfield{editor}{\bibinfo{person}{Aarti Singh}, \bibinfo{person}{Maryam Fazel}, \bibinfo{person}{Daniel Hsu}, \bibinfo{person}{Simon Lacoste-Julien}, \bibinfo{person}{Felix Berkenkamp}, \bibinfo{person}{Tegan Maharaj}, \bibinfo{person}{Kiri Wagstaff}, {and} \bibinfo{person}{Jerry Zhu}} (Eds.). \bibinfo{publisher}{PMLR}, \bibinfo{pages}{12459--12489}.
\newblock
\urldef\tempurl%
\url{https://proceedings.mlr.press/v267/daneshvaramoli25a.html}
\showURL{%
\tempurl}


\bibitem[Diakonikolas et~al\mbox{.}(2021)]%
        {DiakonikolasEtAl2021}
\bibfield{author}{\bibinfo{person}{Ilias Diakonikolas}, \bibinfo{person}{Vasilis Kontonis}, \bibinfo{person}{Christos Tzamos}, \bibinfo{person}{Ali Vakilian}, {and} \bibinfo{person}{Nikos Zarifis}.} \bibinfo{year}{2021}\natexlab{}.
\newblock \showarticletitle{Learning Online Algorithms with Distributional Advice}. In \bibinfo{booktitle}{\emph{Proceedings of the 38th International Conference on Machine Learning}} \emph{(\bibinfo{series}{Proceedings of Machine Learning Research}, Vol.~\bibinfo{volume}{139})}, \bibfield{editor}{\bibinfo{person}{Marina Meila} {and} \bibinfo{person}{Tong Zhang}} (Eds.). \bibinfo{publisher}{PMLR}, \bibinfo{pages}{2687--2696}.
\newblock
\urldef\tempurl%
\url{https://proceedings.mlr.press/v139/diakonikolas21a.html}
\showURL{%
\tempurl}


\bibitem[D{\"u}tting et~al\mbox{.}(2024)]%
        {DuttingEtAl2024}
\bibfield{author}{\bibinfo{person}{Paul D{\"u}tting}, \bibinfo{person}{Silvio Lattanzi}, \bibinfo{person}{Renato Paes~Leme}, {and} \bibinfo{person}{Sergei Vassilvitskii}.} \bibinfo{year}{2024}\natexlab{}.
\newblock \showarticletitle{Secretaries with Advice}.
\newblock \bibinfo{journal}{\emph{Mathematics of Operations Research}} \bibinfo{volume}{49}, \bibinfo{number}{2} (\bibinfo{year}{2024}), \bibinfo{pages}{856--879}.
\newblock
\href{https://doi.org/10.1287/moor.2023.1384}{doi:\nolinkurl{10.1287/moor.2023.1384}}


\bibitem[Dynkin(1963)]%
        {Dynkin1963}
\bibfield{author}{\bibinfo{person}{E.~B. Dynkin}.} \bibinfo{year}{1963}\natexlab{}.
\newblock \showarticletitle{Optimal choice of the stopping moment of a {Markov} process}.
\newblock \bibinfo{journal}{\emph{Doklady Akademii Nauk SSSR}} \bibinfo{volume}{150}, \bibinfo{number}{2} (\bibinfo{year}{1963}), \bibinfo{pages}{238--240}.
\newblock
\urldef\tempurl%
\url{https://www.mathnet.ru/eng/dan27932}
\showURL{%
\tempurl}
\newblock
\shownote{In Russian}.


\bibitem[Eberle and Lindermayr(2026)]%
        {EberleLindermayr2026}
\bibfield{author}{\bibinfo{person}{Franziska Eberle} {and} \bibinfo{person}{Alexander Lindermayr}.} \bibinfo{year}{2026}\natexlab{}.
\newblock \bibinfo{title}{The Secretary Problem with a Stochastic Precursor}.
\newblock
\showeprint[arxiv]{2605.22653}~[cs.DS]


\bibitem[Esfandiari et~al\mbox{.}(2017)]%
        {EsfandiariEtAl2017}
\bibfield{author}{\bibinfo{person}{Hossein Esfandiari}, \bibinfo{person}{MohammadTaghi Hajiaghayi}, \bibinfo{person}{Vahid Liaghat}, {and} \bibinfo{person}{Morteza Monemizadeh}.} \bibinfo{year}{2017}\natexlab{}.
\newblock \showarticletitle{Prophet Secretary}.
\newblock \bibinfo{journal}{\emph{SIAM Journal on Discrete Mathematics}} \bibinfo{volume}{31}, \bibinfo{number}{3} (\bibinfo{year}{2017}), \bibinfo{pages}{1685--1701}.
\newblock
\href{https://doi.org/10.1137/15M1029394}{doi:\nolinkurl{10.1137/15M1029394}}


\bibitem[Esfandiari et~al\mbox{.}(2020)]%
        {EsfandiariEtAl2020}
\bibfield{author}{\bibinfo{person}{Hossein Esfandiari}, \bibinfo{person}{MohammadTaghi Hajiaghayi}, \bibinfo{person}{Brendan Lucier}, {and} \bibinfo{person}{Michael Mitzenmacher}.} \bibinfo{year}{2020}\natexlab{}.
\newblock \showarticletitle{Prophets, Secretaries, and Maximizing the Probability of Choosing the Best}. In \bibinfo{booktitle}{\emph{Proceedings of the Twenty Third International Conference on Artificial Intelligence and Statistics}} \emph{(\bibinfo{series}{Proceedings of Machine Learning Research}, Vol.~\bibinfo{volume}{108})}, \bibfield{editor}{\bibinfo{person}{Silvia Chiappa} {and} \bibinfo{person}{Roberto Calandra}} (Eds.). \bibinfo{publisher}{PMLR}, \bibinfo{pages}{3717--3727}.
\newblock
\urldef\tempurl%
\url{https://proceedings.mlr.press/v108/esfandiari20a.html}
\showURL{%
\tempurl}


\bibitem[Feldman et~al\mbox{.}(2011)]%
        {FeldmanEtAl2011}
\bibfield{author}{\bibinfo{person}{Moran Feldman}, \bibinfo{person}{Joseph~(Seffi) Naor}, {and} \bibinfo{person}{Roy Schwartz}.} \bibinfo{year}{2011}\natexlab{}.
\newblock \showarticletitle{Improved Competitive Ratios for Submodular Secretary Problems (Extended Abstract)}. In \bibinfo{booktitle}{\emph{Approximation, Randomization, and Combinatorial Optimization. Algorithms and Techniques}}, \bibfield{editor}{\bibinfo{person}{Leslie~Ann Goldberg}, \bibinfo{person}{Klaus Jansen}, \bibinfo{person}{R.~Ravi}, {and} \bibinfo{person}{Jos{\'e} D.~P. Rolim}} (Eds.). \bibinfo{publisher}{Springer Berlin Heidelberg}, \bibinfo{address}{Berlin, Heidelberg}, \bibinfo{pages}{218--229}.
\newblock
\href{https://doi.org/10.1007/978-3-642-22935-0_19}{doi:\nolinkurl{10.1007/978-3-642-22935-0_19}}


\bibitem[Feldman et~al\mbox{.}(2015)]%
        {FeldmanSvenssonZenklusen2015}
\bibfield{author}{\bibinfo{person}{Moran Feldman}, \bibinfo{person}{Ola Svensson}, {and} \bibinfo{person}{Rico Zenklusen}.} \bibinfo{year}{2015}\natexlab{}.
\newblock \showarticletitle{A Simple {$O(\log\log(\mathrm{rank}))$}-Competitive Algorithm for the Matroid Secretary Problem}. In \bibinfo{booktitle}{\emph{Proceedings of the Twenty-Sixth Annual ACM-SIAM Symposium on Discrete Algorithms}}, \bibfield{editor}{\bibinfo{person}{Piotr Indyk}} (Ed.). \bibinfo{publisher}{Society for Industrial and Applied Mathematics}, \bibinfo{pages}{1189--1201}.
\newblock
\href{https://doi.org/10.1137/1.9781611973730.79}{doi:\nolinkurl{10.1137/1.9781611973730.79}}


\bibitem[Freund and Schapire(1999)]%
        {FreundSchapire1999}
\bibfield{author}{\bibinfo{person}{Yoav Freund} {and} \bibinfo{person}{Robert~E. Schapire}.} \bibinfo{year}{1999}\natexlab{}.
\newblock \showarticletitle{Adaptive Game Playing Using Multiplicative Weights}.
\newblock \bibinfo{journal}{\emph{Games and Economic Behavior}} \bibinfo{volume}{29}, \bibinfo{number}{1--2} (\bibinfo{year}{1999}), \bibinfo{pages}{79--103}.
\newblock
\href{https://doi.org/10.1006/game.1999.0738}{doi:\nolinkurl{10.1006/game.1999.0738}}


\bibitem[Fujii and Yoshida(2024)]%
        {FujiiYoshida2024}
\bibfield{author}{\bibinfo{person}{Kaito Fujii} {and} \bibinfo{person}{Yuichi Yoshida}.} \bibinfo{year}{2024}\natexlab{}.
\newblock \showarticletitle{The Secretary Problem with Predictions}.
\newblock \bibinfo{journal}{\emph{Mathematics of Operations Research}} \bibinfo{volume}{49}, \bibinfo{number}{2} (\bibinfo{year}{2024}), \bibinfo{pages}{1241--1262}.
\newblock
\href{https://doi.org/10.1287/moor.2022.0031}{doi:\nolinkurl{10.1287/moor.2022.0031}}


\bibitem[Gehnen et~al\mbox{.}(2024)]%
        {GehnenEtAl2024}
\bibfield{author}{\bibinfo{person}{Matthias Gehnen}, \bibinfo{person}{Henri Lotze}, {and} \bibinfo{person}{Peter Rossmanith}.} \bibinfo{year}{2024}\natexlab{}.
\newblock \showarticletitle{{Online Simple Knapsack with Bounded Predictions}}. In \bibinfo{booktitle}{\emph{41st International Symposium on Theoretical Aspects of Computer Science (STACS 2024)}} \emph{(\bibinfo{series}{Leibniz International Proceedings in Informatics (LIPIcs)}, Vol.~\bibinfo{volume}{289})}, \bibfield{editor}{\bibinfo{person}{Olaf Beyersdorff}, \bibinfo{person}{Mamadou~Moustapha Kant\'{e}}, \bibinfo{person}{Orna Kupferman}, {and} \bibinfo{person}{Daniel Lokshtanov}} (Eds.). \bibinfo{publisher}{Schloss Dagstuhl -- Leibniz-Zentrum f{\"u}r Informatik}, \bibinfo{address}{Dagstuhl, Germany}, \bibinfo{pages}{37:1--37:20}.
\newblock
\href{https://doi.org/10.4230/LIPIcs.STACS.2024.37}{doi:\nolinkurl{10.4230/LIPIcs.STACS.2024.37}}


\bibitem[Gilbert and Mosteller(1966)]%
        {GilbertMosteller1966}
\bibfield{author}{\bibinfo{person}{John~P. Gilbert} {and} \bibinfo{person}{Frederick Mosteller}.} \bibinfo{year}{1966}\natexlab{}.
\newblock \showarticletitle{Recognizing the Maximum of a Sequence}.
\newblock \bibinfo{journal}{\emph{J. Amer. Statist. Assoc.}} \bibinfo{volume}{61}, \bibinfo{number}{313} (\bibinfo{year}{1966}), \bibinfo{pages}{35--73}.
\newblock
\href{https://doi.org/10.1080/01621459.1966.10502008}{doi:\nolinkurl{10.1080/01621459.1966.10502008}}


\bibitem[Gnedin(2022)]%
        {Gnedin2022}
\bibfield{author}{\bibinfo{person}{Alexander Gnedin}.} \bibinfo{year}{2022}\natexlab{}.
\newblock \showarticletitle{The best choice problem with random arrivals: How to beat the {$1/e$}-strategy}.
\newblock \bibinfo{journal}{\emph{Stochastic Processes and their Applications}}  \bibinfo{volume}{145} (\bibinfo{year}{2022}), \bibinfo{pages}{226--240}.
\newblock
\href{https://doi.org/10.1016/j.spa.2021.12.008}{doi:\nolinkurl{10.1016/j.spa.2021.12.008}}


\bibitem[Goldner et~al\mbox{.}(2026)]%
        {pmlr-v306-goldner26a}
\bibfield{author}{\bibinfo{person}{Kira Goldner}, \bibinfo{person}{Divyarthi Mohan}, {and} \bibinfo{person}{Thodoris Tsilivis}.} \bibinfo{year}{2026}\natexlab{}.
\newblock \showarticletitle{Knowing Who, Not How Much: Learning-Augmented Mechanisms for Consumer Utility Maximization}. In \bibinfo{booktitle}{\emph{Proceedings of the 43rd International Conference on Machine Learning}} \emph{(\bibinfo{series}{Proceedings of Machine Learning Research}, Vol.~\bibinfo{volume}{306})}, \bibfield{editor}{\bibinfo{person}{Tong Zhang}, \bibinfo{person}{Miroslav Dudik}, \bibinfo{person}{Martin Jaggi}, \bibinfo{person}{Alekh Agarwal}, \bibinfo{person}{Sharon Li}, \bibinfo{person}{Dale Schuurmans}, \bibinfo{person}{Jerry Zhu}, \bibinfo{person}{Felix Berkenkamp}, \bibinfo{person}{Hanze Dong}, {and} \bibinfo{person}{Alberto Bietti}} (Eds.). \bibinfo{publisher}{PMLR}, \bibinfo{pages}{35716--35739}.
\newblock
\urldef\tempurl%
\url{https://proceedings.mlr.press/v306/goldner26a.html}
\showURL{%
\tempurl}


\bibitem[Gollapudi and Panigrahi(2019)]%
        {GollapudiPanigrahi2019}
\bibfield{author}{\bibinfo{person}{Sreenivas Gollapudi} {and} \bibinfo{person}{Debmalya Panigrahi}.} \bibinfo{year}{2019}\natexlab{}.
\newblock \showarticletitle{Online Algorithms for Rent-Or-Buy with Expert Advice}. In \bibinfo{booktitle}{\emph{Proceedings of the 36th International Conference on Machine Learning}} \emph{(\bibinfo{series}{Proceedings of Machine Learning Research}, Vol.~\bibinfo{volume}{97})}, \bibfield{editor}{\bibinfo{person}{Kamalika Chaudhuri} {and} \bibinfo{person}{Ruslan Salakhutdinov}} (Eds.). \bibinfo{publisher}{PMLR}, \bibinfo{pages}{2319--2327}.
\newblock
\urldef\tempurl%
\url{https://proceedings.mlr.press/v97/gollapudi19a.html}
\showURL{%
\tempurl}


\bibitem[Gravin et~al\mbox{.}(2023)]%
        {GravinSunTang2023}
\bibfield{author}{\bibinfo{person}{Nick Gravin}, \bibinfo{person}{Enze Sun}, {and} \bibinfo{person}{Zhihao~Gavin Tang}.} \bibinfo{year}{2023}\natexlab{}.
\newblock \showarticletitle{Online Ordinal Problems: Optimality of Comparison-based Algorithms and their Cardinal Complexity}. In \bibinfo{booktitle}{\emph{2023 IEEE 64th Annual Symposium on Foundations of Computer Science (FOCS)}}. \bibinfo{publisher}{IEEE}, \bibinfo{pages}{1863--1876}.
\newblock
\href{https://doi.org/10.1109/FOCS57990.2023.00113}{doi:\nolinkurl{10.1109/FOCS57990.2023.00113}}


\bibitem[Gupta and Singla(2021)]%
        {GuptaSingla2021}
\bibfield{author}{\bibinfo{person}{Anupam Gupta} {and} \bibinfo{person}{Sahil Singla}.} \bibinfo{year}{2021}\natexlab{}.
\newblock \showarticletitle{Random-Order Models}.
\newblock In \bibinfo{booktitle}{\emph{Beyond the Worst-Case Analysis of Algorithms}}, \bibfield{editor}{\bibinfo{person}{Tim Roughgarden}} (Ed.). \bibinfo{publisher}{Cambridge University Press}, \bibinfo{pages}{234--258}.
\newblock
\href{https://doi.org/10.1017/9781108637435.015}{doi:\nolinkurl{10.1017/9781108637435.015}}


\bibitem[Huang(2026)]%
        {Huang2026}
\bibfield{author}{\bibinfo{person}{Zhiyi Huang}.} \bibinfo{year}{2026}\natexlab{}.
\newblock \bibinfo{title}{Settling the Matroid Secretary Problem}.
\newblock
\showeprint[arxiv]{2609.30421}~[cs.DS]


\bibitem[Im et~al\mbox{.}(2021)]%
        {ImEtAl2021}
\bibfield{author}{\bibinfo{person}{Sungjin Im}, \bibinfo{person}{Ravi Kumar}, \bibinfo{person}{Mahshid Montazer~Qaem}, {and} \bibinfo{person}{Manish Purohit}.} \bibinfo{year}{2021}\natexlab{}.
\newblock \showarticletitle{Online Knapsack with Frequency Predictions}. In \bibinfo{booktitle}{\emph{Advances in Neural Information Processing Systems}}, \bibfield{editor}{\bibinfo{person}{M.~Ranzato}, \bibinfo{person}{A.~Beygelzimer}, \bibinfo{person}{Y.~Dauphin}, \bibinfo{person}{P.S. Liang}, {and} \bibinfo{person}{J.~Wortman Vaughan}} (Eds.), Vol.~\bibinfo{volume}{34}. \bibinfo{publisher}{Curran Associates, Inc.}, \bibinfo{pages}{2733--2743}.
\newblock
\urldef\tempurl%
\url{https://proceedings.neurips.cc/paper_files/paper/2021/file/161c5c5ad51fcc884157890511b3c8b0-Paper.pdf}
\showURL{%
\tempurl}


\bibitem[Jiang et~al\mbox{.}(2021)]%
        {JiangEtAl2021}
\bibfield{author}{\bibinfo{person}{Zhihao Jiang}, \bibinfo{person}{Pinyan Lu}, \bibinfo{person}{Zhihao~Gavin Tang}, {and} \bibinfo{person}{Yuhao Zhang}.} \bibinfo{year}{2021}\natexlab{}.
\newblock \showarticletitle{Online Selection Problems against Constrained Adversary}. In \bibinfo{booktitle}{\emph{Proceedings of the 38th International Conference on Machine Learning}} \emph{(\bibinfo{series}{Proceedings of Machine Learning Research}, Vol.~\bibinfo{volume}{139})}, \bibfield{editor}{\bibinfo{person}{Marina Meila} {and} \bibinfo{person}{Tong Zhang}} (Eds.). \bibinfo{publisher}{PMLR}, \bibinfo{pages}{5002--5012}.
\newblock
\urldef\tempurl%
\url{https://proceedings.mlr.press/v139/jiang21h.html}
\showURL{%
\tempurl}


\bibitem[Kaplan et~al\mbox{.}(2020)]%
        {KaplanEtAl2020}
\bibfield{author}{\bibinfo{person}{Haim Kaplan}, \bibinfo{person}{David Naori}, {and} \bibinfo{person}{Danny Raz}.} \bibinfo{year}{2020}\natexlab{}.
\newblock \showarticletitle{Competitive Analysis with a Sample and the Secretary Problem}. In \bibinfo{booktitle}{\emph{Proceedings of the Thirty-First Annual ACM-SIAM Symposium on Discrete Algorithms}}. \bibinfo{publisher}{Society for Industrial and Applied Mathematics}, \bibinfo{pages}{2082--2095}.
\newblock
\href{https://doi.org/10.1137/1.9781611975994.128}{doi:\nolinkurl{10.1137/1.9781611975994.128}}


\bibitem[Karisani et~al\mbox{.}(2026)]%
        {KarisaniEtAl2026}
\bibfield{author}{\bibinfo{person}{Helia Karisani}, \bibinfo{person}{Mohammadreza Daneshvaramoli}, \bibinfo{person}{Hedyeh Beyhaghi}, \bibinfo{person}{Mohammad Hajiesmaili}, {and} \bibinfo{person}{Cameron Musco}.} \bibinfo{year}{2026}\natexlab{}.
\newblock \showarticletitle{{The Secretary Problem with Predictions and a Chosen Order}}. In \bibinfo{booktitle}{\emph{17th Innovations in Theoretical Computer Science Conference (ITCS 2026)}} \emph{(\bibinfo{series}{Leibniz International Proceedings in Informatics (LIPIcs)}, Vol.~\bibinfo{volume}{362})}, \bibfield{editor}{\bibinfo{person}{Shubhangi Saraf}} (Ed.). \bibinfo{publisher}{Schloss Dagstuhl -- Leibniz-Zentrum f{\"u}r Informatik}, \bibinfo{address}{Dagstuhl, Germany}, \bibinfo{pages}{86:1--86:24}.
\newblock
\href{https://doi.org/10.4230/LIPIcs.ITCS.2026.86}{doi:\nolinkurl{10.4230/LIPIcs.ITCS.2026.86}}


\bibitem[Kesselheim and T\"{o}nnis(2017)]%
        {KesselheimTonnis2017}
\bibfield{author}{\bibinfo{person}{Thomas Kesselheim} {and} \bibinfo{person}{Andreas T\"{o}nnis}.} \bibinfo{year}{2017}\natexlab{}.
\newblock \showarticletitle{{Submodular Secretary Problems: Cardinality, Matching, and Linear Constraints}}. In \bibinfo{booktitle}{\emph{Approximation, Randomization, and Combinatorial Optimization. Algorithms and Techniques (APPROX/RANDOM 2017)}} \emph{(\bibinfo{series}{Leibniz International Proceedings in Informatics (LIPIcs)}, Vol.~\bibinfo{volume}{81})}, \bibfield{editor}{\bibinfo{person}{Klaus Jansen}, \bibinfo{person}{Jos\'{e} D.~P. Rolim}, \bibinfo{person}{David~P. Williamson}, {and} \bibinfo{person}{Santosh~S. Vempala}} (Eds.). \bibinfo{publisher}{Schloss Dagstuhl -- Leibniz-Zentrum f{\"u}r Informatik}, \bibinfo{address}{Dagstuhl, Germany}, \bibinfo{pages}{16:1--16:22}.
\newblock
\href{https://doi.org/10.4230/LIPIcs.APPROX-RANDOM.2017.16}{doi:\nolinkurl{10.4230/LIPIcs.APPROX-RANDOM.2017.16}}


\bibitem[Khodak et~al\mbox{.}(2022)]%
        {KhodakEtAl2022}
\bibfield{author}{\bibinfo{person}{Mikhail Khodak}, \bibinfo{person}{Maria-Florina Balcan}, \bibinfo{person}{Ameet Talwalkar}, {and} \bibinfo{person}{Sergei Vassilvitskii}.} \bibinfo{year}{2022}\natexlab{}.
\newblock \showarticletitle{Learning Predictions for Algorithms with Predictions}. In \bibinfo{booktitle}{\emph{Advances in Neural Information Processing Systems}}, \bibfield{editor}{\bibinfo{person}{S.~Koyejo}, \bibinfo{person}{S.~Mohamed}, \bibinfo{person}{A.~Agarwal}, \bibinfo{person}{D.~Belgrave}, \bibinfo{person}{K.~Cho}, {and} \bibinfo{person}{A.~Oh}} (Eds.), Vol.~\bibinfo{volume}{35}. \bibinfo{publisher}{Curran Associates, Inc.}, \bibinfo{pages}{3542--3555}.
\newblock
\href{https://doi.org/10.52202/068431-0256}{doi:\nolinkurl{10.52202/068431-0256}}


\bibitem[Kleinberg(2005)]%
        {Kleinberg2005}
\bibfield{author}{\bibinfo{person}{Robert Kleinberg}.} \bibinfo{year}{2005}\natexlab{}.
\newblock \showarticletitle{A Multiple-Choice Secretary Algorithm with Applications to Online Auctions}. In \bibinfo{booktitle}{\emph{Proceedings of the Sixteenth Annual ACM-SIAM Symposium on Discrete Algorithms}}. \bibinfo{publisher}{Society for Industrial and Applied Mathematics}, \bibinfo{pages}{630--631}.
\newblock
\urldef\tempurl%
\url{https://www.cs.cornell.edu/~rdk/papers/MultSec.pdf}
\showURL{%
\tempurl}


\bibitem[Korula and P{\'a}l(2009)]%
        {KorulaPal2009}
\bibfield{author}{\bibinfo{person}{Nitish Korula} {and} \bibinfo{person}{Martin P{\'a}l}.} \bibinfo{year}{2009}\natexlab{}.
\newblock \showarticletitle{Algorithms for Secretary Problems on Graphs and Hypergraphs}. In \bibinfo{booktitle}{\emph{Automata, Languages and Programming}}, \bibfield{editor}{\bibinfo{person}{Susanne Albers}, \bibinfo{person}{Alberto Marchetti-Spaccamela}, \bibinfo{person}{Yossi Matias}, \bibinfo{person}{Sotiris Nikoletseas}, {and} \bibinfo{person}{Wolfgang Thomas}} (Eds.). \bibinfo{publisher}{Springer Berlin Heidelberg}, \bibinfo{address}{Berlin, Heidelberg}, \bibinfo{pages}{508--520}.
\newblock
\href{https://doi.org/10.1007/978-3-642-02930-1_42}{doi:\nolinkurl{10.1007/978-3-642-02930-1_42}}


\bibitem[Lachish(2014)]%
        {Lachish2014}
\bibfield{author}{\bibinfo{person}{Oded Lachish}.} \bibinfo{year}{2014}\natexlab{}.
\newblock \showarticletitle{{$O(\log\log \mathrm{rank})$} Competitive Ratio for the Matroid Secretary Problem}. In \bibinfo{booktitle}{\emph{2014 IEEE 55th Annual Symposium on Foundations of Computer Science}}. \bibinfo{publisher}{IEEE}, \bibinfo{pages}{326--335}.
\newblock
\href{https://doi.org/10.1109/FOCS.2014.42}{doi:\nolinkurl{10.1109/FOCS.2014.42}}


\bibitem[Lattanzi et~al\mbox{.}(2020)]%
        {LattanziEtAl2020}
\bibfield{author}{\bibinfo{person}{Silvio Lattanzi}, \bibinfo{person}{Thomas Lavastida}, \bibinfo{person}{Benjamin Moseley}, {and} \bibinfo{person}{Sergei Vassilvitskii}.} \bibinfo{year}{2020}\natexlab{}.
\newblock \showarticletitle{Online Scheduling via Learned Weights}. In \bibinfo{booktitle}{\emph{Proceedings of the Thirty-First Annual ACM-SIAM Symposium on Discrete Algorithms}}. \bibinfo{publisher}{Society for Industrial and Applied Mathematics}, \bibinfo{pages}{1859--1877}.
\newblock
\href{https://doi.org/10.1137/1.9781611975994.114}{doi:\nolinkurl{10.1137/1.9781611975994.114}}


\bibitem[Lavastida et~al\mbox{.}(2021)]%
        {LavastidaEtAl2021}
\bibfield{author}{\bibinfo{person}{Thomas Lavastida}, \bibinfo{person}{Benjamin Moseley}, \bibinfo{person}{R. Ravi}, {and} \bibinfo{person}{Chenyang Xu}.} \bibinfo{year}{2021}\natexlab{}.
\newblock \showarticletitle{{Learnable and Instance-Robust Predictions for Online Matching, Flows and Load Balancing}}. In \bibinfo{booktitle}{\emph{29th Annual European Symposium on Algorithms (ESA 2021)}} \emph{(\bibinfo{series}{Leibniz International Proceedings in Informatics (LIPIcs)}, Vol.~\bibinfo{volume}{204})}, \bibfield{editor}{\bibinfo{person}{Petra Mutzel}, \bibinfo{person}{Rasmus Pagh}, {and} \bibinfo{person}{Grzegorz Herman}} (Eds.). \bibinfo{publisher}{Schloss Dagstuhl -- Leibniz-Zentrum f{\"u}r Informatik}, \bibinfo{address}{Dagstuhl, Germany}, \bibinfo{pages}{59:1--59:17}.
\newblock
\href{https://doi.org/10.4230/LIPIcs.ESA.2021.59}{doi:\nolinkurl{10.4230/LIPIcs.ESA.2021.59}}


\bibitem[Lechowicz et~al\mbox{.}(2024)]%
        {LechowiczEtAl2024}
\bibfield{author}{\bibinfo{person}{Adam Lechowicz}, \bibinfo{person}{Nicolas Christianson}, \bibinfo{person}{Bo Sun}, \bibinfo{person}{Noman Bashir}, \bibinfo{person}{Mohammad Hajiesmaili}, \bibinfo{person}{Adam Wierman}, {and} \bibinfo{person}{Prashant Shenoy}.} \bibinfo{year}{2024}\natexlab{}.
\newblock \showarticletitle{Online Conversion with Switching Costs: Robust and Learning-Augmented Algorithms}.
\newblock \bibinfo{journal}{\emph{ACM SIGMETRICS Performance Evaluation Review}} \bibinfo{volume}{52}, \bibinfo{number}{1} (\bibinfo{year}{2024}), \bibinfo{pages}{45--46}.
\newblock
\href{https://doi.org/10.1145/3673660.3655074}{doi:\nolinkurl{10.1145/3673660.3655074}}


\bibitem[Lindley(1961)]%
        {Lindley1961}
\bibfield{author}{\bibinfo{person}{D.~V. Lindley}.} \bibinfo{year}{1961}\natexlab{}.
\newblock \showarticletitle{Dynamic Programming and Decision Theory}.
\newblock \bibinfo{journal}{\emph{Journal of the Royal Statistical Society: Series C (Applied Statistics)}} \bibinfo{volume}{10}, \bibinfo{number}{1} (\bibinfo{year}{1961}), \bibinfo{pages}{39--51}.
\newblock
\href{https://doi.org/10.2307/2985407}{doi:\nolinkurl{10.2307/2985407}}


\bibitem[Lucier(2017)]%
        {Lucier2017}
\bibfield{author}{\bibinfo{person}{Brendan Lucier}.} \bibinfo{year}{2017}\natexlab{}.
\newblock \showarticletitle{An economic view of prophet inequalities}.
\newblock \bibinfo{journal}{\emph{ACM SIGecom Exchanges}} \bibinfo{volume}{16}, \bibinfo{number}{1} (\bibinfo{year}{2017}), \bibinfo{pages}{24--47}.
\newblock
\href{https://doi.org/10.1145/3144722.3144725}{doi:\nolinkurl{10.1145/3144722.3144725}}


\bibitem[Lykouris and Vassilvitskii(2021)]%
        {LykourisVassilvitskii2018}
\bibfield{author}{\bibinfo{person}{Thodoris Lykouris} {and} \bibinfo{person}{Sergei Vassilvitskii}.} \bibinfo{year}{2021}\natexlab{}.
\newblock \showarticletitle{Competitive Caching with Machine Learned Advice}.
\newblock \bibinfo{journal}{\emph{J. ACM}} \bibinfo{volume}{68}, \bibinfo{number}{4}, Article \bibinfo{articleno}{24} (\bibinfo{date}{July} \bibinfo{year}{2021}), \bibinfo{numpages}{25}~pages.
\newblock
\href{https://doi.org/10.1145/3447579}{doi:\nolinkurl{10.1145/3447579}}


\bibitem[Mitzenmacher and Vassilvitskii(2021)]%
        {MitzenmacherVassilvitskii2021}
\bibfield{author}{\bibinfo{person}{Michael Mitzenmacher} {and} \bibinfo{person}{Sergei Vassilvitskii}.} \bibinfo{year}{2021}\natexlab{}.
\newblock \showarticletitle{Algorithms with Predictions}.
\newblock In \bibinfo{booktitle}{\emph{Beyond the Worst-Case Analysis of Algorithms}}, \bibfield{editor}{\bibinfo{person}{Tim Roughgarden}} (Ed.). \bibinfo{publisher}{Cambridge University Press}, \bibinfo{pages}{646--662}.
\newblock
\href{https://doi.org/10.1017/9781108637435.037}{doi:\nolinkurl{10.1017/9781108637435.037}}


\bibitem[Moran et~al\mbox{.}(1985)]%
        {MoranEtAl1985}
\bibfield{author}{\bibinfo{person}{Shlomo Moran}, \bibinfo{person}{Marc Snir}, {and} \bibinfo{person}{Udi Manber}.} \bibinfo{year}{1985}\natexlab{}.
\newblock \showarticletitle{Applications of {Ramsey}'s Theorem to Decision Tree Complexity}.
\newblock \bibinfo{journal}{\emph{J. ACM}} \bibinfo{volume}{32}, \bibinfo{number}{4} (\bibinfo{year}{1985}), \bibinfo{pages}{938--949}.
\newblock
\href{https://doi.org/10.1145/4221.4259}{doi:\nolinkurl{10.1145/4221.4259}}


\bibitem[Nourmohammadi et~al\mbox{.}(2026)]%
        {NourmohammadiEtAl2026}
\bibfield{author}{\bibinfo{person}{Hasti Nourmohammadi}, \bibinfo{person}{Ying Cao}, \bibinfo{person}{Bo Sun}, {and} \bibinfo{person}{Xiaoqi Tan}.} \bibinfo{year}{2026}\natexlab{}.
\newblock \showarticletitle{Ordinal Secretaries with Advice}.
\newblock \bibinfo{journal}{\emph{Proceedings of the AAAI Conference on Artificial Intelligence}} \bibinfo{volume}{40}, \bibinfo{number}{43} (\bibinfo{year}{2026}), \bibinfo{pages}{37108--37116}.
\newblock
\href{https://doi.org/10.1609/aaai.v40i43.41040}{doi:\nolinkurl{10.1609/aaai.v40i43.41040}}


\bibitem[Presman and Sonin(1973)]%
        {PresmanSonin1973}
\bibfield{author}{\bibinfo{person}{E.~L. Presman} {and} \bibinfo{person}{I.~M. Sonin}.} \bibinfo{year}{1973}\natexlab{}.
\newblock \showarticletitle{The Best Choice Problem for a Random Number of Objects}.
\newblock \bibinfo{journal}{\emph{Theory of Probability \& Its Applications}} \bibinfo{volume}{17}, \bibinfo{number}{4} (\bibinfo{year}{1973}), \bibinfo{pages}{657--668}.
\newblock
\href{https://doi.org/10.1137/1117078}{doi:\nolinkurl{10.1137/1117078}}


\bibitem[Purohit et~al\mbox{.}(2018)]%
        {PurohitEtAl2018}
\bibfield{author}{\bibinfo{person}{Manish Purohit}, \bibinfo{person}{Zoya Svitkina}, {and} \bibinfo{person}{Ravi Kumar}.} \bibinfo{year}{2018}\natexlab{}.
\newblock \showarticletitle{Improving Online Algorithms via {ML} Predictions}. In \bibinfo{booktitle}{\emph{Advances in Neural Information Processing Systems}}, \bibfield{editor}{\bibinfo{person}{S.~Bengio}, \bibinfo{person}{H.~Wallach}, \bibinfo{person}{H.~Larochelle}, \bibinfo{person}{K.~Grauman}, \bibinfo{person}{N.~Cesa-Bianchi}, {and} \bibinfo{person}{R.~Garnett}} (Eds.), Vol.~\bibinfo{volume}{31}. \bibinfo{publisher}{Curran Associates, Inc.}, \bibinfo{pages}{9661--9670}.
\newblock
\urldef\tempurl%
\url{https://proceedings.neurips.cc/paper_files/paper/2018/file/73a427badebe0e32caa2e1fc7530b7f3-Paper.pdf}
\showURL{%
\tempurl}


\bibitem[Rohatgi(2020)]%
        {Rohatgi2020}
\bibfield{author}{\bibinfo{person}{Dhruv Rohatgi}.} \bibinfo{year}{2020}\natexlab{}.
\newblock \showarticletitle{Near-Optimal Bounds for Online Caching with Machine Learned Advice}. In \bibinfo{booktitle}{\emph{Proceedings of the 2020 ACM-SIAM Symposium on Discrete Algorithms (SODA)}}, \bibfield{editor}{\bibinfo{person}{Shuchi Chawla}} (Ed.). \bibinfo{publisher}{Society for Industrial and Applied Mathematics}, \bibinfo{pages}{1834--1845}.
\newblock
\href{https://doi.org/10.1137/1.9781611975994.112}{doi:\nolinkurl{10.1137/1.9781611975994.112}}


\bibitem[Samuel-Cahn(1984)]%
        {SamuelCahn1984}
\bibfield{author}{\bibinfo{person}{Ester Samuel-Cahn}.} \bibinfo{year}{1984}\natexlab{}.
\newblock \showarticletitle{Comparison of Threshold Stop Rules and Maximum for Independent Nonnegative Random Variables}.
\newblock \bibinfo{journal}{\emph{The Annals of Probability}} \bibinfo{volume}{12}, \bibinfo{number}{4} (\bibinfo{year}{1984}), \bibinfo{pages}{1213--1216}.
\newblock
\href{https://doi.org/10.1214/aop/1176993150}{doi:\nolinkurl{10.1214/aop/1176993150}}


\bibitem[Singla(2026)]%
        {Singla2026}
\bibfield{author}{\bibinfo{person}{Sahil Singla}.} \bibinfo{year}{2026}\natexlab{}.
\newblock \bibinfo{title}{The Matroid Secretary Conjecture is True}.
\newblock
\showeprint[arxiv]{2609.14555}~[cs.DS]


\bibitem[Sun et~al\mbox{.}(2021)]%
        {SunEtAl2021}
\bibfield{author}{\bibinfo{person}{Bo Sun}, \bibinfo{person}{Russell Lee}, \bibinfo{person}{Mohammad Hajiesmaili}, \bibinfo{person}{Adam Wierman}, {and} \bibinfo{person}{Danny Tsang}.} \bibinfo{year}{2021}\natexlab{}.
\newblock \showarticletitle{Pareto-Optimal Learning-Augmented Algorithms for Online Conversion Problems}. In \bibinfo{booktitle}{\emph{Advances in Neural Information Processing Systems}}, \bibfield{editor}{\bibinfo{person}{M.~Ranzato}, \bibinfo{person}{A.~Beygelzimer}, \bibinfo{person}{Y.~Dauphin}, \bibinfo{person}{P.S. Liang}, {and} \bibinfo{person}{J.~Wortman Vaughan}} (Eds.), Vol.~\bibinfo{volume}{34}. \bibinfo{publisher}{Curran Associates, Inc.}, \bibinfo{pages}{10339--10350}.
\newblock
\urldef\tempurl%
\url{https://proceedings.neurips.cc/paper_files/paper/2021/file/55a988dfb00a914717b3000a3374694c-Paper.pdf}
\showURL{%
\tempurl}


\bibitem[Wei(2020)]%
        {Wei2020}
\bibfield{author}{\bibinfo{person}{Alexander Wei}.} \bibinfo{year}{2020}\natexlab{}.
\newblock \showarticletitle{{Better and Simpler Learning-Augmented Online Caching}}. In \bibinfo{booktitle}{\emph{Approximation, Randomization, and Combinatorial Optimization. Algorithms and Techniques (APPROX/RANDOM 2020)}} \emph{(\bibinfo{series}{Leibniz International Proceedings in Informatics (LIPIcs)}, Vol.~\bibinfo{volume}{176})}, \bibfield{editor}{\bibinfo{person}{Jaros{\l}aw Byrka} {and} \bibinfo{person}{Raghu Meka}} (Eds.). \bibinfo{publisher}{Schloss Dagstuhl -- Leibniz-Zentrum f{\"u}r Informatik}, \bibinfo{address}{Dagstuhl, Germany}, \bibinfo{pages}{60:1--60:17}.
\newblock
\href{https://doi.org/10.4230/LIPIcs.APPROX/RANDOM.2020.60}{doi:\nolinkurl{10.4230/LIPIcs.APPROX/RANDOM.2020.60}}


\bibitem[Wei and Zhang(2020)]%
        {WeiZhang2020}
\bibfield{author}{\bibinfo{person}{Alexander Wei} {and} \bibinfo{person}{Fred Zhang}.} \bibinfo{year}{2020}\natexlab{}.
\newblock \showarticletitle{Optimal Robustness-Consistency Trade-offs for Learning-Augmented Online Algorithms}. In \bibinfo{booktitle}{\emph{Advances in Neural Information Processing Systems}}, \bibfield{editor}{\bibinfo{person}{H.~Larochelle}, \bibinfo{person}{M.~Ranzato}, \bibinfo{person}{R.~Hadsell}, \bibinfo{person}{M.F. Balcan}, {and} \bibinfo{person}{H.~Lin}} (Eds.), Vol.~\bibinfo{volume}{33}. \bibinfo{publisher}{Curran Associates, Inc.}, \bibinfo{pages}{8042--8053}.
\newblock
\urldef\tempurl%
\url{https://proceedings.neurips.cc/paper_files/paper/2020/file/5bd844f11fa520d54fa5edec06ea2507-Paper.pdf}
\showURL{%
\tempurl}


\bibitem[Yiming(2026)]%
        {Yiming2026}
\bibfield{author}{\bibinfo{person}{Kang Yiming}.} \bibinfo{year}{2026}\natexlab{}.
\newblock \showarticletitle{Secretary Problem with Predictions and Ordering}. In \bibinfo{booktitle}{\emph{Proceedings of the 29th International Conference on Artificial Intelligence and Statistics}} \emph{(\bibinfo{series}{Proceedings of Machine Learning Research}, Vol.~\bibinfo{volume}{300})}, \bibfield{editor}{\bibinfo{person}{Emtiyaz Khan}, \bibinfo{person}{Yingzhen Li}, \bibinfo{person}{Arno Solin}, {and} \bibinfo{person}{Aaditya Ramdas}} (Eds.). \bibinfo{publisher}{PMLR}, \bibinfo{pages}{352--360}.
\newblock
\urldef\tempurl%
\url{https://proceedings.mlr.press/v300/yiming26a.html}
\showURL{%
\tempurl}


\bibitem[Zhang and Jaillet(2027)]%
        {ZhangJaillet2023}
\bibfield{author}{\bibinfo{person}{Junhui Zhang} {and} \bibinfo{person}{Patrick Jaillet}.} \bibinfo{year}{2027}\natexlab{}.
\newblock \showarticletitle{Secretary problems with random number of candidates: How prior distributional information helps}.
\newblock \bibinfo{journal}{\emph{European Journal of Operational Research}} \bibinfo{volume}{337}, \bibinfo{number}{2} (\bibinfo{year}{2027}), \bibinfo{pages}{1143--1151}.
\newblock
\href{https://doi.org/10.1016/j.ejor.2026.10.023}{doi:\nolinkurl{10.1016/j.ejor.2026.10.023}}


\end{thebibliography}
\endgroup

\appendix


\section{Numerical-to-ordinal reductions}
\label{app:ordinal}

We use Gravin, Sun, and Tang~\cite[Theorem~3.1]{GravinSunTang2023}
for the two numerical-to-ordinal reductions. For an online task whose
reward depends only on the actions, labeled ranks, and arrival order,
fix distributions of ranks and arrival order sampled independently.
For every \(\eta>0\), their theorem gives a distribution over sets
of distinct integers in a finite range. Sample such a set independently
and assign its values according to the ranks. The optimal numerical
expected reward is then at most \(1+\eta\) times the optimal ordinal
expected reward. The theorem allows randomized algorithms.
Arrival times can be included in private randomness by the simulation
in Section~\ref{sec:model}.

We first apply the theorem to the baseline--spike construction,
then prove the population coupling, and finally apply the theorem
to the bounded-value forced-waiting problem.

\subsection{The baseline--spike reduction}
\label{ord:spike-proof}

\begin{proof}[Proof of Lemma~\ref{upper:ordinal-reduction}]
Fix \(n,N,\pi\) and the predictions \(1>d_2>\cdots>d_n>0\).
Consider an auxiliary ordinal task with an additional reference
item~0. It arrives first, followed by candidates~\(1,\ldots,n\)
in uniformly random order. Independently, draw \(m\) from \(\pi\)
and choose a uniform \(m\)-element spike set
\(H\subseteq\{2,\ldots,n\}\). Give candidate~1 the smallest
rank, place the baseline labels above it in the order of their
\(d_i\)'s, place item~0 above all baselines, and place the spikes
above item~0 in uniformly random rank order.

The task allows at most one selection and pays one exactly when
the largest spike is selected and candidate~1 does not precede
every spike. The reference item cannot be selected. Comparisons
with item~0 reveal each candidate's type. Baseline ranks are already
determined by their labels, candidate~1 has a known rank, and the
remaining comparisons reveal only relative spike ranks. Thus the
observations contain exactly the information in the experiment
defining \(V_n(\pi)\). Rejecting every baseline before the first spike
does not reduce the optimal payoff, since selecting one pays zero.
The optimal ordinal value of this task is therefore \(V_n(\pi)\).

Fix \(\eta>0\) and \(\Gamma>1\). Apply the cited theorem to this
task to obtain distinct integer values \(z_0,\ldots,z_n\) with
the prescribed rank distribution. Its optimal numerical success
probability is at most \((1+\eta)V_n(\pi)\).
After observing \(z_0\), a numerical policy can simulate the given
prediction algorithm on the fixed predictions
\(\hat v_1=1\), \(\hat v_i=d_i\) for \(i\ge2\), and values
\[
 v_1=1,\qquad
 v_i=
 \begin{cases}
 d_i,&z_i<z_0,\\
 \Gamma^{z_i-z_0},&z_i>z_0,
 \end{cases}
 \quad i\ge2.
\]
The simulation is online: \(z_0\) is already known, and each
\(v_i\) uses only the current \(z_i\). Simulated arrival times
have the original law for the \(n\) actual candidates.
By perfect consistency, the prediction algorithm accepts candidate~1
if it precedes every spike. Hence its event of selecting the
largest spike is precisely the simulator's success event.

Every spike is at least \(\Gamma\), and successive spike values
differ by a factor of at least \(\Gamma\). Every nonmaximum value,
including the baseline values and \(v_1=1\), is consequently at
most \(\OPT/\Gamma\). Averaging over the constructed instances
and arrivals gives
\[
 \E\!\left[\frac{\mathrm{ALG}}{\OPT}\right]
 \le \Prb(\text{the largest spike is selected})+\frac1\Gamma
 \le (1+\eta)V_n(\pi)+\frac1\Gamma
 \le V_n(\pi)+\eta+\frac1\Gamma.
\]
Choose \(\eta+1/\Gamma<\xi\). Some fixed numerical instance
has expected reward ratio no greater than this average, proving
the lemma.
\end{proof}

\subsection{Coupling the known population to uniform time}
\label{ord:coupling-proof}

\begin{proof}[Proof of Lemma~\ref{upper:coupling}]
For the lower bound $V_n(\pi)\ge F_N(\pi)$, generate $n$ independent
uniform times, sort them, and attach them to the successive arrivals
of the finite ordinal experiment. The times of all labeled candidates
are independent and uniform. Ignore baselines and run a Bayesian
optimal sentinel policy on the spikes. It has success probability
$F_N(\pi)$.

For the reverse bound, take any policy for the ordinal experiment and
let $b_m$ be its success probability with $m$ spikes. Selecting a
baseline or the sentinel after the first spike has zero payoff and
can be represented by a private decision to abandon the process.
Such a decision may be processed when the next special candidate
arrives: it sets an abandonment flag before that candidate is
considered. Thus the simulation makes actual acceptances only on
spikes, at their arrival times.

In the continuous-time game, place a special arrival---a spike or the
sentinel---at slot $\lceil nt\rceil$ if its time is $t$. When a
special candidate arrives in slot $r$, first present one virtual baseline
for every unfilled earlier slot, then present this candidate in slot $r$.
Assign ordinary identities uniformly without replacement as their
slots are presented, independently of the fixed baseline vector;
the sentinel retains label candidate~1. A virtual baseline assigned label
$i$ is presented with value $d_i$. Feed the spike relative ranks
to the finite policy and implement its spike selections. If two special candidates occupy the same slot, continue
arbitrarily after detecting that collision.

This construction is online: earlier empty slots are filled only
when the next special arrival identifies their endpoint, and virtual
zero-payoff selections merely set the abandonment flag. The sentinel's
arrival is observed in the game, so it can be presented at its own
arrival time.

Fix a count $m$ and let $E_m$ be the event that all $m+1$ special
candidates occupy distinct slots. Conditional on $E_m$, their slots are
uniformly distributed without replacement among the $n$ slots.
Together with the uniformly assigned ordinary identities and spike
ranks, this is exactly the count-$m$ ordinal experiment. The
simulation succeeds with probability $b_m$ on this event. Since
\[
 \Prb(E_m^c)\le\frac{\binom{m+1}{2}}n,
\]
its unconditional success probability for this count is at least
\(b_m-\binom{m+1}{2}/n\). Applying this comparison separately for
each \(m\) and then averaging with the original prior weights
\(\pi_m\) yields
\[
 F_N(\pi)\ge\sum_{m=1}^N\pi_m b_m-\frac{N(N+1)}{2n}.
\]
Taking the supremum over finite ordinal policies completes the proof.
\end{proof}

\subsection{The bounded-value waiting reduction}
\label{ord:waiting-proof}

For $m$ ordinary ranks and a distinguished smallest candidate, write
\[
 \overline V_m=\frac1{m+1}\sum_{j=0}^mV_{m,j},
\]
where $V_{m,j}$ is the classical rank-selection value with at least
$j$ initial rejections used in Section~\ref{upper:one-prediction}.

\begin{lemma}
\label{ord:waiting-reduction}
Fix $M>0$ and an algorithm on $m+1$ candidates that rejects every candidate
before candidate~1 whenever all values are in $(0,M)$. For every $\xi>0$
there is an instance with all values in $(0,M)$, with candidate~1 strictly
smallest, on which its expected reward ratio is at most
$\overline V_m+\xi$.
\end{lemma}

\begin{proof}
Consider an ordinal task on \(m+1\) labels in uniformly random
arrival order. Candidate~1 is smallest, and the remaining ranks
are assigned uniformly to the other labels. The task allows at
most one selection and pays one exactly when the maximum is
selected after candidate~1. Selecting candidate~1 or any earlier
arrival pays zero, so an optimal ordinal policy obeys the
forced-waiting restriction. Its value is \(\overline V_m\),
as computed in Section~\ref{upper:one-prediction}.

Fix \(\eta>0\) and \(\Gamma>1\). Apply Gravin, Sun, and
Tang~\cite[Theorem~3.1]{GravinSunTang2023} to obtain a finite
distribution of distinct integers \(z_i\in\{1,\ldots,B\}\)
on which the optimal numerical success probability is at most
\((1+\eta)\overline V_m\). Transform the values by
\[
 v_i=M\Gamma^{z_i-B-1}.
\]
All values lie in \((0,M)\), candidate~1 remains smallest,
and every nonmaximum is at most \(\OPT/\Gamma\).
Evaluating this transformation online simulates the given algorithm
on the integer-valued task. By hypothesis it rejects every candidate
before candidate~1, so selecting the maximum is precisely a success
in that task. Any arrival times are simulated privately.
Therefore, averaged over the constructed instances and arrivals,
\[
 \E\!\left[\frac{\mathrm{ALG}}{\OPT}\right]
 \le (1+\eta)\overline V_m+\frac1\Gamma
 \le \overline V_m+\eta+\frac1\Gamma.
\]
Choose \(\eta+1/\Gamma<\xi\) and take a fixed instance whose
expected reward ratio is no greater than the average.
\end{proof}

\section{Numerical evaluation of \texorpdfstring{\(S^\star\)}{S*}}
\label{app:numerical}

This appendix evaluates $S^\star$ using a feasible policy and a prior on the
number $m$ of candidates in the sentinel problem. We use the notation
of Section~\ref{aux:minimax}.

\begin{proposition}
\label{prop:certified-enclosure}
The value of the sentinel problem satisfies
\begin{equation}
 0.30607644159<S^\star<0.30607644165.
 \label{eq:certified-enclosure}
\end{equation}
\end{proposition}

The two bounds follow from the policy and prior constructed below.

\subsection{A policy valid for every count}

Use the following first twenty thresholds and set $\tau_j=\tau_\infty=0.2$ for
every $j>20$:
\[
\begin{array}{r|l@{\qquad}r|l}
j&\tau_j&j&\tau_j\\ \hline
1&0.217598004093&11&0.155874307361\\
2&0.222831013806&12&0.171419605390\\
3&0.169629111069&13&0.191695719794\\
4&0.231071469994&14&0.214106612222\\
5&0.191952134955&15&0.237192648502\\
6&0.169992418080&16&0.259299851648\\
7&0.188865873570&17&0.275940965566\\
8&0.212903804097&18&0.150041349591\\
9&0.200842443307&19&0.150127445785\\
10&0.152645158485&20&0.150010234658
\end{array}
\]
Write $\mathcal H_j=\sum_{i=1}^j1/i$ and $\mathcal H_0=0$.
For the policy using cutoff $\tau_\infty$ at every arrival, condition on the number
$\ell$ of candidates before $\tau_\infty$. Its success probability is
\begin{align*}
 B_m={}&\frac{(1-\tau_\infty)^{m+1}}{m+1}\\
 &+\sum_{\ell=1}^m\binom{m}{\ell}\tau_\infty^\ell(1-\tau_\infty)^{m-\ell}
 \left(1-\frac{\tau_\infty}{\ell+1}\right)\frac\ell m
 (\mathcal H_{m-1}-\mathcal H_{\ell-1}).
\end{align*}
For $\ell\ge1$, the conditional expected first arrival time is
$\tau_\infty/(\ell+1)$, giving the displayed sentinel-survival factor. If $\ell=0$,
the first candidate is accepted and the first term follows by integration.

Modify the thresholds in order of their arrival indices. At step $j$, the prefix
function $s_{j-1}$ incorporates all earlier modifications and every later
threshold is still $\tau_\infty$. For $\tau_j\ge \tau_\infty$, the change in success probability
when the total number of candidates is $m\ge j$ is
\[
 \Delta_j=\frac{(m-1)!}{(m-j)!}
 (\mathcal H_{m-1}-\mathcal H_{j-1}-1)
 \int_{\tau_\infty}^{\tau_j}s_{j-1}(t)(1-t)^{m-j}\dd t.
\]
For $\tau_j<\tau_\infty$, it is
\begin{align*}
 \Delta_j={}&\frac{(m-1)!}{j(m-j)!}
 \sum_{s=0}^{m-j}\binom{m-j}s(1-\tau_\infty)^{m-j-s}\\
 &\quad\cdot
 [j-(j+s)(\mathcal H_{m-1}-\mathcal H_{j+s-1})]
 \int_{\tau_j}^{\tau_\infty}s_{j-1}(t)(\tau_\infty-t)^s\dd t.
\end{align*}
To obtain the second expression, condition on a record of index $j$ at
$t<\tau_\infty$. The number observed by $\tau_\infty$ is
$j+\operatorname{Bin}(m-j,(\tau_\infty-t)/(1-t))$. Accepting immediately succeeds
with probability $j/m$. Waiting for a record after $\tau_\infty$ succeeds with
probability
$\E[(j+s)(\mathcal H_{m-1}-\mathcal H_{j+s-1})/m]$.
Multiply their difference by the arrival density and the record probability
$1/j$. The first expression follows from the same comparison without the
additional binomial count. Telescoping gives
\[
 p_m=B_m+\sum_{j\le\min(m,20)}\Delta_j.
\]

Each $s_{j-1}$ is a rational polynomial on each of finitely many intervals.
Integrating these polynomials at rational endpoints gives exact rational values.
Evaluating these expressions for \(1\le m\le400\) gives
\[
 \min_{1\le m\le400}p_m=p_1
 =\frac{(1-\tau_1)^2}{2}>0.30607644159.
\]

To cover all larger counts, let
$\eta=\min(\tau_\infty,\tau_1,\ldots,\tau_{20})=0.150010234658$.
Couple this policy to the common-cutoff policy. If the twentieth candidate
arrives before $\eta$, both reject the first twenty candidates and agree thereafter.
Consequently
\[
 p_m\ge B_m-\Prb\{\operatorname{Bin}(m,\eta)\le19\}.
\]
Without the sentinel, the common-cutoff success probability is
\[
 \tau_\infty\log(1/\tau_\infty)+\int_{\tau_\infty}^1(1-\tau_\infty/t)(1-t)^{m-1}\dd t
 \ge \tau_\infty\log(1/\tau_\infty).
\]
Adding the sentinel loses at most $1/(m+1)$, its probability of arriving
first. The displayed binomial lower-tail probability decreases with $m$.
Set $y=(1-\tau_\infty)/(1+\tau_\infty)$. The rational logarithm bound
\[
 \log(1/\tau_\infty)>2\sum_{j=0}^{39}\frac{y^{2j+1}}{2j+1}
\]
therefore yields, simultaneously for every $m\ge401$,
\[
 p_m\ge
 2\tau_\infty\sum_{j=0}^{39}\frac{y^{2j+1}}{2j+1}-\frac1{402}
 -\sum_{j=0}^{19}\binom{401}j \eta^j(1-\eta)^{401-j}
 >0.3194000202.
\]
The finitely many smaller counts and this uniform tail estimate both have
strictly positive margins. Thus $S^\star>0.30607644159$.

\subsection{A prior and a Bellman residual bound}

Fix a prior $\pi\in\Delta_N$ and a threshold policy with rational
thresholds $\gamma_j$. In remaining time $x=1-t$, its acceptance
indicator is $\chi_j(x)=\ind\{x\le1-\gamma_j\}$. The normalized
continuation values of this policy satisfy
\[
 V_N\equiv0,\qquad
 V_j(x)=\int_0^x\left[
  \chi_{j+1}(y)A_{j+1}(y)
  +(j+1-\chi_{j+1}(y))V_{j+1}(y)\right]\dd y
 \quad(j<N).
\]
These functions are continuous and piecewise polynomial, and their
differential recurrences hold almost everywhere. The policy's
success probability is
\[
 F_{\mathrm{pol}}=\int_0^1x[\chi_1A_1+(1-\chi_1)V_1]\dd x.
\]
Define the nonnegative Bellman residual
\[
 R_j(x)=\max\{A_j(x),V_j(x)\}
 -\chi_j(x)A_j(x)-(1-\chi_j(x))V_j(x).
\]
Then
\begin{equation}
 F_N(\pi)\le F_{\mathrm{pol}}
 +\sum_{j=1}^N\int_0^1(1-x)^{j-1}R_j(x)\dd x.
 \label{eq:bellman-upper-certificate-detail}
\end{equation}
To see how local residuals bound the total loss, let \(\mathcal R^\star\)
be the random set of record decisions \((j,t)\) reached by an optimal
policy under the prior \(\pi\). The ordered-prefix likelihood is
\[
 Z_j(x)=\sum_{m=j}^N\pi_m\frac{m!}{(m-j)!}x^{m-j}.
\]
At such a decision, the factor \(j!/Z_j(1-t)\) converts
\(A_j\) and \(V_j\) to conditional success probabilities. The gain from
changing the specified action, while using its continuation value,
is therefore at most \(j!R_j(1-t)/Z_j(1-t)\). Telescoping these
conditional values along the optimal execution gives
\[
 F_N(\pi)-F_{\mathrm{pol}}
 \le
 \E\left[\sum_{(j,t)\in\mathcal R^\star}
       \frac{j!}{Z_j(1-t)}R_j(1-t)\right].
\]
The residuals are nonnegative, so dropping the restrictions that
the sentinel has not caused failure and no earlier candidate was
accepted only increases this expectation. At an ordered prefix
ending at \(t\), the record probability is \(1/j\), and the
earlier times occupy a simplex of volume \(t^{j-1}/(j-1)!\).
Multiplying by the prefix density therefore bounds the expectation
by
\[
 \sum_{j=1}^N\int_0^1
 \frac{j!R_j(1-t)}{Z_j(1-t)}
 \frac{Z_j(1-t)}j\frac{t^{j-1}}{(j-1)!}\dd t
 =\sum_{j=1}^N\int_0^1(1-x)^{j-1}R_j(x)\dd x,
\]
which proves \eqref{eq:bellman-upper-certificate-detail}.

Take $N=48$ and use the prior with denominator $10^{12}$ and nonzero masses
\[
\begin{array}{r|r@{\qquad}r|r}
m&10^{12}\pi_m&m&10^{12}\pi_m\\ \hline
1&251305556587&12&89340957371\\
4&547344686593&24&9809208699\\
5&16525720052&25&1977965038\\
11&83638495674&48&57409986
\end{array}
\]
Set $\gamma_j=0$ for $18\le j\le48$, so the policy accepts every
record after the seventeenth arrival. Its first seventeen thresholds are
\[
\begin{array}{r|l@{\qquad}r|l}
j&\gamma_j&j&\gamma_j\\ \hline
1&0.217598004246&10&0.152607557169\\
2&0.222831088049&11&0.155861896361\\
3&0.169628902871&12&0.171286304012\\
4&0.231072109662&13&0.191522450397\\
5&0.191952058240&14&0.214055404374\\
6&0.169991665410&15&0.237313955797\\
7&0.188866382564&16&0.259371670668\\
8&0.212904864100&17&0.275061120255\\
9&0.200856160215&&
\end{array}
\]
Writing $r_j=(1-2\chi_j)(A_j-V_j)$ gives $R_j=(r_j)_+$.
Between consecutive policy breakpoints, this signed residual multiplied by
$(1-x)^{j-1}$ is a rational polynomial. In the Bernstein basis, its values
lie between its smallest and largest coefficients. If all coefficients
are nonpositive, its positive-part integral is zero; if all are
nonnegative, the integral is the interval length times their average.
Otherwise, exact midpoint subdivision by the de Casteljau recursion gives
smaller intervals. An unresolved interval contributes at most its length
times the positive part of its largest Bernstein coefficient. Every step
is therefore a rigorous rational upper bound.

These calculations give
\[
 F_{\mathrm{pol}}<0.306076441649,\qquad
 \sum_{j=1}^N\int_0^1(1-x)^{j-1}R_j(x)\dd x<3\times10^{-22}.
\]
Their sum is below $0.30607644165$. Together with the policy lower bound,
this proves the enclosure
\eqref{eq:certified-enclosure}.

\section{Uniqueness and construction of the sentinel thresholds}
\label{app:sentinel-iteration}

We prove that the optimal threshold sequence in
Theorem~\ref{thm:spike-value} is unique and give an iteration converging
to it. Each step computes a Bayesian optimal policy and increases
the relative weights of candidate counts on which that policy has
smaller success probability, using the multiplicative-weight method
of Freund and Schapire~\cite{FreundSchapire1999}. Uniqueness allows
us to turn convergence of the success guarantees into convergence
of the thresholds themselves.

\subsection{The iteration}

Let \(\mathcal T=[0,1]^{\mathbb N}\). For a probability distribution
\(\pi=(\pi_m)_{m\ge1}\) on the candidate count, write
\[
 F(\pi)=\max_{\boldsymbol\tau\in\mathcal T}
             \sum_{m\ge1}\pi_m p_m(\boldsymbol\tau).
\]
Each \(p_m\) is continuous, and the series converges uniformly on the
compact space \(\mathcal T\), so its maximum is attained.
Truncating the prior and applying Lemma~\ref{aux:bayes} shows
that \(F(\pi)\) is also the Bayesian optimum over all online policies.

The same acceptance and continuation recurrences apply:
\begin{align}
 A_j(x)&=\sum_{m\ge j}\pi_m\binom{m-1}{j-1}x^{m-j},\notag\\
 C_j(x)&=\int_0^x\left[
       \max\{A_{j+1}(y),C_{j+1}(y)\}+jC_{j+1}(y)
                         \right]\dd y.
 \label{eq:iteration-bayes}
\end{align}
Here \(C_j\) is the increasing limit of the continuation functions
for the truncated subprobabilities \((\pi_1,\ldots,\pi_N,0,\ldots)\).
Equivalently, it is the likelihood-normalized optimal continuation
value. All these functions are finite for \(0<x<1\).
For a prior with \(\pi_m>0\) for every \(m\), define its Bayesian
thresholds by
\[
 \tau_j(\pi)=\inf\{t\in(0,1):A_j(1-t)\ge C_j(1-t)\},
 \qquad \inf\varnothing=1.
\]
The threshold argument in Lemma~\ref{aux:bayes} extends by truncation;
its strict form is proved below. The Bayesian value is
\[
 F(\pi)=\int_0^1x\max\{A_1(x),C_1(x)\}\dd x.
\]

Initialize the weights and step sizes as
\[
 \pi_m^{(1)}=\frac1{m(m+1)},\qquad \eta_s=\frac1{\sqrt s}.
\]
For \(s=1,2,\ldots\), compute
\[
 \boldsymbol\tau^{(s)}=\boldsymbol\tau(\pi^{(s)}),\qquad
 p_m^{(s)}=p_m(\boldsymbol\tau^{(s)}),
\]
using \eqref{eq:iteration-bayes} and \eqref{eq:spike-Pk}, and update
\begin{equation}
 \pi_m^{(s+1)}=
 \frac{\pi_m^{(s)}\exp(-\eta_s p_m^{(s)})}
      {\sum_{\ell\ge1}\pi_\ell^{(s)}\exp(-\eta_s p_\ell^{(s)})}.
 \label{eq:sentinel-weight-update}
\end{equation}
The initial weights sum to one, and every subsequent prior is a
probability distribution with all coordinates positive. Set
\[
 W_K=\sum_{s=1}^K\eta_s,\qquad
 \overline\tau_j^{(K)}=
       \frac1{W_K}\sum_{s=1}^K\eta_s\tau_j^{(s)}.
\]
Neither \(S^\star\) nor a least-favorable prior is needed to initialize
this construction.

\begin{theorem}
\label{thm:sentinel-iteration}
The optimal sentinel threshold sequence is unique, and the iteration
above satisfies
\[
 \lim_{K\to\infty}\overline\tau_j^{(K)}=\tau_j^\star
 \qquad\text{for every }j\ge1.
\]
\end{theorem}

\subsection{Uniqueness of the optimal thresholds}

By \eqref{eq:spike-finite-minimax} and Theorem~\ref{thm:spike-value},
\(\inf_\pi F(\pi)=S^\star\), where \(\pi\) ranges over probability
distributions on the positive integers. A distribution attaining this
infimum is called least favorable.

\begin{lemma}
\label{lem:sentinel-least-favorable}
A least-favorable distribution exists, and every such distribution
has unbounded support.
For every such distribution, its Bayesian optimal threshold sequence
is unique and is also the unique optimal sentinel threshold sequence.
Moreover,
\begin{equation}
 \tau_1^\star=1-\sqrt{2S^\star}.
 \label{eq:sentinel-first-threshold}
\end{equation}
\end{lemma}

\begin{proof}
\emph{Existence.}
Take priors \(\pi^{(q)}\) with \(F(\pi^{(q)})\to S^\star\), and
pass to a subsequence converging coordinatewise to a subprobability
\(\pi\) of total mass \(\alpha\le1\). Extend \(F\) to
subprobabilities by the same formula. We show that no mass is lost.
The reason is that, for large candidate counts, the sentinel is
unlikely to arrive first and the classical cutoff rule approaches
success probability \(1/e>S^\star\). Probability mass escaping to
increasingly large counts would therefore increase the Bayesian
value. The following policy makes this comparison while preserving
the value on bounded counts.

Fix \(M\), \(0<\delta<1/e\), and a sentinel policy \(\mathcal A\).
Construct \(\mathcal B\) as follows. Reject all candidates before
\(\delta\), while simulating \(\mathcal A\). At time \(\delta\),
if more than \(M\) candidates have arrived, use the classical cutoff
\(1/e\) on the original clock. Otherwise follow \(\mathcal A\),
making no selection if its simulation has already accepted a candidate.
For \(m\le M\), this loses at most \(m\delta\) relative to
\(\mathcal A\). As \(m\to\infty\), the first branch is used with
probability tending to one, and the sentinel arrives first with
probability \(1/(m+1)\). Hence \(p_m(\mathcal B)\to1/e\).
Coordinatewise convergence therefore gives
\[
 S^\star\ge
 \lim_{q\to\infty}\sum_m\pi_m^{(q)}p_m(\mathcal B)
 =\sum_m\pi_m p_m(\mathcal B)+\frac{1-\alpha}{e}.
\]
Choose \(\mathcal A\) optimal for the restriction \(\pi_{\le M}\),
then let \(\delta\downarrow0\) and \(M\to\infty\). Since
\(F\) is 1-Lipschitz in the \(\ell^1\) norm, this yields
\[
 S^\star\ge F(\pi)+\frac{1-\alpha}{e}
          \ge\alpha S^\star+\frac{1-\alpha}{e}.
\]
The inequality \(S^\star\le1/3<1/e\) follows by considering exactly
two candidates. Thus \(\alpha=1\), the priors converge in
\(\ell^1\), and their limit is least favorable.

\emph{Unbounded support.}
Let \(\pi\) be least favorable and let \(\boldsymbol\tau^\star\)
be an optimal sentinel policy from Theorem~\ref{thm:spike-value}.
It is also Bayesian optimal for \(\pi\). Suppose the largest count
in the support of \(\pi\) is \(M\), and put
\(b=\lfloor M/2\rfloor\). At a record of index \(j>b\),
accepting succeeds with conditional probability at least \(j/M>1/2\),
whereas rejecting succeeds with probability at most \(1-j/M<1/2\).
Thus every Bayesian optimal policy accepts these records whenever reached.
The same decisions hold almost surely through the first \(M\) arrivals
when the actual count is any \(n>M\): these histories are absolutely
continuous with respect to the histories for count \(M\).

Success for count \(n\) either selects a maximum among the first
\(M\) arrivals, an event of probability \(M/n\), or survives them.
Survival requires no record at positions \(b+1,\ldots,M\), an event
of probability \(b/M\). This event depends only on the relative order
of the prefix, independently of its set of absolute ranks and the
arrival times. Conditional on this event, the prefix's absolute ranks
and the future ranks therefore have their usual joint distribution.
Even if \(n\) is revealed and the sentinel is removed, the remaining
optimization is a classical known-count continuation problem after
rejecting the first \(M\) candidates. Its success probability is at
most the classical optimum \(V_n\). Consequently,
\[
 p_n(\boldsymbol\tau^\star)\le\frac Mn+\frac bM V_n,
 \qquad
 \limsup_{n\to\infty}p_n(\boldsymbol\tau^\star)\le\frac1{2e}.
\]
Here \(V_n\to1/e\) is the classical secretary
bound~\cite{GilbertMosteller1966}. This contradicts
\(p_n(\boldsymbol\tau^\star)\ge S^\star>1/(2e)\), where the last
inequality follows from Proposition~\ref{prop:certified-enclosure}.

\emph{Strict threshold structure.}
For any prior with unbounded support, let
\(\mathcal Q_j=C_j/A_j\). Truncation and Lemma~\ref{aux:bayes}
show that \(\mathcal Q_j\) is nondecreasing in \(x\). As in that lemma,
\[
 A_j'=jA_{j+1},\qquad
 C_j'=A_j'\Phi_j(\mathcal Q_{j+1}),\qquad
 \Phi_j(q)=q+\frac{\max\{1,q\}}j.
\]
Fix \(j\) and choose \(k\ge j\) with \(\pi_k>0\).
Unbounded support gives \(A_k'(x)>0\) for \(0<x<1\).
The ratio \(\mathcal Q_k\) is a weighted running average of
\(\Phi_k(\mathcal Q_{k+1})\ge1/k\), together with a positive mass
\(\pi_k\) at zero. It is strictly below its current integrand, so
\(\mathcal Q_k'>0\). If \(\mathcal Q_{i+1}\) is strictly increasing,
the same running-average identity gives \(\mathcal Q_i'>0\), even
when \(\pi_i=0\). Induction down to \(j\) proves strict increase
for every index. Thus the optimal action at a record is unique except
at one possible threshold time. At a nonrecord the continuation value
is positive, so rejection is uniquely optimal.

It follows that all Bayesian optimal policies agree almost surely on
reachable histories. For an optimal sentinel threshold policy,
\(0<\tau_1^\star<1\): a zero first threshold gives success
\(1/(m+1)\), and a first threshold of one gives zero success for
\(m=1\). Every later record index is reachable at any positive time:
the first candidate may arrive before \(\tau_1^\star\), followed
by nonrecords until the specified index. Since the prior has unbounded
support, each such history has positive density. Every threshold is
therefore uniquely determined. All optimal sentinel policies are
Bayesian optimal for \(\pi\), so their threshold sequences coincide.

Finally, \(\pi_1>0\). Otherwise, at the first arrival, rejecting and
accepting the next record succeeds with probability
\(\mathcal H_{m-1}/m\), where
\(\mathcal H_q=\sum_{i=1}^q1/i\). This is at least \(1/m\) for
\(m\ge2\), and strictly larger for \(m\ge3\). Unbounded support
would then make rejection strictly optimal at every first arrival,
contrary to \(\tau_1^\star<1\). Since
\(p_m(\boldsymbol\tau^\star)\ge S^\star\) and
\(\sum_m\pi_m p_m(\boldsymbol\tau^\star)=S^\star\), we obtain
\(p_1(\boldsymbol\tau^\star)=S^\star\). The identity
\(p_1=(1-\tau_1^\star)^2/2\) proves
\eqref{eq:sentinel-first-threshold}.
\end{proof}

\subsection{Convergence}

\begin{proof}[Proof of Theorem~\ref{thm:sentinel-iteration}]
Uniqueness follows from Lemma~\ref{lem:sentinel-least-favorable}.
We first bound the average success probability of the iterates.
Write \(\rho_m=1/[m(m+1)]\) and define
\[
 w_m^{(K+1)}=\rho_m
      \exp\left(-\sum_{s=1}^K\eta_s p_m^{(s)}\right),
 \qquad Z_K=\sum_m w_m^{(K+1)},\qquad Z_0=1.
\]
The update \eqref{eq:sentinel-weight-update} gives
\(\pi_m^{(s)}=w_m^{(s)}/Z_{s-1}\). Using
\(e^{-\eta y}\le1-\eta y+\eta^2/2\) for
\(0\le y\le1\), \(0<\eta\le1\), we have
\[
 \log\frac{Z_s}{Z_{s-1}}
 \le-\eta_s\sum_m\pi_m^{(s)}p_m^{(s)}+\frac{\eta_s^2}{2}
 =-\eta_s F(\pi^{(s)})+\frac{\eta_s^2}{2}.
\]
On the other hand, \(Z_K\ge w_m^{(K+1)}\) for every fixed \(m\).
Combining these inequalities and using \(F(\pi^{(s)})\ge S^\star\)
gives
\begin{equation}
 \overline p_m^{(K)}
 :=\frac1{W_K}\sum_{s=1}^K\eta_s p_m^{(s)}
 \ge S^\star-
 \frac{\log(m(m+1))+\tfrac12\sum_{s=1}^K1/s}{W_K}.
 \label{eq:sentinel-iteration-regret}
\end{equation}
For every fixed \(m\), the error tends to zero because
\(W_K=\Theta(\sqrt K)\). These are the success probabilities of
the randomized policy that chooses iterate \(s\) with probability
\(\eta_s/W_K\).

To deduce convergence of the thresholds themselves, fix a
least-favorable prior \(\pi^\star\), and define the Bayesian gap
\[
 g(\boldsymbol\tau)
 =S^\star-\sum_{m\ge1}\pi_m^\star p_m(\boldsymbol\tau).
\]
It is continuous and nonnegative on the compact space \(\mathcal T\),
and Lemma~\ref{lem:sentinel-least-favorable} gives
\(g(\boldsymbol\tau)=0\) exactly when
\(\boldsymbol\tau=\boldsymbol\tau^\star\).
By \eqref{eq:sentinel-iteration-regret} and Fatou's lemma,
\(\liminf_K\sum_m\pi_m^\star\overline p_m^{(K)}\ge S^\star\).
The reverse bound holds for every \(K\) by Bayesian optimality.
Hence
\[
 \frac1{W_K}\sum_{s=1}^K\eta_s g(\boldsymbol\tau^{(s)})
 =S^\star-\sum_m\pi_m^\star\overline p_m^{(K)}\longrightarrow0.
\]
Fix \(j\) and \(\epsilon>0\). On the compact set
\(\{\boldsymbol\tau:|\tau_j-\tau_j^\star|\ge\epsilon\}\),
the function \(g\) has a positive minimum \(d_{j,\epsilon}\),
unless that set is empty. Therefore
\[
 \left|\overline\tau_j^{(K)}-\tau_j^\star\right|
 \le\frac1{W_K}\sum_{s=1}^K\eta_s
                  |\tau_j^{(s)}-\tau_j^\star|
 \le\epsilon+
 \frac{\sum_{s=1}^K\eta_s g(\boldsymbol\tau^{(s)})}
      {W_Kd_{j,\epsilon}}.
\]
Letting \(K\to\infty\) and then \(\epsilon\downarrow0\) proves
the claimed coordinatewise convergence.
\end{proof}

\section{The second predicted value without its identity}
\label{app:unknown-second}

Suppose the input identifies candidate~1 and supplies its prediction
\(\hat v_1\) and the second-largest
predicted value \(\hat v_{(2)}\in(0,\hat v_1)\), but not the label attaining it.
Here only candidate~1 is identified by prediction rank; the other labels
are arbitrary.

A small observed value cannot contradict an unassigned second
prediction while another unseen label might still realize it.
A designated candidate makes the lower prediction bound testable at
that candidate's arrival.

Compatible prediction vectors satisfy
\[
 \max_{i\ne 1}\hat v_i=\hat v_{(2)}.
\]
For \(V=\max_{i\ne 1}v_i\), their minimum completion error is
\begin{equation}
 \eps_{\mathrm{unknown}}
 =\max\left\{\left|1-\frac{\hat v_1}{v_1}\right|,
              \left|1-\frac{\hat v_{(2)}}V\right|\right\}.
 \label{eq:unknown-second-error}
\end{equation}
If \(V\ge \hat v_{(2)}\), the largest true value outside candidate~1 forces error at
least \(1-\hat v_{(2)}/V\); if \(V<\hat v_{(2)}\), a label with prediction \(\hat v_{(2)}\)
forces error at least \(\hat v_{(2)}/V-1\). Both bounds are attained by
setting \(\hat v_i=(\hat v_{(2)}/V)v_i\) for all \(i\ne 1\).

\begin{theorem}
\label{thm:unknown-second}
In this model, the optimal robustness of perfectly consistent algorithms is
\(W^\star=(1+e^{-2})/4\). An algorithm achieves
\[
 \frac{\E[\mathrm{ALG}]}{\OPT}
 \ge\max\left\{W^\star,
        \frac{1-\eps_{\mathrm{unknown}}}{1+\eps_{\mathrm{unknown}}}\right\}.
\]
\end{theorem}
\begin{proof}
For achievability, ignore \(\hat v_{(2)}\).
Algorithm~\ref{alg:one-prediction} is perfectly consistent and
selects the best candidate with probability at least \(W^\star\),
by Theorem~\ref{thm:one-prediction}.
For the smooth guarantee, use the single-prediction algorithm
of Appendix~\ref{app:smooth-single}.
Equations~\eqref{eq:one-error} and~\eqref{eq:unknown-second-error},
together with \(\hat v_{(2)}<\hat v_1\), give
\(\eps_1\le\eps_{\mathrm{unknown}}\).

For the upper bound, fix \(\hat v_1>\hat v_{(2)}>0\) and an input size \(n\).
Consider any fixed instance whose true values all lie in \((0,\hat v_{(2)})\).
At an arrival other than candidate~1, suppose candidate~1 and at least
one other candidate remain unseen. The observed labeled prefix has a zero-error
completion with the same supplied information: give that unseen label
value \(\hat v_{(2)}\), give candidate~1 value \(\hat v_1\), and give the remaining
unseen labels values below \(\hat v_{(2)}\). The completion has candidate~1 as its
unique optimum, so perfect consistency forces rejection of the current
candidate. For each fixed prefix order, the completion preserves its
conditional arrival-time distribution. These rejections consequently
hold almost surely over clocks and internal randomness, as in the
single-prediction upper bound.

A selection before candidate~1 is therefore possible only when every
other candidate has arrived. This requires
candidate~1 to be last in the entire order, an event of probability
\(1/n\). Modify the algorithm to reject all candidates before
candidate~1, following its original choices otherwise and completing its
behavior arbitrarily if a prohibited selection was attempted.
The original and modified executions agree outside that event, so
their expected ratios differ in the original algorithm's favor by
at most \(1/n\).

Apply Lemma~\ref{ord:waiting-reduction} to the modified rule, with
all its initial numerical information fixed and values restricted to
\((0,\hat v_{(2)})\). For every \(\xi>0\), it gives an instance on which
the original algorithm's ratio is at most
\[
 \overline V_{n-1}+\frac1n+\xi,
\]
where \(\overline V_{n-1}\) is the finite waiting value from
Section~\ref{upper:one-prediction}. Letting \(\xi\) tend to zero and
\(n\) tend to infinity gives \(W^\star\), by
Section~\ref{upper:one-prediction}.
\end{proof}

\section{A smooth guarantee using two predictions}
\label{app:smooth-multiple}
\label{smooth:sec:multiple-predictions}

We prove Theorem~\ref{thm:smooth} for every \(k\ge2\).
The algorithm retains the three states from Section~\ref{sec:algorithm},
but checks intervals around the retained predictions. Recovery
also changes: after candidate~1 arrives, it may accept any record
above the second lower endpoint. This rule uses the value guarantee
of an upper set of candidates in place of the exact-prediction
argument that a good candidate~2 is optimal. As in the main text,
we prove a stopping-time bound and then analyze inputs without
large candidates, now bounding expected reward.

\subsection{Algorithm}
\label{smooth:sec:algorithm}
\label{smooth:sec:prediction-intervals}

The algorithm uses only \(\hat v_1\) and \(\hat v_2\), the two largest
supplied predictions.
Set \(r=S^\star\), \(\theta=\frac{1-r}{1+r}\), and
\begin{equation}
 L_j=\frac{\hat v_j}{1+\theta},\qquad
 U_j=\frac{\hat v_j}{1-\theta},\qquad j=1,2.
 \label{smooth:eq:prediction-intervals}
\end{equation}
Thus \(L_j=rU_j\) for \(j=1,2\), and \(L_2\le L_1\).
A candidate is \emph{good} if its value belongs to the interval in
Table~\ref{smooth:tab:prediction-classes}, and \emph{bad} otherwise.
We call candidate~1 \emph{normal}
when \(L_1\le v_1\le U_1\), and \emph{low} when \(v_1<L_1\).
A candidate is \emph{large} if its value exceeds \(U_1\).

\begin{table}[ht]
\centering
\renewcommand{\arraystretch}{1.2}
\begin{tabular}{@{}lc@{}}
\toprule
Candidate & Good values \\
\midrule
1 & \([L_1,U_1]\) \\
2 & \([L_2,U_2]\) \\
Every other candidate & \((0,U_2]\) \\
\bottomrule
\end{tabular}
\caption{The prediction intervals used to detect an error.}
\label{smooth:tab:prediction-classes}
\end{table}

The upper endpoint \(U_2\) lets any candidate other than candidate~1
reveal an error, including one whose prediction is not retained. The lower endpoint \(L_2\)
will permit early selection after candidate~1 arrives. Either
\(v_2\ge L_2\), or candidate~2's arrival reveals an error.

Use the time cutoff
\begin{equation}
 c=\sqrt2-1.
 \label{smooth:eq:common-cutoff}
\end{equation}
The algorithm has three states: \textsc{Wait}, \textsc{Recovery}, and
\textsc{Large}. It starts in \textsc{Wait}. At every arrival, a value
above \(U_1\) takes priority and switches the algorithm permanently to
\textsc{Large}.

\paragraph{\normalfont\scshape Wait.}
Reject good candidates other than candidate~1, and accept candidate~1 if it is normal.
A bad candidate of value at most \(U_1\) enters \textsc{Recovery}
and is processed there at its arrival time.

\paragraph{\normalfont\scshape Recovery.}
Accept precisely when
\begin{equation}
 i\text{ is a record},\qquad
 t\ge c\quad\text{or}\quad(T_1<t\text{ and }v_i\ge L_2).
 \label{smooth:eq:recovery-rule}
\end{equation}
Thus every record is eligible from \(c\) onward. Before \(c\),
the algorithm waits for candidate~1, then accepts a record of value at
least \(L_2\). Candidate~1 itself is eligible only at
or after \(c\). After candidate~1 arrives with a normal value, every subsequent record
already exceeds \(L_1\ge L_2\).

\paragraph{\normalfont\scshape Large.}
Reject all candidates of value at most \(U_1\). Apply the fixed sentinel
threshold sequence \(\boldsymbol{\tau}^\star\) from
Theorem~\ref{thm:spike-value} to the large arrivals: accept the
\(q\)th large candidate if it is a record and
\(t\ge\tau_q^\star\). The count includes the arrival that enters
\textsc{Large}, and times stay in the original interval \([0,1]\).

\begin{algorithm}[t]
\caption{The interval algorithm using two predictions}
\label{smooth:alg:unified}
\small
\begin{algorithmic}[1]
\Require \(n\), predictions \(\hat v_1\ge\cdots\ge\hat v_k\) with \(k\ge2\), and sentinel thresholds \(\boldsymbol{\tau}^\star\).
\Ensure The selected candidate, or \(\perp\) if none is selected.
\State Set \(L_1,U_1,L_2,U_2,r\) as in Section~\ref{smooth:sec:prediction-intervals}.
\State Set \(c\gets\sqrt2-1\).
\State \(\mathrm{state}\gets\text{\textsc{Wait}}\), \(\mathit{seen}_1\gets\mathrm{false}\), \(q\gets0\).
\For{each arrival \((i,v_i,t)\)}
  \State \(\mathit{record}\gets\) whether \(i\) is larger than every previous arrival.
  \If{\(v_i>U_1\)}
    \State \(\mathrm{state}\gets\text{\textsc{Large}}\).
  \ElsIf{\(\mathrm{state}=\text{\textsc{Wait}}\) and \(i\) is bad}
    \State \(\mathrm{state}\gets\text{\textsc{Recovery}}\).
  \EndIf
  \If{\(\mathrm{state}=\text{\textsc{Wait}}\)}
    \If{\(i=1\)}
      \State Accept \(i\); \Return \(i\).
    \EndIf
  \ElsIf{\(\mathrm{state}=\text{\textsc{Recovery}}\)}
    \If{\(\mathit{record}\) and \((t\ge c\text{ or }(\mathit{seen}_1\text{ and }v_i\ge L_2))\)}
      \State Accept \(i\); \Return \(i\).
    \EndIf
  \ElsIf{\(\mathrm{state}=\text{\textsc{Large}}\)}
    \If{\(v_i>U_1\)}
      \State \(q\gets q+1\).
      \If{\(\mathit{record}\) and \(t\ge\tau_q^\star\)}
        \State Accept \(i\); \Return \(i\).
      \EndIf
    \EndIf
  \EndIf
  \If{\(i=1\)}
    \State \(\mathit{seen}_1\gets\mathrm{true}\).
  \EndIf
  \State Reject \(i\).
\EndFor
\State \Return \(\perp\).
\end{algorithmic}
\end{algorithm}

\paragraph{Competitive guarantee.}
We use two properties of the ordinary rules in \textsc{Wait} and
\textsc{Recovery}. For any instance, let
\(I_0=\{i:v_i\le U_1\}\) and run the ordinary rules on these candidates
at their original arrival times, retaining the original predictions,
parameters, input size, and initial state. Let \(D\) be the acceptance
time of this execution, with \(D=\infty\) if it accepts nothing.

\begin{lemma}
\label{smooth:lem:stopping-time}
For the ordinary execution on \(I_0\) defined above,
\begin{equation}
 \Prb(D\le t)\le t,\qquad 0\le t\le1.
 \label{smooth:eq:availability}
\end{equation}
\end{lemma}

\begin{lemma}
\label{smooth:lem:ordinary-reward}
If \(\OPT\le U_1\), Algorithm~\ref{smooth:alg:unified} satisfies
\(\E[\mathrm{ALG}]\ge r\OPT\).
\end{lemma}

We prove these lemmas in Sections~\ref{smooth:sec:availability}
and~\ref{smooth:sec:ordinary-reward}, respectively. They imply the following
guarantee.

\begin{theorem}
\label{smooth:thm:competitive}
For \(k\ge2\), Algorithm~\ref{smooth:alg:unified} satisfies
\begin{equation}
 \frac{\E[\mathrm{ALG}]}{\OPT}
 \ge\max\left\{\frac{1-\eps_2}{1+\eps_2},S^\star\right\}.
 \label{smooth:eq:smooth-from-robust}
\end{equation}
\end{theorem}
\begin{proof}
We first prove \(\E[\mathrm{ALG}]\ge r\OPT\) for \(r=S^\star\).
If \(\OPT\le U_1\), this
follows from Lemma~\ref{smooth:lem:ordinary-reward}. If \(\OPT>U_1\),
Lemma~\ref{smooth:lem:stopping-time} gives \(\Prb(D\le t)\le t\)
for the ordinary execution on \(I_0=\{i:v_i\le U_1\}\).
The coupling in the proof of Theorem~\ref{thm:competitive}, now
with large values defined by \(v_i>U_1\), therefore gives
\(\E[\mathrm{ALG}]\ge S^\star\OPT\).

For the error-dependent term, let \(\eps_2\) be the error after retaining
the two largest supplied predictions. If \(\eps_2\le\theta\), every
candidate is good and candidate~1 is normal. The algorithm stays in
\textsc{Wait} and accepts candidate~1, so
Proposition~\ref{prop:prediction-truncation} gives
\[
 \frac{v_1}{\OPT}
 \ge\frac{1-\eps_2}{1+\eps_2}
 \ge\frac{1-\eps_k}{1+\eps_k}.
\]

If \(\eps_2>\theta\), then
\[
  \frac{1-\eps_2}{1+\eps_2}
  <\frac{1-\theta}{1+\theta}=r,
\]
so the constant guarantee implies the desired bound.
\end{proof}

This proves Theorem~\ref{thm:smooth} for \(k\ge2\).

\subsection{Stopping time}
\label{smooth:sec:availability}
\label{smooth:sec:analysis}
\label{smooth:sec:reduction}

Before \(c\), any acceptance requires candidate~1 to have arrived.
For later times, we first establish conditional survival bounds
that will also be used in the expected-reward analysis.

When \(1\in I_0\), define the following comparison process on
\(I_0\), marking candidate~1 good even if \(v_1<L_1\):
\begin{enumerate}
 \item Before the first bad candidate other than candidate~1 arrives,
 accept candidate~1 and reject every other good candidate.
 \item Starting with that first bad arrival, accept a candidate
 exactly when it is a record and either its arrival time is at
 least \(c\) or candidate~1 arrived earlier.
\end{enumerate}
All other candidates retain their original good or bad status.
Let \(D_{\mathrm{cmp}}\) be its first acceptance time, or \(\infty\)
if it accepts nothing, and write
\[
 \mathcal O_t=\{i\in I_0:T_i<t\},\qquad
 G(x)=\frac16+\frac{x^2}{2}-\frac{x^3}{3}.
\]

\begin{lemma}
\label{smooth:lem:prefix-survival}
Suppose \(1\in I_0\). Under the same arrival times,
\(D_{\mathrm{cmp}}\le D\), with equality if candidate~1 is normal.
For \(c\le t\le1\), condition on \(\mathcal O_t=O\), where \(O\)
contains candidate~1 and at least one other bad candidate.
The probability \(\Prb(D_{\mathrm{cmp}}\ge t\mid\mathcal O_t=O)\)
satisfies the bounds in Table~\ref{smooth:tab:prefix-survival}.
The third row is exact; the first is also exact when \(O\)
contains just one bad candidate other than candidate~1.
\end{lemma}

\begin{table}[H]
\centering
\begingroup
\setlength{\tabcolsep}{12pt}
\renewcommand{\arraystretch}{1.3}
\begin{tabularx}{0.9\linewidth}{@{}>{\raggedright\arraybackslash}X >{\centering\arraybackslash}X@{}}
\toprule
Largest candidate in \(O\) & Survival lower bound \\
\midrule
Candidate~1 & \(\displaystyle\frac{c^2}{2t^2}\)\\
\addlinespace[3pt]
A bad candidate & \(\displaystyle\frac{c^2}{2t^2}\)\\
\addlinespace[3pt]
Another good candidate & \(G(c/t)\)\\
\bottomrule
\end{tabularx}
\endgroup
\caption{Lower bounds on \(\Prb(D_{\mathrm{cmp}}\ge t\mid\mathcal O_t=O)\),
where \(c\le t\le1\) and \(O\) contains candidate~1 and at least
one other bad candidate.}
\label{smooth:tab:prefix-survival}
\end{table}

\begin{proof}
If candidate~1 precedes all other bad candidates, the comparison
process accepts it immediately. Otherwise both processes use the
cutoff and record test until candidate~1, and the comparison process
accepts every later record. Thus \(D_{\mathrm{cmp}}\le D\).
If candidate~1 is normal, every subsequent record exceeds \(L_2\),
so the two processes coincide.

Conditional on \(\mathcal O_t=O\), the arrival times in \(O\) are
independent and uniform on \([0,t]\). For the first row, fix any bad
candidate \(b\in O\); the event \(T_b<T_1<c\) ensures survival and
has probability \(c^2/(2t^2)\). It is also necessary when \(b\) is
the only bad candidate in \(O\). Taking \(b\) to be the prefix
maximum proves the second row.

If the maximum \(z\ne1\) is good, then \(v_z\le U_2\), so every
candidate in this prefix has value at most \(U_2\). Its only bad
candidate is therefore candidate~2, with \(v_2<L_2\).
Survival is exactly the disjoint union of
\[
 \{T_z<T_2<T_1\}
 \quad\text{and}\quad
 \{T_2<T_z<T_1,\ T_z<c\},
\]
whose total probability is
\(1/6+\int_0^{c/t}u(1-u)\dd u=G(c/t)\).
\end{proof}

\begin{proof}[Proof of Lemma~\ref{smooth:lem:stopping-time}]
The endpoints \(t=0,1\) are immediate. For \(t<c\), an acceptance
requires candidate~1 to have arrived, so
\(\Prb(D\le t)\le\Prb(T_1\le t)=t\).
We henceforth assume \(c\le t<1\).

First suppose candidate~1 is large, so it is not an input to this
execution. Every possible acceptance is a record arriving at or
after \(c\). Conditional on a nonempty set of candidates arriving
by \(t\), a record arrives in \((c,t]\) exactly when the largest
of these candidates arrives there. Its arrival time is uniform on
\([0,t]\), giving
\[
 \Prb(D\le t)\le1-\frac ct\le t,
\]
since \(c>1/4\ge t(1-t)\).

Now suppose \(1\in I_0\). By Lemma~\ref{smooth:lem:prefix-survival}, it
suffices to prove \(\Prb(D_{\mathrm{cmp}}\ge t)\ge1-t\): the
finite-time distribution of \(D_{\mathrm{cmp}}\) is continuous.
If no bad candidate other than candidate~1 exists, then
\(D_{\mathrm{cmp}}=T_1\) and we are done. Otherwise let \(E_t\)
be the event that at least one such bad candidate arrives by \(t\).
It is independent of \(T_1\). Conditional on \(E_t^c\), the process
has stopped exactly when candidate~1 has arrived, giving survival
probability \(1-t\).

Conditional on \(E_t\), we distinguish whether candidate~1 has
arrived. If it has not, the process survives whenever the prefix
maximum arrived by \(c\), an event of conditional probability
\(c/t\). If it has, condition further on \(\mathcal O_t=O\) and
apply Lemma~\ref{smooth:lem:prefix-survival}. Using \(c=\sqrt2-1\) and
\(c\le t\le1\), direct calculation shows that every table entry
is at least \((t-c)(1-t)/t^2\). Averaging over \(O\) therefore gives
\[
 \Prb(D_{\mathrm{cmp}}\ge t\mid E_t,T_1\le t)
 \ge\frac{(t-c)(1-t)}{t^2}.
\]
Combining the two cases for candidate~1,
\begin{align*}
 \Prb(D_{\mathrm{cmp}}\ge t\mid E_t)
 &=(1-t)\Prb(D_{\mathrm{cmp}}\ge t\mid E_t,T_1>t)
   +t\Prb(D_{\mathrm{cmp}}\ge t\mid E_t,T_1\le t)\\
 &\ge(1-t)\frac ct+t\frac{(t-c)(1-t)}{t^2}=1-t.
\end{align*}
Averaging over \(E_t\) and \(E_t^c\) completes the proof.
\end{proof}

\subsection{Expected reward}
\label{smooth:sec:ordinary-reward}

Throughout this subsection, \(\OPT\le U_1\), so no large candidate
arrives. We prove Lemma~\ref{smooth:lem:ordinary-reward} by considering whether
candidate~1 is normal or low; Table~\ref{smooth:tab:proof-route} lists the
bounds obtained in each case. All auxiliary processes retain the
original parameters and input size when candidates are removed.

\begin{table}[!htbp]
\centering
\begingroup
\fontsize{10.5}{14}\selectfont
\setlength{\tabcolsep}{7pt}
\setlength{\extrarowheight}{2pt}
\renewcommand{\arraystretch}{1.15}
\arrayrulecolor{gray!35}
\begin{tabular}{@{}>{\raggedright\arraybackslash}m{0.30\linewidth} >{\raggedright\arraybackslash}m{0.35\linewidth} >{\raggedright\arraybackslash}m{\dimexpr0.35\linewidth-4\tabcolsep\relax}@{}}
\arrayrulecolor{black}\toprule[0.8pt]
\textbf{Case} & \textbf{Lower bound on}\newline \(\E[\mathrm{ALG}]/\OPT\) & \textbf{Main argument} \\
\arrayrulecolor{gray!35}\midrule
\rowcolor{gray!9}[0pt][0pt]
\multicolumn{3}{@{}l@{}}{\rule[-5pt]{0pt}{20pt}\hspace{8pt}\textbf{Candidate~1 is normal} (Lemma~\ref{smooth:lem:normal-reward})}\\
\addlinespace[6pt]
All candidates are good
 & \(\E[\mathrm{ALG}]/\OPT=v_1/\OPT\ge r\)
 & \textsc{Wait} accepts candidate~1.\\
\addlinespace[4pt]
\cmidrule(lr){1-3}
\addlinespace[2pt]
\(i^\star=1\), and a bad candidate exists
 & \( c\log(1/c)\)
 & Every successful cutoff-\(c\) history also succeeds.\\
\addlinespace[4pt]
\cmidrule(lr){1-3}
\addlinespace[2pt]
\(i^\star\) is the only bad candidate
 & \(\displaystyle\frac{r+(1-c)^2}{2}\)
 & Two-clock calculation for candidates~1 and \(i^\star\).\\
\addlinespace[4pt]
\cmidrule(lr){1-3}
\addlinespace[2pt]
\(i^\star\) is bad, and another bad candidate exists
 & \(\displaystyle r+\frac{5c^2}{18}(4-13r)\)
 & Prefix survival and compensation by optimum selections.\\
\addlinespace[4pt]
\cmidrule(lr){1-3}
\addlinespace[2pt]
\(i^\star\) is good, candidate~2 is bad; candidate~1 is second-largest
 & \(\displaystyle r+\frac{c^2}{6}(3+4c-15r)\)
 & Two-clock prefix survival and the cutoff bound.\\
\addlinespace[4pt]
\cmidrule(lr){1-3}
\addlinespace[2pt]
\(i^\star\) is good, candidate~2 is bad; candidate~1 is third-largest or lower
 & \(\displaystyle\frac{(1+5r)(22c-8)}9\)
 & General prefix survival and the cutoff bound.\\
\addlinespace[6pt]
\rowcolor{gray!9}[0pt][0pt]
\multicolumn{3}{@{}l@{}}{\rule[-5pt]{0pt}{20pt}\hspace{8pt}\textbf{Candidate~1 is low} (Lemma~\ref{smooth:lem:low-reward})}\\
\addlinespace[6pt]
\(i^\star\) is bad, \(E=\varnothing\)
 & \( c\log(1/c)\)
 & Cutoff successes carry over.\\
\addlinespace[4pt]
\cmidrule(lr){1-3}
\addlinespace[2pt]
\(i^\star\) is bad, \(E\ne\varnothing\)
 & \( c\log(1/c)+\delta(c)\)
 & Baseline plus the optimum-selection increment.\\
\addlinespace[4pt]
\cmidrule(lr){1-3}
\addlinespace[2pt]
\(i^\star\) is good, \(E=\varnothing\)
 & \(8\sqrt2-11\)
 & Two independent error triggers.\\
\addlinespace[4pt]
\cmidrule(lr){1-3}
\addlinespace[2pt]
\(i^\star\) is good, \(E\ne\varnothing\)
 & \((1+r)/4\)
 & Baseline plus both upper-tail increments.\\
\addlinespace[4pt]
\arrayrulecolor{black}\bottomrule[0.8pt]
\end{tabular}
\endgroup
\caption{Expected-reward guarantees for \(\OPT\le U_1\).
The first row gives the exact ratio; every other displayed lower bound
is strictly greater than \(r\).
Here \(E=\{i:v_i>v_1,\ v_i\ge L_2\}\) and
\(\delta(c)=c^2/4-(c^2/2)\log(1/c)\), as in
Section~\ref{smooth:sec:low-reward}.}
\label{smooth:tab:proof-route}
\end{table}

\begin{lemma}
\label{smooth:lem:cutoff-cdf}
Consider finitely many candidates with fixed values and independent
uniform arrival times in \([0,1]\). An online algorithm accepts at
most one candidate, only if it is a record arriving at or after
\(a\in(0,1)\). Let \(D\) be its acceptance time, with
\(D=\infty\) if it accepts nothing, and set \(F(t)=\Prb(D\le t)\).
Then
\[
 F(t)\le1-\frac at\qquad(a\le t\le1).
\]
If acceptance also requires one designated candidate to have arrived,
then \(F(t)\le(t-a)_+\). In this case, if \(T\) is the first of
\(K\ge1\) independent uniform arrival times, independent of these
candidates' arrival times and the algorithm's randomness,
\begin{equation}
 \E[F(T)]\le\frac{(1-a)^{K+1}}{K+1}.
 \label{smooth:eq:trigger-race}
\end{equation}
\end{lemma}
\begin{proof}
Conditional on any nonempty arrival set by \(t\ge a\), its maximum
has a uniform arrival time on \([0,t]\). Stopping requires that this
time exceed \(a\), proving the first bound. If the designated candidate
must have arrived, only sets containing it contribute; their total
probability is \(t\), giving \(F(t)\le t-a\). Before \(a\), the
algorithm cannot stop. Finally, \(\Prb(T>t)=(1-t)^K\), so
the tail-integral formula gives
\[
 \E[F(T)]\le\E[(T-a)_+]
 =\int_a^1\Prb(T>t)\dd t
 =\int_a^1(1-t)^K\dd t
 =\frac{(1-a)^{K+1}}{K+1}.
\]
\end{proof}

\subsubsection{Candidate 1 is normal}
\label{smooth:sec:normal-reward}

\begin{lemma}[Reward when candidate~1 is normal]
\label{smooth:lem:normal-reward}
If candidate~1 is normal and \(\OPT\le U_1\), then
\(\E[\mathrm{ALG}]\ge r\OPT\).
\end{lemma}
\begin{proof}
If \(i^\star=1\), every history
on which the classical cutoff-\(c\) rule selects \(i^\star\) is also
successful here, giving
\(\E[\mathrm{ALG}]\ge c\log(1/c)\OPT>r\OPT\). If all candidates are
good, the algorithm selects candidate~1, whose value is at least
\(L_1=rU_1\ge r\OPT\).
Henceforth suppose \(i^\star\ne 1\) and a bad candidate exists.
By Lemma~\ref{smooth:lem:prefix-survival}, the algorithm equals the
comparison process defined in Section~\ref{smooth:sec:availability}.

Let \(S=\{1\}\cup\{i:v_i>v_1\}\), and write
\[
 p_S=\Prb(X\in S),\qquad p_\star=\Prb(X=i^\star).
\]
Every member of \(S\) has value at least \(r\OPT\). Accounting
separately for selection from \(S\setminus\{i^\star\}\) and selection
of \(i^\star\) therefore gives
\[
 \frac{\E[\mathrm{ALG}]}{\OPT}
 \ge r(p_S-p_\star)+p_\star
 =rp_S+(1-r)p_\star.
\]
Let \(p_{\mathrm{lower}}\) be the probability of selecting below
candidate~1. Since \(p_S=1-\Prb(X=\perp)-p_{\mathrm{lower}}\),
\[
 \frac{\E[\mathrm{ALG}]}{\OPT}-r
 \ge(1-r)p_\star-r\bigl(\Prb(X=\perp)+p_{\mathrm{lower}}\bigr).
\]
Selecting from \(S\) already secures the target reward \(r\OPT\).
We therefore bound the losses from selecting below \(S\) or selecting
nothing, and offset them by the extra reward from selecting the optimum.

Delete \(S\), and let \(D_<\) be the remaining process's stopping
time, with CDF \(F\). The two executions agree until
\(T_S=\min_{i\in S}T_i\); after \(T_S\), no candidate below
candidate~1 can be a record. Since the deleted clocks are independent
of \(D_<\), conditioning on \(T_S\) gives
\[
 p_{\mathrm{lower}}
 =\Prb(D_< <T_S)
 =\E\bigl[\Prb(D_< <T_S\mid T_S)\bigr]
 =\E[F(T_S)].
\]
Here the finite-time distribution of \(D_<\) is continuous.
Since candidate~1 never arrives in the remaining process, it accepts
only records at or after \(c\).

\paragraph{A bad optimum.}
Write \(\beta=1-c\). Such an optimum exceeds \(U_2\). If it is
the only bad candidate, only candidates~1 and \(i^\star\) affect selection: candidate~1
is selected on \(\{T_1<T_{i^\star}\}\), and \(i^\star\) on
\(\{c\le T_{i^\star}<T_1\}\). These events have probabilities
\(1/2\) and \(\int_c^1(1-t)\dd t=\beta^2/2\), respectively.
Hence
\[
 \frac{\E[\mathrm{ALG}]}{\OPT}\ge\frac{r+\beta^2}{2}>r.
\]
Now suppose another bad candidate exists. No selection occurs
exactly when \(T_{i^\star}<c\) and \(T_{i^\star}<T_1\): the algorithm cannot
accept before \(i^\star\) in this event, and \(i^\star\) prevents every
later candidate from being a record. Outside this event it either
stops before \(i^\star\) or accepts \(i^\star\). Consequently,
\[
 \Prb(X=\perp)
 =\int_0^c\Prb(T_1>t\mid T_{i^\star}=t)\dd t
 =\int_0^c(1-t)\dd t=c-\frac{c^2}{2}.
\]
To estimate \(p_{\mathrm{lower}}\), set \(T=\min\{T_1,T_{i^\star}\}\).
Since \(T_S\le T\) and \(F\) is nondecreasing,
\(\E[F(T_S)]\le\E[F(T)]\). The first of these two independent
clocks has density \(2(1-t)\). Also, \(F(t)=0\) before \(c\),
and Lemma~\ref{smooth:lem:cutoff-cdf} gives \(F(t)\le1-c/t\) thereafter.
Therefore
\begin{align*}
 p_{\mathrm{lower}}
 &\le\E[F(T)]
  =\int_0^1 2(1-t)F(t)\dd t\\
 &\le2\int_c^1(1-t)\left(1-\frac ct\right)\dd t
  =1-c^2-2c\log(1/c)\le\frac{\beta^3}{2}.
\end{align*}
It follows that
\begin{equation}
 p_S\ge1-c+\frac{c^2}{2}-\frac{\beta^3}{2}
       =1-\frac52c^2.
 \label{smooth:eq:normal-bad-safe}
\end{equation}

We next bound \(p_\star\) by conditioning on \(T_{i^\star}=t\).
The optimum is a record and is itself bad, so its arrival activates
\textsc{Recovery} if necessary. For \(t\ge c\), it is accepted
exactly when no earlier candidate has been accepted. For \(t<c\),
acceptance additionally requires \(T_1<t\); its value already
exceeds \(L_2\).

For \(t<c\), the probability that candidate~1 and at least one other
bad candidate precede \(i^\star\) is at least \(t^2\). Condition
further on any such set \(O\) of predecessors. Its clocks are
independent and uniform on \([0,t]\). Fix a bad candidate
\(b\in O\), and let \(z\) be the maximum of \(O\). It suffices
that both \(b\) and \(z\) precede candidate~1: before candidate~1 the
cutoff forbids acceptance, \(b\) prevents acceptance of candidate~1
in \textsc{Wait}, and the already observed maximum prevents any
later acceptance before \(i^\star\). If \(z=1\), only \(T_b<T_1\)
is needed. These events have probability at least \(1/3\).
Thus
\[
 \Prb(X=i^\star\mid T_{i^\star}=t)\ge\frac{t^2}{3},\qquad t<c.
\]

For \(c\le t<1\), let \(p\ge t\) be the probability that at
least one other bad candidate arrives before \(t\). This event
is independent of \(T_1\) and \(T_{i^\star}\). If candidate~1 is unseen and
no other bad candidate has arrived, the algorithm is still waiting.
If candidate~1 is unseen but another bad candidate has arrived, it
has not stopped whenever the predecessor maximum arrived before
\(c\), an event of conditional probability \(c/t\).
Let \(C_t\) be the event that both candidate~1 and at least one bad
candidate other than \(i^\star\) arrive before \(t\). On this event,
\(i^\star\) is accepted exactly when \(D\ge t\). Conditioning on the
random prefix \(\mathcal O_t=\{i:T_i<t\}\) gives
\begin{align*}
 \Prb(X=i^\star\mid T_{i^\star}=t,C_t)
 &=\Prb(D\ge t\mid T_{i^\star}=t,C_t)\\
 &=\E_O\!\left[\Prb(D\ge t\mid T_{i^\star}=t,\mathcal O_t=O)\right].
\end{align*}
Here \(O\) is distributed as \(\mathcal O_t\) conditional on \(T_{i^\star}=t\)
and \(C_t\), so it contains candidate~1 and another bad candidate,
but not \(i^\star\). For each such \(O\), its arrival times are
independent and uniform on \([0,t]\). Since candidate~1 is normal,
Lemma~\ref{smooth:lem:prefix-survival} identifies the inner probability
with the comparison process's conditional survival probability and
gives the corresponding lower bound in Table~\ref{smooth:tab:prefix-survival}.
Direct calculation of the table entries therefore gives
\[
 \Prb(X=i^\star\mid T_{i^\star}=t,C_t)
 \ge\min\!\left\{\frac{c^2}{2t^2},G(c/t)\right\}
 \ge\frac{c^2+(t-c)(1-t)}{3t^2}.
\]
The remaining case, in which candidate~1 has arrived but no other bad
candidate has, cannot select \(i^\star\): it has already accepted
candidate~1. Combining the three contributing cases, with
\(\Prb(C_t\mid T_{i^\star}=t)=tp\), yields
\begin{align*}
 \Prb(X=i^\star\mid T_{i^\star}=t)
 &\ge(1-t)(1-p)
   +(1-t)p\frac ct
   +tp\frac{c^2+(t-c)(1-t)}{3t^2}\\
 &\ge(1-t)(1-t+c)
       +\frac{c^2+(t-c)(1-t)}3.
\end{align*}
The last inequality uses \(p\ge t\); the preceding expression
is nondecreasing in \(p\), since \(c^2\ge2(t-c)(1-t)\).
Finally, \(T_{i^\star}\) is uniform, so
\begin{equation}
 \begin{aligned}
 p_\star&=\int_0^1\Prb(X=i^\star\mid T_{i^\star}=t)\dd t\\
 &\ge\int_0^c\frac{t^2}{3}\dd t
       +\int_c^1\left[(1-t)(1-t+c)
          +\frac{c^2+(t-c)(1-t)}3\right]\dd t
       =\frac{10}{9}c^2.
 \end{aligned}
 \label{smooth:eq:normal-bad-opt}
\end{equation}
Therefore
\[
 \frac{\E[\mathrm{ALG}]}{\OPT}-r
 \ge\frac{5c^2}{18}(4-13r)>0,
\]
using \(r<4/13\) from Proposition~\ref{prop:certified-enclosure}.

\paragraph{A good optimum.}
No candidate exceeds \(U_2\), so the only bad candidate is
candidate~2, with \(v_2<L_2\le v_1\). Put \(K=|S|\ge2\).
At time \(1\), the prefix maximum is the good optimum, so
Lemma~\ref{smooth:lem:prefix-survival} gives
\(\Prb(X=\perp)=G(c)\). After deleting \(S\),
acceptance requires candidate~2 to have arrived, so \eqref{smooth:eq:trigger-race}
gives
\[
 p_{\mathrm{lower}}\le\frac{\beta^{K+1}}{K+1},\qquad
 p_S\ge1-G(c)-\frac{\beta^{K+1}}{K+1}.
\]
If candidate~1 is second-largest, then \(K=2\); otherwise \(K\ge3\).
Substitution gives the two bounds on \(p_S\) displayed below.

Condition on \(T_{i^\star}=t\). Since \(i^\star\) is good, selecting it requires
candidate~2 to have activated \textsc{Recovery} before its arrival,
as well as \(D\ge t\). For \(t<c\), candidate~1 must also have arrived.
First consider \(T_2<t\) and \(T_1<t\), an event of probability
\(t^2\). If candidate~1 is second-largest, it is the maximum of every
such prefix. The algorithm has not stopped before \(t\) exactly
when \(T_2<T_1<\min\{c,t\}\). Conditional on both arrivals
preceding \(t\), this has probability \(1/2\) for \(t<c\)
and \(c^2/(2t^2)\) for \(t\ge c\).
Otherwise, averaging over the possible prefix sets as in the
bad-optimum case gives the respective survival bounds
\(1/3\) and \([c^2+(t-c)(1-t)]/(3t^2)\).

For \(t\ge c\), the other contributing case is \(T_2<t<T_1\),
which has probability \(t(1-t)\). Conditional on any such prefix
set, its maximum arrives before \(c\) with probability \(c/t\).
This ensures that the algorithm has not stopped, so this case
contributes at least \(c(1-t)\).
Multiplying by the event probabilities and integrating over
\(T_{i^\star}\), we obtain, when \(K=2\),
\[
 p_\star\ge\int_0^c\frac{t^2}{2}\dd t
       +\int_c^1\left[c(1-t)+\frac{c^2}{2}\right]\dd t
       =\frac{14c-5}{6}.
\]
When \(K\ge3\), the corresponding bound is
\[
 p_\star\ge\int_0^c\frac{t^2}{3}\dd t
       +\int_c^1\left[c(1-t)
          +\frac{c^2+(t-c)(1-t)}3\right]\dd t
       =\frac{22c-8}{9}.
\]
The two cases give the bounds in Table~\ref{smooth:tab:normal-good-reward}.

\begin{table}[H]
\centering
\begingroup
\setlength{\tabcolsep}{10pt}
\renewcommand{\arraystretch}{1.3}
\begin{tabularx}{\linewidth}{@{}>{\raggedright\arraybackslash}X >{\centering\arraybackslash}X >{\centering\arraybackslash}X@{}}
\toprule
Rank of candidate~1 & Lower bound on \(p_S\) & Lower bound on \(p_\star\)\\
\midrule
Second & \(\displaystyle\frac{22c-7}{3}\) & \(\displaystyle\frac{14c-5}{6}\)\\
Third or lower & \(\displaystyle\frac{44c-16}{3}\) & \(\displaystyle\frac{22c-8}{9}\)\\
\bottomrule
\end{tabularx}
\endgroup
\caption{Lower bounds on the selection probabilities when candidate~1 is normal and the optimum is good.}
\label{smooth:tab:normal-good-reward}
\end{table}
Substituting either row into \(rp_S+(1-r)p_\star\), direct calculation
using \(3/10<r<4/13\) gives
\[
 \frac{\E[\mathrm{ALG}]}{\OPT}-r
 \ge\frac{c^2}{6}(3+4c-15r)>0.
\]
Hence \(\E[\mathrm{ALG}]\ge r\OPT\).
\end{proof}

\subsubsection{Candidate 1 is low}
\label{smooth:sec:low}
\label{smooth:sec:low-reward}

\begin{lemma}[Reward when candidate~1 is low]
\label{smooth:lem:low-reward}
If \(v_1<L_1\) and \(\OPT\le U_1\), then
\(\E[\mathrm{ALG}]>r\OPT\).
\end{lemma}

For \(v_1<L_1\) and \(\OPT\le U_1\), define
\[
 E=\{i:v_i>v_1,\ v_i\ge L_2\}.
\]
The baseline \(\calA_0\) is \(\calA\) with early acceptance disabled:
it rejects every arrival before \(c\), and thereafter accepts the
first record once a bad candidate has arrived, including the current
arrival. Write \(X_0\) for its output, with \(\perp\) for no
selection. The following lemma quantifies the effect of early acceptance.

\begin{lemma}
\label{smooth:lem:tail-release}
Suppose candidate~1 is low, \(\OPT\le U_1\), and
\(E\ne\varnothing\). Put \(K=|E|\). Then
\begin{equation}
 \Prb(X\in E)-\Prb(X_0\in E)=\frac{c^2}{2},
 \qquad
 \Prb(X=i^\star)-\Prb(X_0=i^\star)=\delta_K(c),
 \label{smooth:eq:tail-release}
\end{equation}
where
\[
 \begin{aligned}
 \delta_K(c)
 &:=\int_0^c\frac t2\bigl[1+(1-t)^{K-1}\bigr]\dd t
   -\int_c^1\frac{c^2}{2t}\bigl[1-(1-t)^{K-1}\bigr]\dd t\\
 &\ge\delta(c):=\frac{c^2}{4}-\frac{c^2}{2}\log\frac1c.
 \end{aligned}
\]
\end{lemma}
\begin{proof}
Couple \(\calA\) and the baseline using the same arrival times. They can differ only
when \(T_1<c\); then both reject all arrivals through candidate~1, and
the baseline accepts the first record from \(c\) onward.
If \(\calA\) accepts early and \(T_{i^\star}\ge c\), the baseline
also selects from \(E\): the observed upper-tail candidate prevents
later outside records, and \(i^\star\) ensures a record after \(c\).
If \(T_{i^\star}<c\), the baseline selects nothing, whereas
\(\calA\) selects from \(E\) exactly when \(T_1<T_{i^\star}\).
Otherwise the outcomes agree. The tail-selection indicators therefore
differ exactly on \(\{T_1<T_{i^\star}<c\}\), proving the first identity.

Condition on \(T_{i^\star}=t\). The preceding \(E\) set is empty with
probability \((1-t)^{K-1}\). If nonempty, its maximum has an arrival
time \(R\) uniform on \([0,t]\), independently of \(T_1\).
For \(t<c\), the baseline cannot select \(i^\star\). The algorithm
selects it exactly when \(T_1<t\) if the preceding set is empty,
and when \(R<T_1<t\) otherwise. These events have probabilities
\(t\) and \(t/2\), giving the first integral in \(\delta_K(c)\).

For \(t\ge c\), the optimum-selection indicators differ exactly when
the preceding \(E\) set is nonempty and \(T_1<R<c\). The algorithm
has stopped, while the baseline selects \(i^\star\), since the
prefix maximum arrived before \(c\). Conversely, an early acceptance
that preempts a baseline selection of \(i^\star\) requires these conditions.
Their conditional probability is
\(\int_0^c u/t\dd u=c^2/(2t)\), giving the second integral.
This proves the exact formula; dropping the positive terms involving
\((1-t)^{K-1}\) gives the bound \(\delta_K(c)\ge\delta(c)\).
\end{proof}

\begin{proof}[Proof of Lemma~\ref{smooth:lem:low-reward}]
Let \(M\) be the set of bad candidates. If \(E\) is empty, the
algorithm and the baseline coincide; otherwise
Lemma~\ref{smooth:lem:tail-release} applies.

\paragraph{A bad optimum.}
Couple the baseline and the classical cutoff-\(c\) rule using the
same arrival times. If the classical rule selects \(i^\star\) at
time \(t\), then \(t\ge c\) and no record arrives in \([c,t)\).
The baseline cannot accept before \(c\) and accepts only records
thereafter, so it is still running at \(t\). Since \(i^\star\) is
bad, its arrival activates recovery if needed, and it is accepted
as a record arriving at or after \(c\). Hence
\(\Prb(X_0=i^\star)\ge c\log(1/c)>r\).
If \(E\) is empty, this already proves the claim. Otherwise,
with \(K=|E|\), Lemma~\ref{smooth:lem:tail-release} gives
\[
 \Prb(X=i^\star)=\Prb(X_0=i^\star)+\delta_K(c)
 \ge c\log\frac1c+\delta(c)>r.
\]

\paragraph{A good optimum.}
No candidate exceeds \(U_2\), so \(M\) is either \(\{1\}\)
or \(\{1,2\}\). 

If \(E\) is empty, then \(v_2<L_2\): otherwise
\(v_{i^\star}\ge v_2\ge L_2\) would put \(i^\star\) in \(E\).
Given \(T_{i^\star}=t\ge c\), the baseline selects \(i^\star\) whenever at least
one of \(1,2\) has arrived and the prefix maximum arrived
before \(c\). The first event has probability \(1-(1-t)^2\);
conditional on any such predecessor set, the second has probability
\(c/t\). Thus
\begin{equation}
 \Prb(X=i^\star)=\Prb(X_0=i^\star)
 \ge\int_c^1[1-(1-t)^2]\frac ct\dd t
 =8\sqrt2-11>r.
 \label{smooth:eq:low-two-trigger}
\end{equation}

Now suppose \(E\ne\varnothing\). It contains \(i^\star\), and every
member has value at least \(L_2=rU_2\ge r\OPT\).
Put \(K=|E|\), \(m=|M|\in\{1,2\}\), and \(\beta=1-c\).
All triggers lie outside \(E\). We establish common lower bounds on
\(p_E^0=\Prb(X_0\in E)\) and \(p_\star^0=\Prb(X_0=i^\star)\).

Write \(\alpha_m(t)=1-(1-t)^m\) for the probability that a trigger
has arrived by \(t\). The baseline makes a selection exactly when
\(T_{i^\star}\ge c\) and a trigger precedes \(i^\star\), giving probability
\(\int_c^1\alpha_m(t)\dd t\). Selection outside \(E\) must precede
the first \(E\) arrival. Conditional on that arrival occurring at
\(t\ge c\), it requires a trigger in the prefix and its maximum
to have arrived after \(c\). Conditional on any such prefix set,
the maximum's arrival time is uniform on \([0,t]\), so this event
has probability \(\alpha_m(t)(1-c/t)\). The first \(E\) arrival
has density \(K(1-t)^{K-1}\), hence
\begin{equation}
 \begin{aligned}
 p_E^0
 &\ge\int_c^1\alpha_m(t)\dd t
       -\int_c^1\alpha_m(t)\left(1-\frac ct\right)
                     K(1-t)^{K-1}\dd t\\
 &\ge\frac{1-c^2}{2}-\frac{\beta^{K+1}}{K+1}.
 \end{aligned}
 \label{smooth:eq:low-baseline-tail}
\end{equation}
The last inequality follows by direct calculation for \(m=1,2\).

For \(p_\star^0\), first suppose \(m=1\) and condition on \(T_{i^\star}=t\ge c\).
If no other member of \(E\) precedes \(i^\star\), the event that candidate~1
has arrived and the prefix maximum arrived before \(c\) ensures
selection, with probability \(t(c/t)=c\). Otherwise, the maximum
preceding \(E\) candidate has a uniform arrival time \(R\in[0,t]\),
independent of \(T_1\). The baseline selects \(i^\star\) exactly when
\(T_1<t\) and \(R<\max\{c,T_1\}\), with probability
\[
 \int_0^c\frac ct\dd u+\int_c^t\frac ut\dd u
 =c+\frac{(t-c)^2}{2t}.
\]
The preceding \(E\) set is nonempty with probability
\(1-(1-t)^{K-1}\), so
\begin{equation}
 p_\star^0\ge\int_c^1\left[c+\frac{(t-c)^2}{2t}
                           \bigl(1-(1-t)^{K-1}\bigr)\right]\dd t.
 \label{smooth:eq:low-baseline-optimum}
\end{equation}
For \(m=2\), the same baseline event used in
\eqref{smooth:eq:low-two-trigger} gives \(p_\star^0\ge8\sqrt2-11\).
This exceeds \(\int_c^1[c+(t-c)^2/(2t)]\dd t\), so
\eqref{smooth:eq:low-baseline-optimum} holds in this case as well.

Adding the increments from Lemma~\ref{smooth:lem:tail-release} to
\eqref{smooth:eq:low-baseline-tail} and \eqref{smooth:eq:low-baseline-optimum},
and evaluating the integrals, gives
\begin{equation}
 p_E:=\Prb(X\in E)=p_E^0+\frac{c^2}{2}
 \ge\frac12-\frac{\beta^{K+1}}{K+1},
 \label{smooth:eq:good-tail-mass}
\end{equation}
\begin{equation}
 p_\star:=\Prb(X=i^\star)=p_\star^0+\delta_K(c)
 \ge\frac14+\frac{1/2-\beta^{K+1}}{K(K+1)}.
 \label{smooth:eq:good-tail-optimum}
\end{equation}
Accounting for selection from \(E\setminus\{i^\star\}\) and selection
of \(i^\star\) yields
\begin{equation}
 \begin{aligned}
 \frac{\E[\mathrm{ALG}]}{\OPT}
 &\ge r(p_E-p_\star)+p_\star=rp_E+(1-r)p_\star\\
 &\ge\frac{1+r}{4}
 +\frac{(1-r)/2-[1+r(K-1)]\beta^{K+1}}{K(K+1)}\\
 &\ge\frac{1+r}{4}>r.
 \end{aligned}
 \label{smooth:eq:good-tail-reward}
\end{equation}
Here \([1+r(K-1)]\beta^{K+1}\le\beta^2<(1-r)/2\), and
\(r<4/13<1/3\).
\end{proof}

\begin{proof}[Proof of Lemma~\ref{smooth:lem:ordinary-reward}]
Since \(v_1\le\OPT\le U_1\), candidate~1 is either normal or low.
Lemmas~\ref{smooth:lem:normal-reward} and~\ref{smooth:lem:low-reward} therefore give
\(\E[\mathrm{ALG}]\ge r\OPT\).
\end{proof}


\section{A smooth guarantee with a single prediction}
\label{app:smooth-single}

We replace the exact test for candidate~1 by an interval check.
The two recovery cutoffs and the fixed cutoff for large values
remain unchanged.

\begin{theorem}
\label{thm:smooth-single}
Algorithm~\ref{smooth:alg:one-prediction}, without knowing \(\eps_1\), satisfies
\[
 \frac{\E[\mathrm{ALG}]}{\OPT}
 \ge\max\left\{\frac{1-\eps_1}{1+\eps_1},W^\star\right\}.
\]
\end{theorem}

\subsection{Algorithm}
\label{smooth:sec:one-prediction-algorithm}

Set
\begin{equation}
 \begin{gathered}
 r=W^\star,\quad \theta=\frac{1-r}{1+r},\quad
 L_1=\frac{\hat v_1}{1+\theta},\quad
 U_1=\frac{\hat v_1}{1-\theta},\\
 a=\frac1e,\quad b=\frac12,\quad d=\frac6{25}.
 \end{gathered}
 \label{smooth:eq:one-parameters}
\end{equation}
Thus \(L_1=rU_1\). In Algorithm~\ref{alg:one-prediction}, replace
the equality test for candidate~1 by \(L_1\le v_1\le U_1\), and
use \(U_1\) in place of \(M\) to identify large candidates.
Retain all three time cutoffs. Algorithm~\ref{smooth:alg:one-prediction}
lists the resulting acceptance conditions.

\begin{algorithm}[H]
\caption{The interval algorithm with a single prediction}
\label{smooth:alg:one-prediction}
\small
\begin{algorithmic}[1]
\Require \(n\) and the prediction \(\hat v_1\) for candidate~1.
\Ensure The selected candidate, or \(\perp\) if none is selected.
\If{\(n=1\)}
  \State Accept the unique arrival; \Return it.
\EndIf
\State Set \(L_1,U_1,a,b,d\) as in \eqref{smooth:eq:one-parameters}.
\For{each arrival \((i,v_i,t)\)}
  \If{\(i=1\), \(L_1\le v_1\le U_1\), and no earlier value exceeds \(U_1\)}
    \State Accept \(i\); \Return \(i\).
  \EndIf
  \If{\(i\) is a record}
    \If{\(v_i>U_1\) and \(t\ge d\)}
      \State Accept \(i\); \Return \(i\).
    \ElsIf{\(i=1\) and \(t\ge b\)}
      \State Accept \(i\); \Return \(i\).
    \ElsIf{candidate~1 arrived earlier and \(t\ge a\)}
      \State Accept \(i\); \Return \(i\).
    \EndIf
  \EndIf
  \State Reject \(i\).
\EndFor
\State \Return \(\perp\).
\end{algorithmic}
\end{algorithm}

\subsection{Competitive guarantee}

\begin{proof}[Achievability in Theorem~\ref{thm:smooth-single}]
The singleton case is immediate. Assume \(n\ge2\). We first prove
\(\E[\mathrm{ALG}]\ge r\OPT\) for \(r=W^\star\).

\paragraph{\(\OPT\le U_1\).}
If \(v_1\ge L_1\), the algorithm accepts candidate~1, whose
value is at least \(L_1=rU_1\ge r\OPT\). If \(v_1<L_1\), its
decisions coincide with Algorithm~\ref{alg:one-prediction} on the
same values with \(M=U_1\). The case \(\OPT\le M\) in
Section~\ref{sec:one-prediction} gives success probability at least
\(W^\star\), and hence the required reward.

\paragraph{\(\OPT>U_1\).}
Let \(H=\{i:v_i>U_1\}\). Before the first member of \(H\)
arrives, every acceptance requires candidate~1 to have arrived.
Afterward, no candidate outside \(H\) can be accepted, and the
rule on \(H\) is the cutoff-\(d\) rule. Thus the large-case
argument in Section~\ref{sec:one-prediction}, including
\eqref{eq:one-large-success} and~\eqref{eq:one-large-uniform},
applies with \(M\) replaced by \(U_1\). It gives
\(\Prb(X=i^\star)>W^\star\), and hence the required reward bound.

\paragraph{The error-dependent term.}
If \(\eps_1\le\theta\), then \(L_1\le v_1\le U_1\) and every value
is at most \(U_1\). The algorithm accepts candidate~1, and
Proposition~\ref{prop:prediction-truncation} gives
\(v_1/\OPT\ge(1-\eps_1)/(1+\eps_1)\). If \(\eps_1>\theta\),
this error-dependent term is below
\((1-\theta)/(1+\theta)=r\), so this bound implies the desired guarantee.
\end{proof}

Together with Appendix~\ref{app:smooth-multiple}, this completes
the proof of Theorem~\ref{thm:smooth}.

\end{document}